%% file: main.tex
\documentclass[
    11pt,
    a4paper,
    oneside,
    open=any,
    numbers=noenddot,
    listof=totoc,
]{scrbook}

\usepackage[
    a4paper,
    top=3cm,
    bottom=3cm,
    left=3cm,
    right=3cm
]{geometry}

\usepackage{hyperref}
\usepackage{graphicx,tikz,subcaption,ragged2e,booktabs}
\usepackage[chapter]{algorithm}
\usepackage{algpseudocode}
\floatstyle{komabelow}
\restylefloat{algorithm}

\usepackage{amsmath,amssymb,bm}

\usepackage{silence}
\setkomafont{paragraph}{\normalfont\itshape}

\RedeclareSectionCommand[tocbeforeskip=2.1em]{part}
\RedeclareSectionCommand[tocbeforeskip=0.6em]{chapter}

\RedeclareSectionCommand[beforeskip=2.5ex plus .8ex minus .2ex]{paragraph}

\makeatletter
\let\c@table\c@figure
\let\c@algorithm\c@figure
\renewcommand*{\ext@table}{lof}
\renewcommand*{\ext@algorithm}{lof}
\makeatother
\newcommand*{\figureentrynumber}[1]{Figure~#1}
\newcommand*{\tableentrynumber}[1]{Table~#1}
\newcommand*{\algorithmentrynumber}[1]{Algorithm~#1}
\DeclareTOCStyleEntry[level=1, indent=0pt, numwidth=8em,
    entrynumberformat=\figureentrynumber]{tocline}{figure}
\DeclareTOCStyleEntry[level=1, indent=0pt, numwidth=8em,
    entrynumberformat=\tableentrynumber]{tocline}{table}
\DeclareTOCStyleEntry[level=1, indent=0pt, numwidth=8em,
    entrynumberformat=\algorithmentrynumber]{tocline}{algorithm}
\AtBeginDocument{%
}

\newenvironment{ruledalgorithmic}{%
    \centering
    \begin{minipage}{0.85\textwidth}
    \hrule height\heavyrulewidth\vskip\belowrulesep
    \begin{algorithmic}[1]%
}{%
    \end{algorithmic}
    \vskip\aboverulesep\hrule height\heavyrulewidth
    \end{minipage}\par
}

\usepackage{amsthm,thmtools}

\makeatletter
\@ifundefined{newcounteralias}{}{%
    \renewcommand\thmt@autorefsetup{%
        \@xa\def\csname\thmt@envname autorefname\@xa\endcsname
        \@xa{\thmt@thmname}%
    }%
}
\DeclareTOCStyleEntry[level=1, indent=0pt, numwidth=8em]{tocline}{thmtentry}
\def\thmtlo@newentry{\@xa\let\csname l@\thmt@envname\endcsname\l@thmtentry}
\renewcommand\thmt@mklistcmd{%
    \thmtlo@newentry
    \ifthmt@isstarred
        \@xa\def\csname ll@\thmt@envname\endcsname{%
            \protect\numberline{\thmt@thmname}\thmt@shortoptarg}%
    \else
        \@xa\def\csname ll@\thmt@envname\endcsname{%
            \protect\numberline{\thmt@thmname~\csname the\thmt@envname\endcsname}%
            \thmt@shortoptarg}%
    \fi
    \@xa\gdef\csname thmt@contentsline@\thmt@envname\endcsname{\thmt@contentslineShow}%
}
\makeatother

\newtheorem{theorem}{Theorem}[chapter]
\newtheorem{proposition}[theorem]{Proposition}
\newtheorem{example}[theorem]{Example}
\newtheorem{conjecture}[theorem]{Conjecture}

\usepackage{csquotes}

\usepackage[
    backend=bibtex,
    style=numeric-comp,
    sorting=none,
    date=year
]{biblatex}

\defbibheading{introbib}[Introduction References]{%
    \addsec{#1}%
    \label{sec:introduction-references}%
}

\defbibheading{conclusionsbib}[Conclusions References]{%
    \addsec{#1}%
    \label{sec:conclusions-references}%
}

\defbibheading{partbibintoc}[References]{%
    \addchap{#1}%
    \markright{\thesisauthor\hfill #1}%
}

\definecolor{thesisgray}{HTML}{cccccc}
\definecolor{thesisblue}{HTML}{1a69b0}

\usepackage{bookmark}

\makeatletter
\newcommand{\theoremlistbookmark}{%
    \begingroup
    \@fileswtrue
    \pdfbookmark[0]{List of Theorems}{listoftheorems}%
    \endgroup
}
\makeatother

\usepackage[nameinlink]{cleveref}
\hypersetup{
    colorlinks=true,
    linkcolor=thesisblue,
    citecolor=thesisblue,
    urlcolor=thesisblue
}

\newcommand{\thesistitlea}{Graphs and Complex Networks}
\newcommand{\thesistitleb}{in Quantum Information Theory}
\newcommand{\thesissubtitle}{Realistic and resource-aware quantum information processing}
\newcommand{\thesisauthor}{Alessandro Romancino}
\newcommand{\thesisuniversity}{Università degli Studi di Palermo}
\newcommand{\thesisdepartment}{Dipartimento di Fisica e Chimica -- Emilio Segrè}
\newcommand{\thesisphd}{PhD in Physical and Chemical Sciences (Scienze Fisiche e Chimiche D072)}
\newcommand{\thesisadvisor}{Prof.\ G. Massimo Palma}
\newcommand{\thesisdate}{December 1, 2026}

\input{definitions.tex}

\begin{document}

\frontmatter
\input{frontmatter/titlepage}
\input{frontmatter/buddha.tex}
\input{frontmatter/ack}


\input{chapters/abstract}

\setcounter{tocdepth}{1}
\tableofcontents
\listoffigures
\AfterTOCHead[lof]{\theoremlistbookmark}
\listoftheorems

\mainmatter

\begin{refsection}

\input{chapters/1-intro}

\printbibliography[
    heading=introbib,
    title={Introduction References}
]

\end{refsection}


\part{Complex Networks and Entanglement Distribution}
\label{part:1}

\begin{refsection}

\include{chapters/2-comp-net}
\include{chapters/3-ent-perc}

\printbibliography[
    heading=partbibintoc,
    title={I -- References}
]

\end{refsection}


\part{Resource-Aware Quantum Machine Learning and Complex Networks}
\label{part:2}

\begin{refsection}

\include{chapters/4-qml}
\include{chapters/5-online}
\include{chapters/6-net-qml}

\printbibliography[
    heading=partbibintoc,
    title={II -- References}
]

\end{refsection}


\bookmarksetup{startatroot}
\addtocontents{toc}{\protect\addvspace{1.5em plus 1pt}}

\begin{refsection}

\input{chapters/7-conclusions}

\printbibliography[
    heading=conclusionsbib,
    title={Conclusions References}
]

\end{refsection}


\backmatter

\end{document}

%% file: definitions.tex
\newcommand{\etal}{\emph{et~al.}}

\newcommand{\avg}[1]{\left\langle #1 \right\rangle}
\newcommand{\norm}[1]{\left\lVert #1 \right\rVert}
\newcommand{\ket}[1]{\left\lvert #1 \right\rangle}
\newcommand{\bra}[1]{\left\langle #1 \right\rvert}
\newcommand{\braket}[2]{\left\langle #1 \middle| #2 \right\rangle}

\newcommand{\ntr}{n_\mathrm{tr}}
\newcommand{\nout}{n_\mathrm{out}}
\newcommand{\R}{\mathbb{R}}
\newcommand{\nfeat}{n_\mathrm{feat}}
\newcommand{\argmin}{\operatorname*{arg\,min}}
\newcommand{\Tr}{\operatorname{Tr}}
\newcommand{\Var}{\operatorname{Var}}
\newcommand{\diag}{\operatorname{diag}}
\newcommand{\F}{\mathcal{F}}
\newcommand{\MSE}{\operatorname{MSE}}
\newcommand{\OT}{\mathrm{OT}}

\newcommand{\es}[1]{\widehat{#1}}         
\newcommand{\E}{\mathbb{E}}
\newcommand{\Ob}{\mathcal{O}}             
\newcommand{\proj}{{\ket\phi\!\bra\phi}}  

\newcommand{\pinv}{\mathrm{pinv}}
\newcommand{\ex}{\mathrm{ex}}                
\newcommand{\stp}{{\text{s-p}}}              
\newcommand{\mup}{{\mu\text{-p}}}            
\newcommand{\dbp}{{\text{d-p}}}              

\newcommand{\bv}{\bm{v}}                  
\newcommand{\bw}{\bm{w}}                  
\newcommand{\hw}{\widehat{\bw}}           
\newcommand{\by}{\bm{y}}                  
\newcommand{\bp}{\bm{p}}                  
\newcommand{\hbp}{\widehat{\bp}}          
\newcommand{\bP}{\bm{P}}                  
\newcommand{\PN}{\widehat{\bP}_N}         
\newcommand{\hbn}{\widehat{\bm{n}}}       
\newcommand{\bmu}{{\bm{\mu}}}             
\newcommand{\rhotr}{{\bm{\rho}}}          
\newcommand{\Mmu}{\bm{M}_{\bmu}}          
\newcommand{\Mrho}{\bm{M}_{\rhotr}}       
\newcommand{\hatMmu}{\widehat{\bm{M}}_{\bmu}} 
\newcommand{\Cm}{\widehat{\bm{C}}_{\mu\rho}}  

\newcommand{\dualmu}{\widetilde{\mu}}

%% file: frontmatter/titlepage.tex
\begin{titlepage}
\thispagestyle{empty}

\begin{tikzpicture}[remember picture,overlay]


\node[anchor=center,inner sep=0,opacity=0.5] at (current page.center) {
    \includegraphics[width=\paperwidth,height=\paperheight]
        {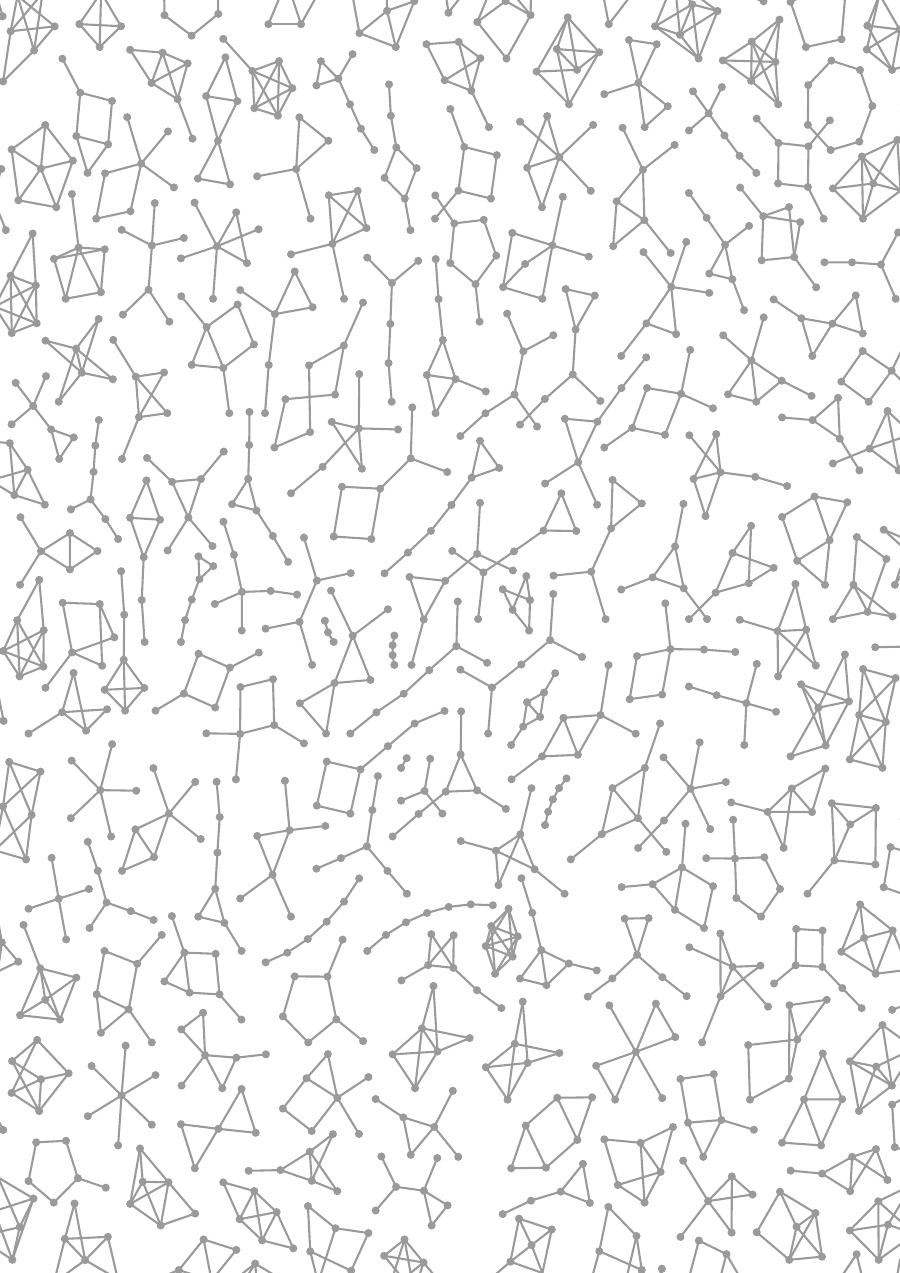}
};


\fill[white]
    ([yshift=-0.18\paperheight]current page.north west)
    rectangle
    ([yshift=-0.28\paperheight]current page.north east);

\node[anchor=west,inner sep=0]
    at ([xshift=0.08\paperwidth,yshift=-0.23\paperheight]current page.north west) {
    \includegraphics[width=2.2cm]{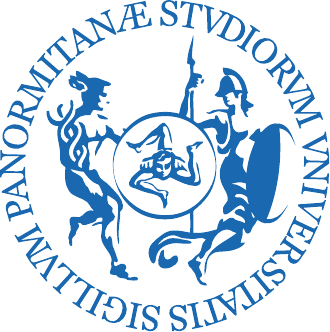}
};

\node[anchor=west,align=left]
    at ([xshift=0.2\paperwidth,yshift=-0.230\paperheight]current page.north west) {
    \sffamily
    {\Large\bfseries \thesisdepartment}\\[0.1cm]
    {\Large \thesisuniversity}
};


\fill[thesisgray]
    ([yshift=-0.28\paperheight]current page.north west)
    rectangle
    ([yshift=-0.52\paperheight]current page.north east);


\node[anchor=west,align=left,text width=0.7\paperwidth]
    at ([xshift=0.2\paperwidth,yshift=-0.40\paperheight]current page.north west) {
    \sffamily
    {\Huge\bfseries \thesistitlea\\[0.2cm]\thesistitleb}\\[0.3cm]
    {\Large\thesissubtitle}\\[1.0cm]
    {\huge\bfseries \color{thesisblue}\thesisauthor}\\[0.2cm]
    {\Large Advisor: \thesisadvisor}\\[0.2cm]
    {\small\itshape \thesisphd\\PhD Thesis: \thesisdate}
};


\coordinate (brandcenter)
    at ([yshift=0.07\paperheight]current page.south);

\node[anchor=east,inner sep=0]
    at ([xshift=-0.4cm]brandcenter) {
    \includegraphics[height=1.3cm]{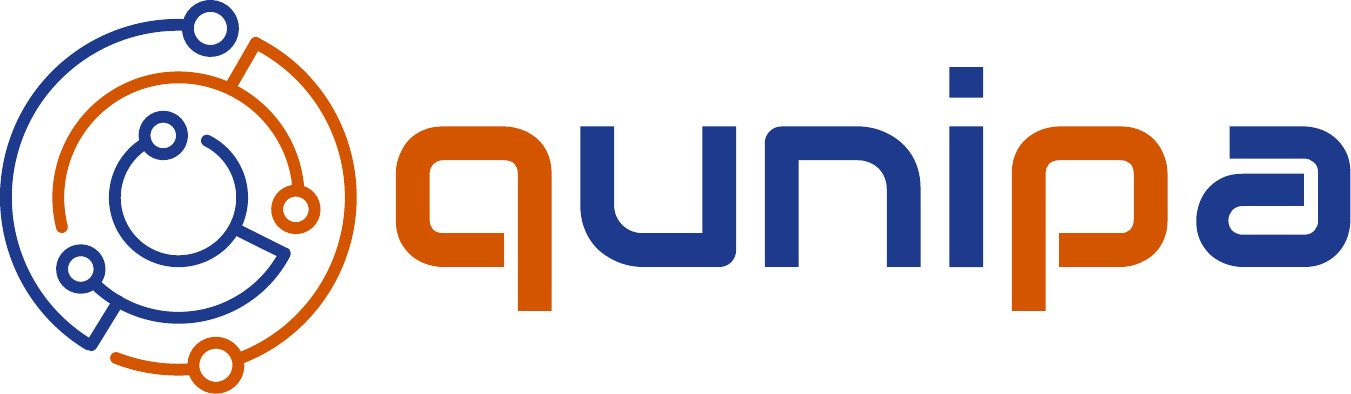}
};

\draw[line width=0.3pt]([yshift=-0.54cm]brandcenter)--([yshift=0.54cm]brandcenter);

\node[anchor=west,inner sep=0]
    at ([xshift=0.4cm,yshift=0.3cm]brandcenter) {
    \includegraphics[height=1.3cm]{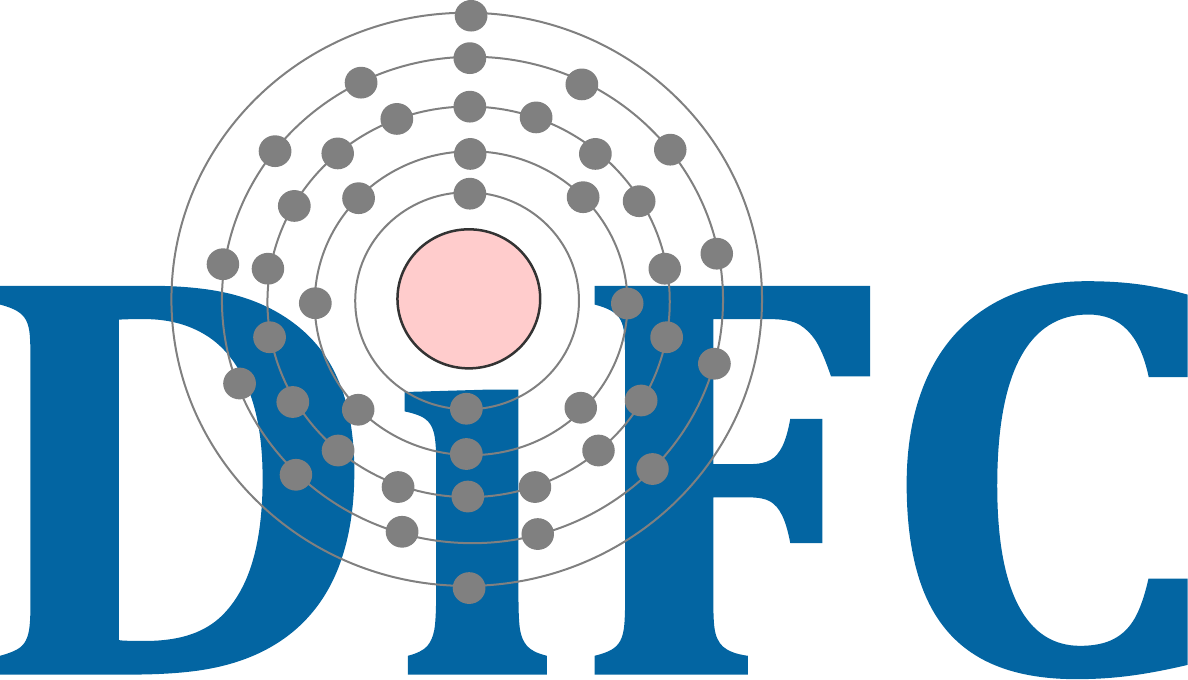}
};

\end{tikzpicture}

\null
\end{titlepage}

%% file: frontmatter/buddha.tex
\vspace*{\fill}
\begin{center}
    \begin{minipage}{0.9\textwidth}
        \itshape
        Etha tumhe, k\={a}l\={a}m\={a}, m\={a} anussavena, m\={a} parampar\={a}ya, m\={a} itikir\={a}ya, m\={a} pi\d{t}akasampad\={a}nena, m\={a} takkahetu, m\={a} nayahetu, m\={a} \={a}k\={a}raparivitakkena, m\={a} di\d{t}\d{t}hinijjh\={a}nakkhantiy\={a}, m\={a} bhabbar\={u}pat\={a}ya, m\={a} sama\d{n}o no gar\={u}ti.

        \medskip

        Yad\={a} tumhe, k\={a}l\={a}m\={a}, attan\={a}va j\={a}neyy\={a}tha: `ime dhamm\={a} kusal\={a}, ime dhamm\={a} anavajj\={a}, ime dhamm\={a} vi\~{n}\~{n}uppasatth\={a}, ime dhamm\={a} samatt\={a} sam\={a}dinn\={a} hit\={a}ya sukh\={a}ya sa\d{m}vattant\={\i}'ti, atha tumhe, k\={a}l\={a}m\={a}, upasampajja vihareyy\={a}tha.

        \bigskip\bigskip

        Please, K\={a}l\={a}mas, don't go by oral transmission, don't go by lineage, don't go by testament, don't go by canonical authority, don't rely on logic, don't rely on inference, don't go by reasoned train of thought, don't go by the acceptance of a view after deliberation, don't go by the appearance of competence, and don't think `The ascetic is our respected teacher.'

        \medskip

        But when you know for yourselves: `These things are skillful, blameless, praised by sensible people, and when you undertake them, they lead to welfare and happiness', then you should acquire them and keep them.

        \bigskip

        \raggedleft
        \normalfont
        --- \textbf{The Buddha}, \textit{Kesamutti Sutta (K\={a}l\={a}ma Sutta)},\\
        \textit{A\.{n}guttara Nik\={a}ya} 3.65, trans. Bhikkhu Sujato

    \end{minipage}
\end{center}
\vspace*{\fill}

%% file: frontmatter/ack.tex


%% file: chapters/abstract.tex
\chapter*{Abstract}

Quantum technologies have enabled us to look into alternative information processing that goes beyond the capabilities of classical computation. For some tasks, quantum protocols can beat the best classical methods known, achieving a quantum advantage. Most of these results, however, are derived under ideal conditions: identical entangled links, perfect operations, exact measurement probabilities. Real systems, though, work with imperfect and finite resources. The question of this thesis is simple: \emph{can a quantum advantage survive in practice? What are the best strategies in realistic scenarios?} We will look at two areas where this question is crucial: entanglement distribution in quantum networks and quantum machine learning, and we will use network theory as a tool throughout the thesis.

In the first part we study entanglement percolation in quantum networks where the entanglement is no longer homogeneous. We will show that classical entanglement percolation in this heterogeneous setting behaves exactly like a homogeneous network with the average entanglement on each link. The quantum preprocessing, instead, loses entanglement due to the noisy links. We show examples where the classical strategy wins against the quantum one when links are only slightly heterogeneous. We also show a natural physical source of heterogeneity in photonic networks using polarization-dependent loss.

In the second part we turn to quantum machine learning with fixed quantum dynamics. In this scenario, which encompasses quantum extreme learning machines and quantum reservoir computing, the quantum system is used to generate the features and only a classical linear readout is trained. When we limit ourselves to a fixed number of shots per input, though, we find that the standard pseudoinverse training keeps a systematic bias that cannot be canceled even when additional training states are added. We then introduce Online Training, a new training strategy, inspired by detector tomography, that is able to remove this finite-shot plateau. Moreover, besides the error advantage, the method can also be updated online as new data arrive, without having to keep the full training history, while also reducing the computational cost in some scenarios. The whole improvement here just comes from making better use of the finite resources in the experimental data.

Finally, we show that mutual information networks can analyze correlations generated by a quantum reservoir. In an image classification task, we show that if we restrict the reservoir dynamics gradually, the accuracy drops linearly. We also show that this drop in performance is related to a more heterogeneous network, and we introduce the quantum Gini coefficient to quantify it.

Together, these results show that the complex networks approach can help us see which features matter for a given quantum task. Once finite and imperfect resources are taken into account, the best protocol can change, and recovering a quantum advantage requires using those resources in a more clever way.

%% file: chapters/1-intro.tex
\chapter{Introduction}
\label{ch:introduction}

Quantum mechanics lets us process information in ways that can go beyond what is possible with classical computation. Entanglement and quantum measurements are the ingredients of protocols that, for some tasks, beat the best classical methods we know~\cite{2010nielsen}, achieving what we call ``quantum advantage''. Still, we ask here: \emph{Can this advantage survive in practice?}

This thesis looks at two areas where this question is crucial. The first is entanglement distribution. Entanglement is a key resource for quantum communication and computation, and sharing it between distant laboratories is one of the main obstacles on the way to the Quantum Internet~\cite{2008kimble,2018wehner}. The second is quantum machine learning, where quantum systems are used to process data to improve on classical learning methods~\cite{2022cerezo}. The two problems look quite different, but in both we end up asking the same thing: \emph{how can we make good use of the quantum resources we actually have?}

Two ideas guide the work. The first is that \emph{networks are a natural way to see how quantum information is organized and structured}. Graphs are a simple mathematical tool that connects what happens locally with the global behaviour of the whole system~\cite{2018newman}. We will show that they can be used in multiple ways: in a quantum network, nodes are users and links are the entangled states they share; in a many-body quantum state, nodes are subsystems and links measure how strongly they are correlated~\cite{2019biamonte}. The graphs can describe various different things, yet in all the cases the same mathematical tools can be applied to understand something about the quantum system they describe.

The second idea is that \emph{a quantum advantage is only meaningful if it holds with finite and imperfect resources}. Theoretical analyses often start from simple assumptions, such as identical entangled links or exact measurement probabilities. These are good starting points for quantum advantage, but they are not realistic. In the real world links are affected by loss and decoherence, often in different ways, and probabilities are estimated by a finite number of shots. For this reason we look at how performance changes when these realistic scenarios are taken into account.

Putting these two ideas together, the aim of this thesis is to understand how realistic limits affect the chance of a quantum advantage, and how much can be gained by using the available resources in a more efficient, resource-aware way.

\paragraph{Entanglement distribution and heterogeneous networks}
In \Cref{part:1} we start by introducing basic notions about network theory and percolation in \Cref{ch:complex-networks}. Then, we move to entanglement distribution in \Cref{ch:ent-perc}. We focus on entanglement distribution in quantum networks using local operations and classical communication only. We present entanglement percolation as a protocol that perfectly maps the problem of creating long-range entangled pairs to the classical problem of percolation, and show that a quantum preprocessing can lead to useful gains by changing the network topology.

When we relax the assumption of homogeneous link entanglement, we show that the picture changes~\cite{2026romancino,2026romancinoa}. When links are sufficiently heterogeneous, the quantum preprocessing can now be disadvantageous, as these operations are worsened by the noisy network. We conjecture that the simple classical entanglement percolation may be the best protocol for increasingly heterogeneous networks. We also show that in photonic quantum networks, polarization-dependent loss is a natural example of physical heterogeneity.

\paragraph{Learning with finite quantum resources}
In \Cref{part:2} we switch to quantum machine learning. \Cref{ch:qml} introduces the field of quantum machine learning starting with variational quantum algorithms. We show the strength and the problem of this standard paradigm and then move to quantum linear regression models, where the quantum dynamics is fixed and only the classical readout is trained. Quantum extreme learning machines and quantum reservoir computing are examples of this approach~\cite{2017fujii,2021mujal,2023innocenti}. Their usefulness depends on how the information is spread across the features generated by the quantum reservoir and whether it can be extracted efficiently with limited resources~\cite{2023hu}.

\Cref{ch:online-qml} addresses the problem of finite-resource training by introducing a new method, Online Training~\cite{online}. With few measurements per input, the standard pseudoinverse approach has a systematic bias that cannot be fixed even if more training states are added~\cite{mind-the-rank}. Online Training instead uses the outcomes as well as the known input states to reconstruct the effective measurement, as in detector tomography~\cite{2009lundeen}, then uses that to build the final readout. We show that its leading error decreases with the total number of measurements, showing an error advantage, and that Online Training can also be updated online, showing also a computational advantage. The improvement comes entirely from making better use of the same experimental record.

\paragraph{Networks as a diagnostic of quantum learning}
\Cref{ch:correlation-qml} goes back into the network as a way to solve quantum problems. Here we study quantum learning for image classification. We show that restricting the reservoir dynamics gradually lowers the performance. Then, we show that mutual information networks, originally designed for many-body quantum systems~\cite{2017valdez}, are also useful to characterize these reservoirs. We show a relation between the reservoir performance and the homogeneity of the correlations in the quantum system.

\paragraph{Contributions}
The original contributions of this PhD thesis are shown in \Cref{ch:ent-perc,ch:online-qml,ch:correlation-qml}, while \Cref{ch:complex-networks,ch:qml} provide the necessary introductions. They include an extension of the problem of entanglement percolation to quantum networks with heterogeneous entanglement~\cite{2026romancino,2026romancinoa}, the introduction of the Online Training method for quantum linear regressions~\cite{online}, and the use of correlation networks to study quantum reservoir performance in an image classification task.

During my doctoral research I also contributed to work on multipartite entanglement in the diagonal symmetric subspace~\cite{2025romero-palleja,2026romero-palleja}. This topic is outside the scope of this thesis and is not discussed here. I have also worked on open-source software for quantum computing, including \texttt{QuantumReservoirComputing.jl}~\cite{2025romancino}.

%% file: chapters/2-comp-net.tex
\chapter{Introduction to Graphs and Complex Networks}
\label{ch:complex-networks}

\begin{figure}[H]
    \centering
    \begin{subfigure}[t]{0.4\textwidth}
        \centering
        \includegraphics[width=\linewidth]{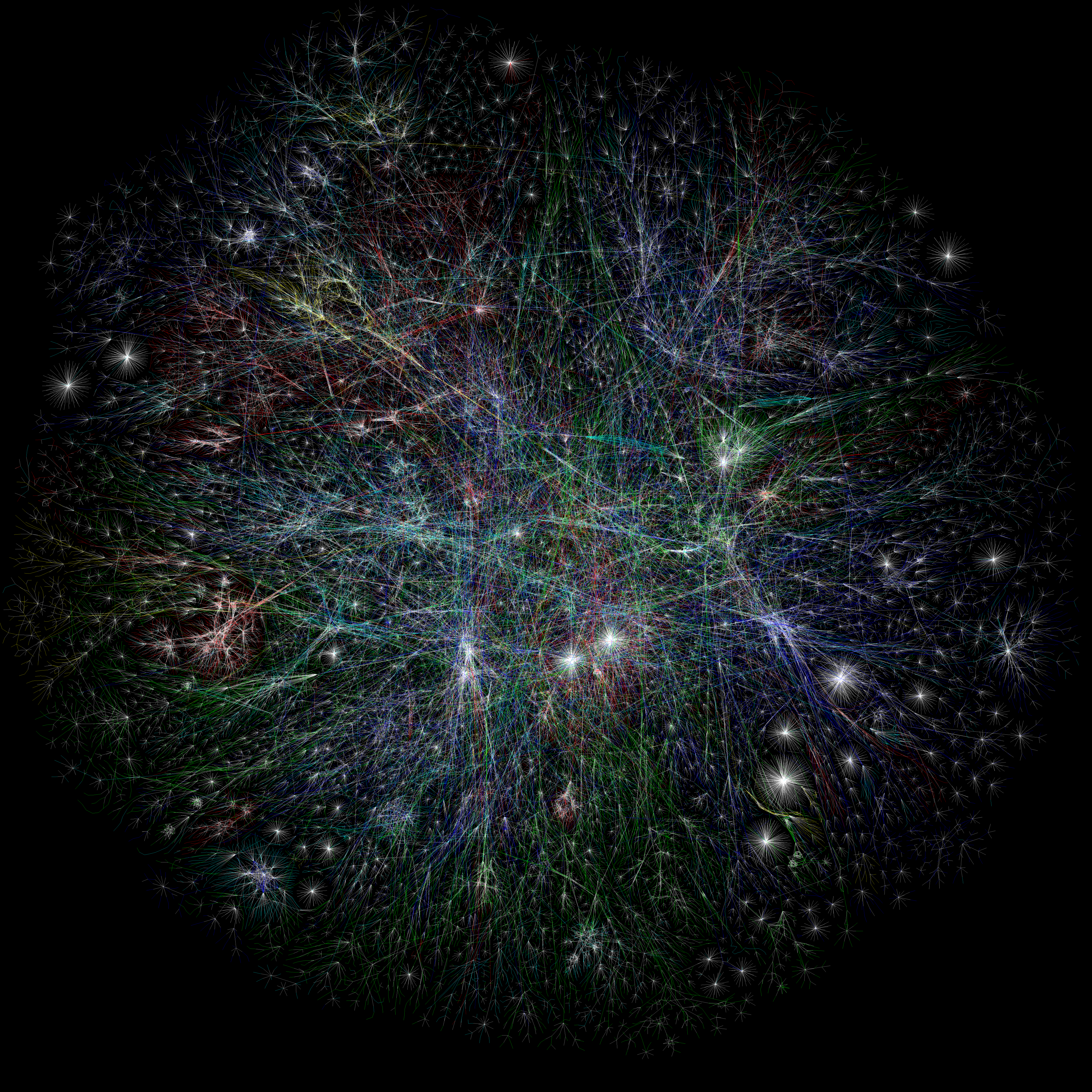}
        \caption{The Internet in 2003.}
    \end{subfigure}
    \hspace{2em}
    \begin{subfigure}[t]{0.4\textwidth}
        \centering
        \includegraphics[width=\linewidth]{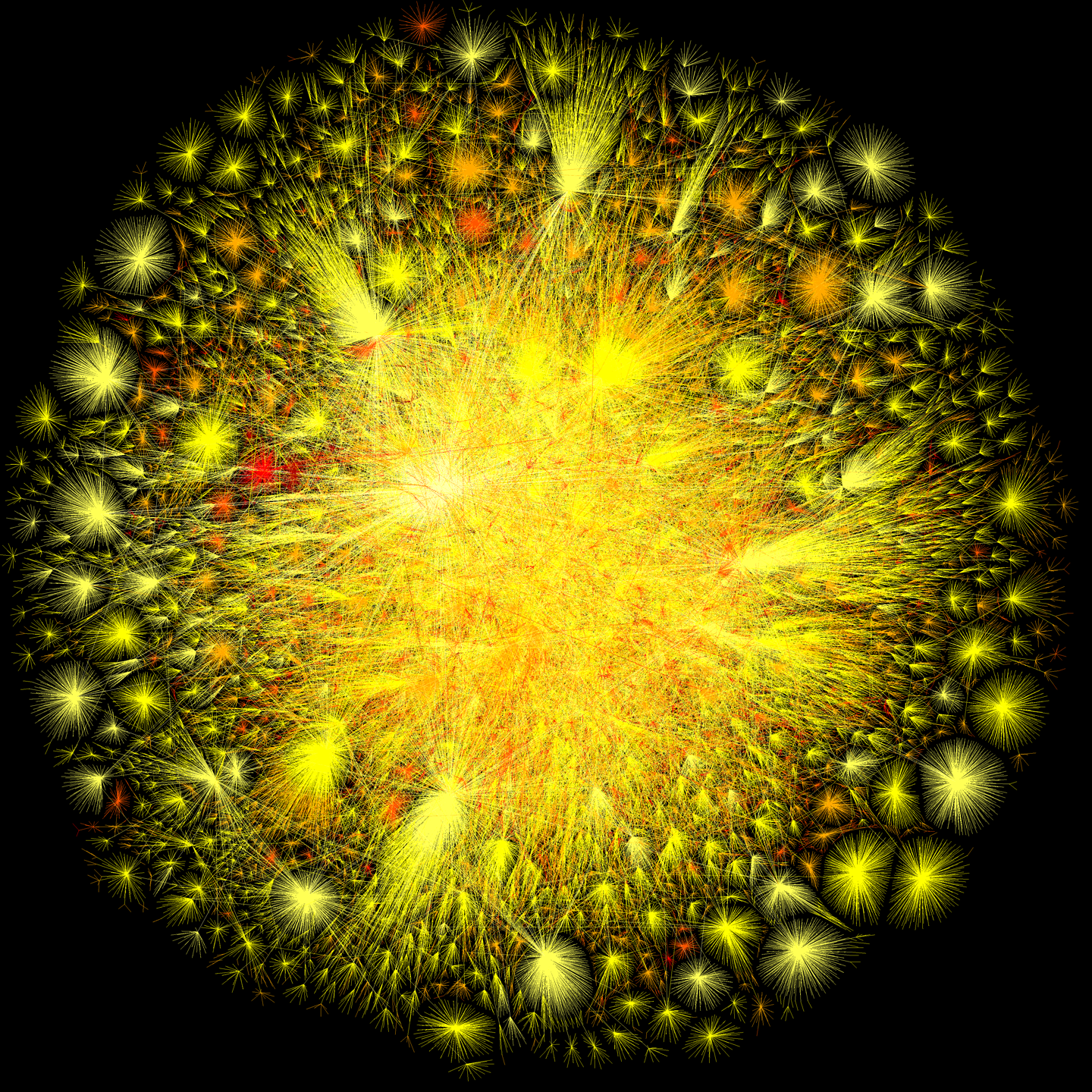}
        \caption{The Internet in 2010.}
    \end{subfigure}
    \caption[The network of the Internet in 2003 and 2010]{Visualizations of the Internet created by the Opte Project in 2003 and 2010~\cite{2022opte}. The denser second image shows how much the Internet grew during these seven years.}
    \label{fig2:internet-network}
\end{figure}

Networks appear in all areas of science. The neurons in a brain form a network, and so do people in a social group, cities connected by roads, power grids, and computers exchanging information. The Internet in \Cref{fig2:internet-network} is another familiar example: websites are the nodes and hyperlinks between them are the edges.

These systems can all be represented by a common mathematical object: a graph. Once we decide what the nodes are and when two of them are connected, we can study them with the same tools~\cite{2018newman,2002albert,2006boccaletti,2017latora}. Complex-network theory studies this pattern of connections rather than every microscopic property of each element. It lets us ask simple questions: can every node reach every other node? How many connections separate two distant parts of the system? What happens if some connections fail?

Networks are also crucial in quantum information theory. Later in the thesis, we will use network language to describe both entanglement between various parties and correlations in many-body quantum states. More generally, quantum networks can also represent interacting spin systems, quantum channels, or the connectivity graph of physical qubits in a quantum processor. The same graph language applies in each case~\cite{2019biamonte}.

\paragraph{Chapter outline}
This chapter is meant to be an introduction to complex networks and graph theory for a quantum information physicist, with a focus on percolation. We begin in \Cref{sec2:graphs-networks} with some definitions and network metrics. We then discuss how random and real-world networks can be modeled in \Cref{sec2:network-models}, analyze percolation theory in \Cref{sec2:percolation-theory}, and finally return to quantum information in \Cref{sec2:complex-to-quantum}.

\section{Graphs and Networks}
\label{sec2:graphs-networks}

\paragraph{Graph definition}
Complex networks are based on graph theory. A graph is a pair
\begin{equation}
    G=(V,E),
\end{equation}
where $V$ is a set of vertices, also called nodes or sites, and $E$ is a set of edges connecting pairs of vertices~\cite{2018newman}. The number of nodes $n=|V|$ is called the \emph{order} of the graph, while the number of edges $m=|E|$ is called its \emph{size}.

\paragraph{Directed and undirected edges}
An edge between nodes $i$ and $j$ is denoted by $(i,j)$. In a directed graph the order matters, so $(i,j)$ and $(j,i)$ describe two different connections. In an undirected graph, instead, the two are equivalent. Most of the networks considered in this thesis will be undirected.

\begin{figure}[t]
    \centering
    \includegraphics[width=0.5\textwidth]{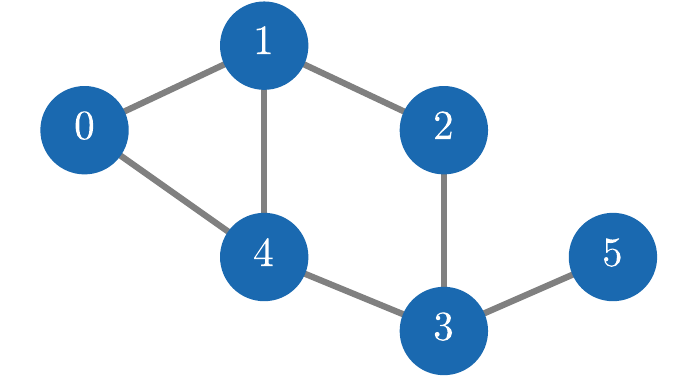}
    \caption[Example of a simple undirected graph]{A simple undirected graph with six nodes. Its node set, edge set, and adjacency matrix are given in the text.}
    \label{fig2:net-example}
\end{figure}

\paragraph{The adjacency matrix}
We can specify a graph by listing its nodes and edges, but this becomes inconvenient when calculating network properties. The adjacency matrix $A$ provides another representation: its elements $A_{ij}$ count the number of edges connecting nodes $i$ and $j$.

\begin{example}[Adjacency matrix of a simple graph]
    The graph in \Cref{fig2:net-example} has nodes and edges
    \begin{align*}
        V &= \{0,1,2,3,4,5\},\\
        E &= \{(0,1),(0,4),(1,2),(1,4),(2,3),(3,4),(3,5)\}.
    \end{align*}
    Its adjacency matrix is
    \begin{equation*}
        A=
        \begin{pmatrix}
            0 & 1 & 0 & 0 & 1 & 0 \\
            1 & 0 & 1 & 0 & 1 & 0 \\
            0 & 1 & 0 & 1 & 0 & 0 \\
            0 & 0 & 1 & 0 & 1 & 1 \\
            1 & 1 & 0 & 1 & 0 & 0 \\
            0 & 0 & 0 & 1 & 0 & 0
        \end{pmatrix}.
    \end{equation*}
    Here, $A_{14}=1$ because nodes 1 and 4 are connected, while $A_{15}=0$ because there is no edge between nodes 1 and 5. The matrix is symmetric because the graph is undirected. For a directed graph this is not generally true, since an edge can exist in one direction but not in the other.
\end{example}

\paragraph{Simple graphs and more}
The same example also illustrates a few extensions. If two edges connected nodes 1 and 4, we would have $A_{14}=2$. A graph that allows multiple edges is called a \emph{multigraph}. If a node were connected to itself, the corresponding diagonal element $A_{ii}$ would be nonzero and the graph would contain a \emph{self-loop}. A graph with neither multiple edges nor self-loops is called a \emph{simple graph}. Simple graphs are enough for most of this chapter.

In some networks it is not enough to know whether an edge is present. A road can have a length, a communication channel can have a capacity, and a quantum correlation can have a different magnitude for every pair of systems. We can include this information by associating a weight $w_{ij}$ with each edge and defining the weighted adjacency matrix $W$ by $W_{ij} = w_{ij}$~\cite{2004barrat}. The ordinary adjacency matrix stores the topology of the network, while the weights store distances, resources, costs, or other information carried by the edges.

\subsection{Paths, Distance and Connectivity}
\label{sec2:paths-connectivity}

\begin{figure}[t]
    \centering
    \includegraphics[width=0.5\textwidth]{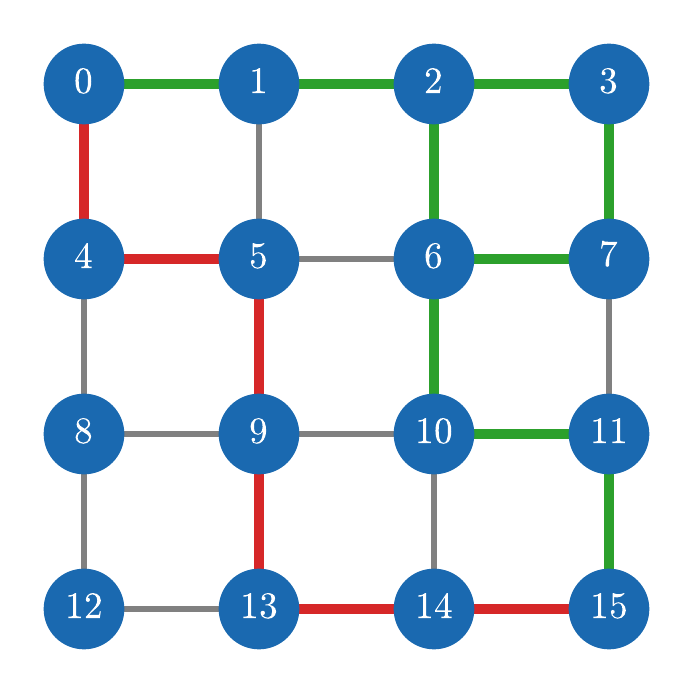}
    \caption[Example of a walk and a shortest path]{A square lattice with a walk and a shortest path highlighted between nodes 0 and 15. The walk may repeat nodes and edges, while the path does not.}
    \label{fig2:walk-path}
\end{figure}

\paragraph{Walks and paths}
After specifying a network, we can ask whether one node can be reached from another. Consider the square lattice in \Cref{fig2:walk-path}.

A \emph{walk} is a sequence of adjacent vertices, and it is allowed to visit the same node more than once. For example, one possible walk from node 0 to node 15 is
\begin{equation*}
    0\rightarrow1\rightarrow2\rightarrow3\rightarrow7\rightarrow6\rightarrow2\rightarrow6\rightarrow10\rightarrow11\rightarrow15.
\end{equation*}
It contains ten edges, so its length is 10. A \emph{path} is a walk without repeated vertices. The second route highlighted in \Cref{fig2:walk-path} has length 6, and no shorter path connects the two nodes. Their shortest-path distance is $d(0,15)=6$.

\paragraph{Shortest-path distance}
In general, we define the shortest-path distance as
\begin{equation}
    d(i,j)=\min_{\mathcal{P}_{ij}}|\mathcal{P}_{ij}|,
\end{equation}
where the minimum is taken over all paths $\mathcal{P}_{ij}$ connecting $i$ and $j$. Two nodes are connected if at least one such path exists.

\paragraph{Connected components and the giant component}
The whole graph is said to be connected if at least one path exists for every pair of nodes. If the graph is not connected, it separates into connected components. These are groups of nodes that can reach one another but have no path to the rest of the graph. We denote the largest one by $\mathcal{C}_{\max}$. When its size is proportional to the total number of nodes,
\begin{equation}
    |\mathcal{C}_{\max}| = \Theta(n),
    \label{eq2:giant-component}
\end{equation}
it is called a \emph{giant connected component}. ``Giant'' means that its size remains a finite fraction of the entire network as the network grows. This will matter when we introduce percolation.

\paragraph{Diameter and average distance}
For a connected network we can also define its diameter:
\begin{equation}
    D=\max_{i,j\in V}d(i,j).
\end{equation}
The diameter is the largest shortest-path distance. It measures the extent of the network through its connections. We can also average $d(i,j)$ over all pairs of nodes to obtain the average shortest-path length.

\subsection{Network Observables}
\label{sec2:network-observables}

A drawing like the one in \Cref{fig2:net-example} is only one representation of a network. Most of the time, it is useful to use observables, usually called \emph{network metrics}, to describe specific properties of the network structure~\cite{2018newman,2006boccaletti}. A metric can be ``local'' if it refers to a single or a few nodes, or ``global'' if it describes the network as a whole. We now introduce some useful network metrics.

\paragraph{Degree}
The simplest local metric is the degree $k_i$, which is just the number of edges attached to node $i$. For a simple undirected graph it can be calculated directly from the adjacency matrix:
\begin{equation}
    k_i=\sum_j A_{ij}.
\end{equation}
In the graph of \Cref{fig2:net-example}, for example, node 1 has degree $k_1=3$, while node 5 has degree $k_5=1$.

Summing the degree over all nodes counts each edge twice, once from each endpoint. The average degree is then
\begin{equation}
    \avg{k}=\frac{1}{n}\sum_i k_i=\frac{2m}{n}.
\end{equation}
This number tells us how many neighbours a node has on average, but it does not tell us whether all nodes have similar degrees.

\paragraph{Degree distribution}
To see this difference we need the degree distribution
\begin{equation}
    P(k)=\frac{1}{n}\sum_{i=1}^{n}\delta_{k,k_i},
\end{equation}
which is the probability that a node selected uniformly at random has degree $k$.

Two networks can have the same average degree and still have very different distributions. One can be almost homogeneous, with all nodes having roughly the same number of neighbours, while the other can contain many poorly connected nodes and a few highly connected \emph{hubs}. This difference strongly affects percolation and network robustness.

\paragraph{Strength}
For a weighted network the analogue of the degree is the node strength
\begin{equation}
    s_i = \sum_j W_{ij}.
\end{equation}
For example, two communication nodes can each have three neighbours and, because of this, the same degree. Still, if the channels connected to the first node have much larger capacities, its strength will be larger. Degree counts the connections, while strength also takes their weights into account.

\paragraph{Assortativity}
Another interesting metric is assortativity. Assortativity asks whether nodes tend to connect to other nodes with a similar degree~\cite{2018newman}.

A network is called \emph{assortative} when high-degree nodes preferentially connect to other high-degree nodes, and low-degree nodes connect to other low-degree nodes. Social networks often show this behaviour, since people with many social contacts tend to meet other well-connected people. A network is \emph{disassortative} when hubs are more likely to connect to nodes with only a few neighbours. This pattern is common in several technological and biological networks, where a small number of hubs provide connections to many peripheral nodes.

For each edge $e$, let $j_e$ and $k_e$ be the degrees of its two endpoints, and let $\avg{\cdot}_e$ denote an average over edges. The degree assortativity coefficient is the Pearson correlation between the degrees at the two ends of an edge:
\begin{equation}
    r = \frac{\avg{j_e k_e}_e - \avg{\frac{j_e+k_e}{2}}_e^2}
    {\avg{\frac{j_e^2+k_e^2}{2}}_e - \avg{\frac{j_e+k_e}{2}}_e^2}.
\end{equation}
Positive values of $r$ indicate assortative mixing, negative values indicate disassortative mixing, and $r\simeq0$ means that there is no strong linear preference. Assortativity is a degree correlation, and it can change the robustness and percolation properties of a network even when its degree distribution is kept fixed.

\paragraph{Local clustering coefficient}
Another simple metric is the local clustering coefficient. Let $T_i$ be the number of triangles containing node $i$. For $k_i\geq2$ we define
\begin{equation}
    C_i=\frac{2T_i}{k_i(k_i-1)}.
\end{equation}
For $k_i < 2$, we set $C_i = 0$. Suppose a node has three neighbours. There are three possible edges among those neighbours. If all of them are present, then $C_i=1$, while if none is present, then $C_i=0$. The clustering coefficient measures whether the neighbours of a node also tend to be connected to one another. Weighted versions can also be defined, depending on the meaning assigned to the weights~\cite{2004barrat}.

\paragraph{Global clustering coefficient}
The local coefficient describes one node at a time. We can summarize the clustering of the whole network by averaging the local values:
\begin{equation}
    C_{\mathrm{avg}}=\frac{1}{n}\sum_i C_i.
\end{equation}
Every node then contributes the same weight, independently of its degree. Another common definition is the global clustering coefficient, also called transitivity:
\begin{equation}
    C_{\mathrm{global}}=\frac{3N_{\triangle}}{N_{\mathrm{triplet}}},
\end{equation}
where $N_{\triangle}$ is the number of triangles and $N_{\mathrm{triplet}}$ is the number of connected triples of nodes. The factor of three appears because every triangle contains three such triples. The two definitions can differ in heterogeneous networks: the average local coefficient gives every node equal importance, while transitivity gives more weight to nodes that participate in many triples~\cite{2018newman}.

\paragraph{Betweenness centrality}
Degree and clustering describe the neighbourhood of a node. Betweenness centrality, instead, tells us whether that node is important for paths across the whole network, that is,
\begin{equation}
    B_i = \sum_{\substack{s\neq i\neq t}}\frac{\sigma_{st}(i)}{\sigma_{st}},
\end{equation}
where $\sigma_{st}$ is the number of shortest paths between $s$ and $t$, and $\sigma_{st}(i)$ counts how many of them pass through $i$. Consider two dense groups connected by a single bridge node. That node may have only a few neighbours, but almost every shortest path between the two groups passes through it. Its degree may be low, while its betweenness is large.

\paragraph{The graph Laplacian}
The adjacency matrix $A$ also allows us to give a spectral description of the network. We first define the degree matrix and the graph Laplacian,
\begin{equation}
    D_{ij}=k_i\delta_{ij}, \qquad L=D-A.
\end{equation}
For an undirected graph, $L$ is positive semidefinite and its eigenvalues can be ordered as
\begin{equation}
    0=\lambda_1\leq\lambda_2\leq\cdots\leq\lambda_n.
\end{equation}
\begin{theorem}[Laplacian criterion for connectivity]
    \label{th2:laplacian-connectivity}
    The multiplicity of the zero eigenvalue of the Laplacian of an undirected graph equals its number of connected components. In particular, for $n\geq2$, the graph is connected if and only if $\lambda_2>0$.
\end{theorem}

\paragraph{Algebraic connectivity}
The quantity $\lambda_2$ is called the algebraic connectivity. It is also known as the Fiedler value~\cite{1973fiedler}. A simple way to understand it is to imagine two well-connected groups joined by only a single edge. Cutting that edge would separate the network, creating a bottleneck, and correspondingly $\lambda_2$ is small. If many independent connections join the two groups, the network is harder to divide and $\lambda_2$ is generally larger.

\paragraph{Normalized Laplacian}
We can also remove part of the dependence on the absolute degree scale by defining the normalized Laplacian
\begin{equation}
    L_{\mathrm{norm}}=I-D^{-1/2}AD^{-1/2}.
\end{equation}
For weighted networks the same construction uses the weights $W$ in place of $A$ and the node strengths $s_i$ in place of the degrees. We will use these quantities later to describe how correlations are distributed inside a quantum system.

\section{Models of Complex Networks}
\label{sec2:network-models}

Real networks are often very large, and collecting all their data can be difficult. Even when the full network is known, it is not always clear which structural property controls the behaviour we observe. We can construct random networks that reproduce a few chosen features and randomize everything else~\cite{2018newman,2002albert}.

These models let us change one ingredient at a time, generate many networks with the same rules, and compare their metrics. We will use four standard constructions: the Erdős--Rényi random graph, the Watts--Strogatz small-world model, the Barabási--Albert model, and the configuration model.

\subsection{Erdős--Rényi Random Graphs}
\label{sec2:erdos-renyi}

\paragraph{Fixed-edge ensemble}
The simplest random graph model fixes the number of nodes $n$ and the number of edges $m$~\cite{1959erdos}. The $m$ edges are then selected uniformly from the $\binom{n}{2}$ possible pairs. This ensemble is denoted by $G(n,m)$.

\paragraph{Independent-edge ensemble}
A closely related version fixes $n$ but not $m$~\cite{1959gilbert}. Instead, every possible edge is included independently with probability $p$. This gives the $G(n,p)$ ensemble. For example, if $n=100$ and $p=0.1$, every node can potentially connect to 99 other nodes and will have about $9.9$ neighbours on average. The precise network changes from one realization to the next.

\paragraph{Degree properties}
A particular graph $G$ with $m$ edges appears with probability
\begin{equation}
    \Pr(G)=p^m(1-p)^{\binom{n}{2}-m}.
\end{equation}
The first factor is the probability that its $m$ edges are present, while the second is the probability that all remaining possible edges are absent. The expected number of edges and the average degree are
\begin{equation}
    \avg{m}=\binom{n}{2}p, \qquad \avg{k}=(n-1)p.
\end{equation}
The degree of a single node follows a binomial distribution,
\begin{equation}
    P(k)=\binom{n-1}{k}p^k(1-p)^{n-1-k}.
\end{equation}
There are $n-1$ possible neighbours, and the formula just gives the probability that exactly $k$ of the corresponding edges are present. If we let $n$ become large while keeping $z=(n-1)p$ finite, the distribution approaches
\begin{equation}
    P(k)=e^{-z}\frac{z^k}{k!},
\end{equation}
which is a Poisson distribution with average $z$.

\begin{figure}[t]
    \centering
    \includegraphics[width=0.8\textwidth]{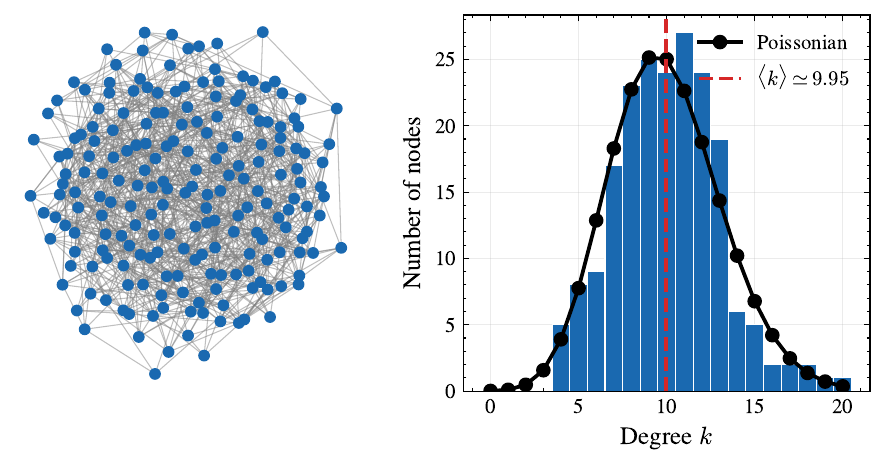}
    \caption[An Erdős--Rényi network and its degree distribution]{An example of a $G(n,p)$ network and its degree distribution. A useful choice is $n=200$ and $p=0.05$, which gives an average degree close to 10.}
    \label{fig2:erdos-renyi-example}
\end{figure}

\paragraph{Emergence of a large component}
\Cref{fig2:erdos-renyi-example} shows this distribution. Most nodes have a degree close to the average, and nodes with a very large degree are rare. At $z>1$, a component containing a finite fraction of the nodes first appears. We return to this example in \Cref{sec2:percolation-complex-networks}.

\subsection{Small-World Networks}
\label{sec2:watts-strogatz}

Random graphs can produce short paths, but they miss various features of real networks. Your friends are often friends with one another, giving high local clustering, while only a few more distant contacts may be needed to connect you to a much larger social network.

\paragraph{Rewiring construction and small-world properties}
The Watts--Strogatz model gives a simple construction with both properties. We start from a ring in which every node is connected to a fixed number of its nearest neighbours~\cite{1998watts}. Every edge is then rewired with probability $\beta$. For $\beta=0$ the network remains completely regular. For $\beta=1$ most of the original structure has been replaced by random long-range connections.

\begin{figure}[t]
    \centering
    \includegraphics[width=0.8\textwidth]{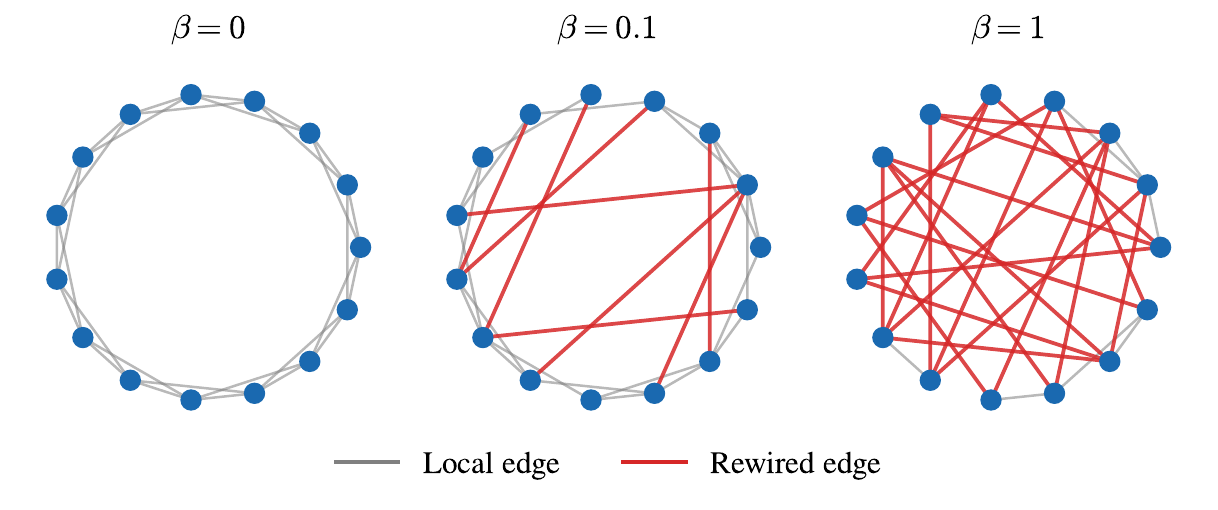}
    \caption[From a regular ring to a small-world network]{Watts--Strogatz networks for increasing rewiring probability $\beta$. A few long-range edges shorten paths while much of the local structure remains visible.}
    \label{fig2:small-world-rewiring}
\end{figure}

For small $\beta$, the network already shows the small-world effect. A single rewired edge can act as a shortcut between two distant regions of the ring. With only a few such shortcuts, the average path length decreases while the clustering coefficient remains relatively large.

\paragraph{Why average degree is not enough}
This example shows why the average degree is not enough to describe a network. Rewiring preserves the number of nodes and edges, so it also preserves the average degree. It can still change the distance between far-away nodes.

\subsection{Preferential Attachment and Heterogeneous Degree Distributions}
\label{sec2:barabasi-albert}

\paragraph{Real-world networks and scale-free distributions}
The Poisson distribution of an Erdős--Rényi network is rather narrow. Many real networks, instead, contain a large number of nodes with few links and a small number of hubs with many links~\cite{2002albert}. An airline network gives a simple example: many airports have only a few routes, while large hubs are connected to many more airports than most of the other nodes.

These real-world networks have a power-law degree distribution over some range of degrees,
\begin{equation}
    P(k)\sim k^{-\gamma}.
\end{equation}
Networks with this type of distribution are commonly called scale-free. The exponent $\gamma$ is usually between 2 and 3, and the distribution is much broader than a Poisson distribution with the same average degree.

\paragraph{Preferential attachment}
Barabási and Albert introduced a model with this scale-free behaviour in 1999~\cite{1999barabasi}. The network grows by adding new nodes one at a time. Each new node creates $m$ edges, but it does not select the old nodes uniformly. The probability of connecting to node $i$ is
\begin{equation}
    \Pi(i)=\frac{k_i}{\sum_j k_j}.
\end{equation}
A node that already has many neighbours is more likely to receive another connection. This rule is called \emph{preferential attachment}.

\begin{figure}[t]
    \centering
    \includegraphics[width=0.8\textwidth]{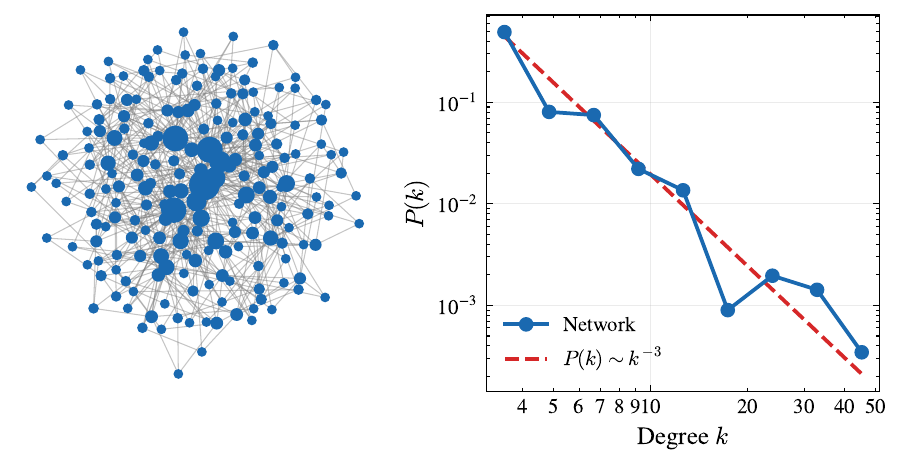}
    \caption[A preferential-attachment network and its degree distribution]{An example of a Barabási--Albert network together with its degree distribution on logarithmic axes. The broad distribution is produced by a few large hubs.}
    \label{fig2:preferential-attachment-example}
\end{figure}

For the standard model, the degree distribution behaves asymptotically as
\begin{equation}
    P(k)\sim k^{-3}.
\end{equation}
The difference from the Erdős--Rényi case is visible in \Cref{fig2:preferential-attachment-example}. The distribution is much broader and the network contains hubs whose degree is far above the average.

\paragraph{A note about scale-free claims}
Power laws have been reported in several biological, technological, and social systems. A broad distribution alone does not prove that a network is scale-free, and distinguishing between heavy-tailed distributions requires suitable statistical tests~\cite{2009clauset}. Large empirical studies also show that real networks are not universally scale-free~\cite{2019broido}. The relevant feature here is degree heterogeneity, because it changes both percolation and robustness.

\subsection{The Configuration Model}
\label{sec2:configuration-model}

\paragraph{Fixed degree sequence}
The models considered so far generate a degree distribution as a consequence of their construction. Sometimes we want to do the opposite: choose the degree of every node first, and then build an otherwise random graph with those degrees. This is the idea of the configuration model~\cite{2001newman}.

\paragraph{Stub matching}
Suppose, for example, that five nodes should have degrees $(3,2,2,2,1)$. We attach the corresponding number of half-edges, usually called stubs, to each node. There are ten stubs in total, so we can pair them at random to obtain five edges. Every pairing gives a possible realization with the prescribed degree sequence.

\begin{figure}[t]
    \centering
    \includegraphics[width=0.9\textwidth]{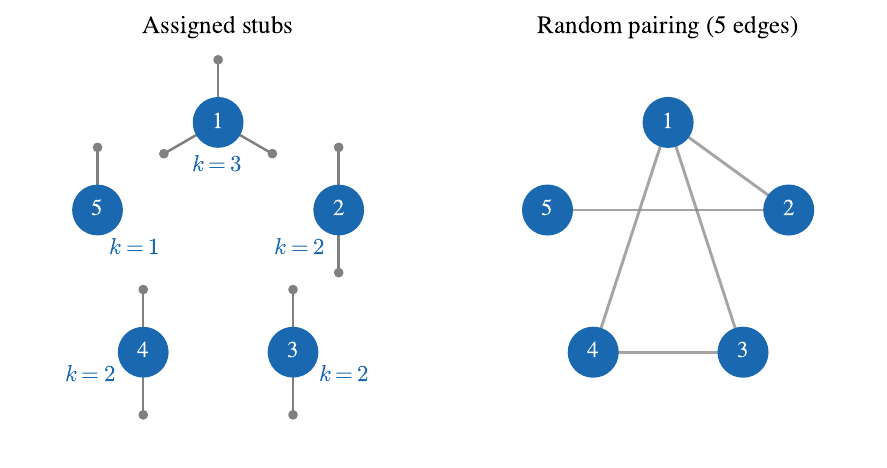}
    \caption[Construction of a configuration-model network]{The configuration model in two steps: nodes with an assigned number of stubs, followed by one random pairing of those stubs.}
    \label{fig2:configuration-model}
\end{figure}

The construction is illustrated in \Cref{fig2:configuration-model}. In a finite graph, the random pairing can join two stubs of the same node or create more than one edge between a pair of nodes. The resulting graph can contain self-loops and multiple edges. Depending on the application, we can keep them or reject those pairings.

\paragraph{Why the configuration model is useful}
The configuration model can reproduce essentially any fixed degree distribution $P(k)$ while remaining random in every other respect. Under suitable conditions, a large realization is locally tree-like: loops are unlikely in a small neighbourhood. This property is useful for analytical calculations. In \Cref{sec2:percolation-complex-networks} we use the model to see how degree heterogeneity changes the percolation threshold.

\section{Percolation Theory}
\label{sec2:percolation-theory}

\paragraph{Physical picture}
Percolation theory was originally introduced to describe transport through a random medium~\cite{1957broadbent,1957hammersley}. A simple way to picture the problem is to imagine pouring water on a porous material. If the pores are poorly connected, the water remains trapped. If enough passages are available, instead, it can find a path through the material and emerge from the other side. The change between these two behaviours is sudden and it is called the percolation transition~\cite{1999grimmett}.

\begin{figure}[t]
    \centering
    \includegraphics[width=0.9\textwidth]{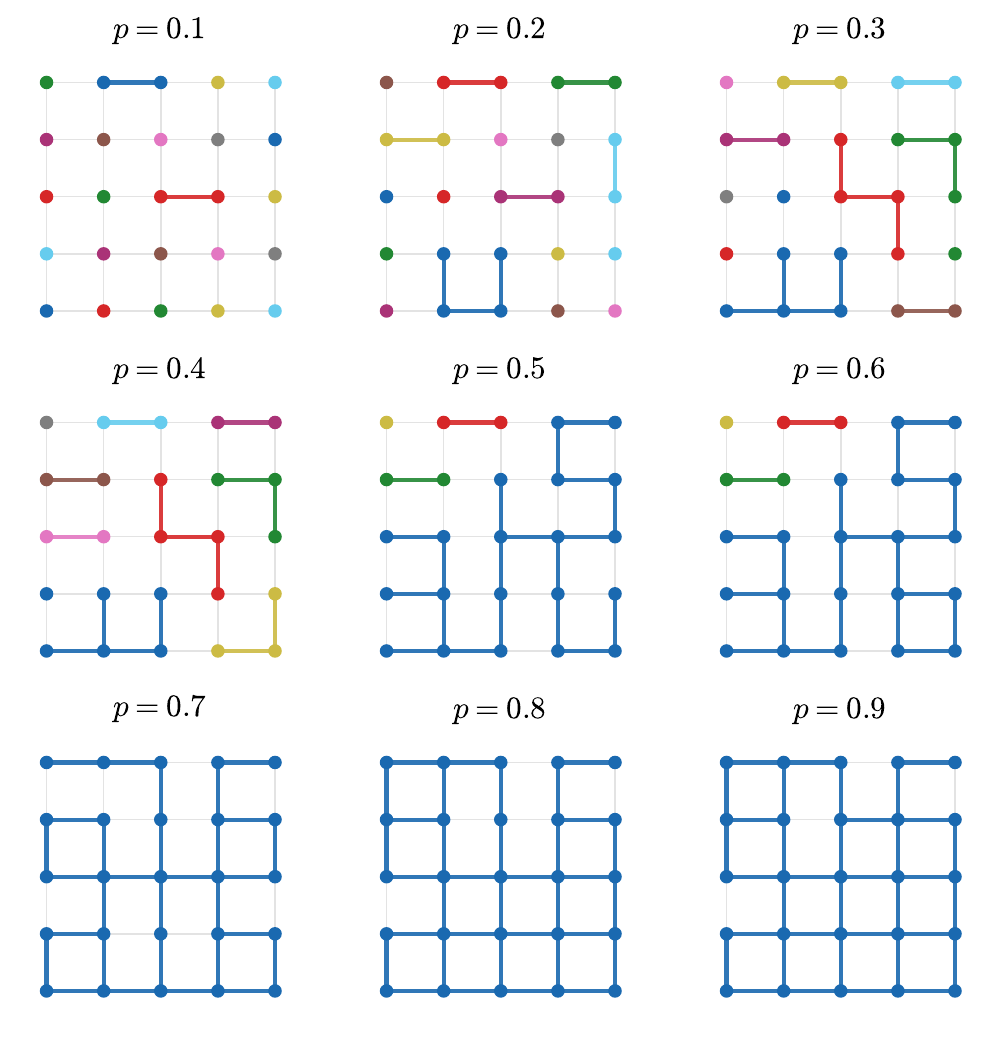}
    \caption[Bond percolation on a square lattice]{Nine bond-percolation realizations of the same square lattice for increasing edge probability $p=0.1,0.2,\ldots,0.9$. Occupied bonds and the connected clusters they form are distinguished by colour.}
    \label{fig2:bond-percolation-example}
\end{figure}

\paragraph{Definition of bond and site percolation}
A more mathematical way to define this transition is to assign a probability $p$ to every edge of a network. With probability $p$ the edge is kept; otherwise it is removed. For small $p$ most edges are removed, while for larger $p$ most of them are present, as shown in \Cref{fig2:bond-percolation-example}.

This process is called \emph{bond percolation}. At low $p$ we find many small groups of connected nodes, called clusters. As $p$ increases, these clusters merge and it becomes possible to cross the lattice from one side to the other. In \emph{site percolation}, instead, the nodes are kept with probability $p$, and removing a node also removes every edge attached to it. The two problems are defined in almost the same way, but they generally have different transition probabilities. Here, we will mostly focus on bond percolation.

\subsection{The Percolation Transition}
\label{sec2:percolation-transition}

\paragraph{Percolation threshold}
There is a critical probability $p_c$, called the \emph{percolation threshold}. Below this threshold, the edges that remain do not connect over long distances, while above it, they do. For an infinite lattice, this change is perfectly sharp.

\paragraph{Infinite-cluster probability}
We write it in a more rigorous way by selecting a reference node $v$ and defining
\begin{equation}
    \theta(p)=\Pr(v\leftrightarrow\infty),
\end{equation}
which is the probability that $v$ belongs to an infinite connected cluster. The threshold is then
\begin{equation}
    p_c=\inf\left\{p:\theta(p)>0\right\}.
\end{equation}
Below $p_c$ only finite clusters are present. Above it, an infinite cluster exists with nonzero probability~\cite{1999grimmett}.

\paragraph{Finite networks and spanning}
In a numerical simulation the network is always finite, so it cannot contain a truly infinite cluster. We then look at the largest connected component and define the percolation strength
\begin{equation}
    P_\infty(p,n)=\frac{\avg{|\mathcal{C}_{\max}|}}{n}.
\end{equation}
This is simply the average fraction of nodes belonging to the largest cluster. When a giant component emerges, \Cref{eq2:giant-component} implies that $P_\infty > 0$ in the large-network limit. Another useful quantity is the spanning probability, namely the probability that at least one cluster joins two opposite sides of the lattice.

\begin{figure}[t]
    \centering
    \includegraphics[width=0.5\textwidth]{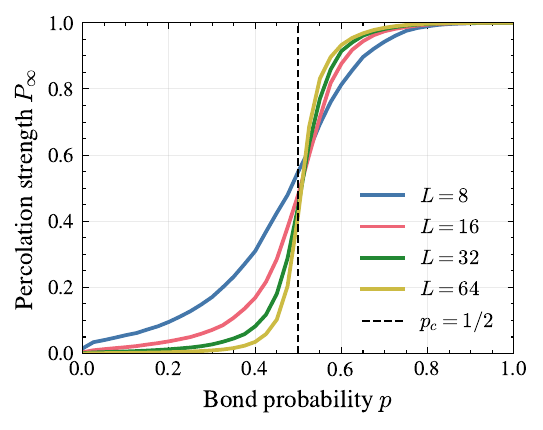}
    \caption[Percolation strength around the transition]{The percolation strength $P_\infty$ as a function of $p$ for several finite square lattices. The curves become sharper close to $p_c$ as the lattice size increases.}
    \label{fig2:percolation-transition}
\end{figure}

\paragraph{Percolation transition and critical exponents}
The typical behaviour is shown in \Cref{fig2:percolation-transition}. For small $p$, the largest cluster contains only a small part of the system. For large $p$, instead, it contains a finite fraction of all nodes that quickly becomes the entire system. The change becomes sharper as the lattice grows and approaches the ideal phase transition in the infinite-size limit.

Close to a continuous transition, the percolation strength behaves as
\begin{equation}
    P_\infty(p)\sim(p-p_c)^\beta, \qquad p>p_c,
\end{equation}
while the characteristic correlation length diverges according to
\begin{equation}
    \xi\sim|p-p_c|^{-\nu}.
\end{equation}
The correlation length gives the typical linear size over which nodes belong to the same cluster. At the transition there is no longer a single characteristic cluster size. The exponents $\beta$ and $\nu$ depend on the universality class, rather than on every microscopic detail of the lattice. Lattices in the same universality class share these exponents.

\subsection{Percolation on Regular Lattices}
\label{sec2:lattice-percolation}

\paragraph{One-dimensional chain and square lattice}
The value of the threshold depends on the topology of the underlying graph.

\begin{example}[Bond percolation on a one-dimensional chain]
    In an infinite one-dimensional chain, any missing bond cuts the chain into two pieces, and for every $p<1$ an infinite chain will almost surely contain such gaps. Every edge must be present:
    \begin{equation}
        p_c^{\mathrm{1D}}=1.
    \end{equation}
\end{example}

The situation changes in two dimensions because there can be alternative routes around a missing edge. On a square lattice, for example, two nodes can still be connected by going around the other three sides of a square. This redundancy is why two-dimensional lattices percolate at probabilities smaller than one.

\begin{figure}[t]
    \centering
    \includegraphics[width=\textwidth]{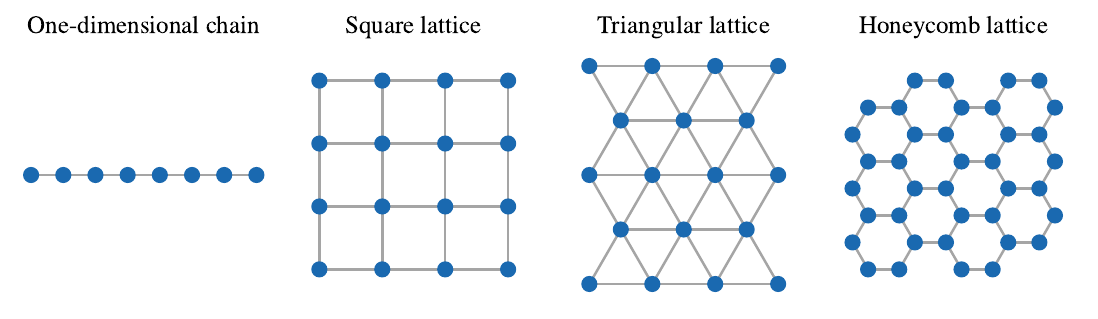}
    \caption[Regular lattices used in percolation theory]{The one-dimensional chain, square lattice, triangular lattice, and honeycomb lattice, with a small number of unit cells shown for each case.}
    \label{fig2:regular-lattices}
\end{figure}

\paragraph{Exact thresholds for regular lattices}
The lattices discussed below are shown in \Cref{fig2:regular-lattices}. For bond percolation on the square lattice, the exact threshold is
\begin{equation}
    p_c^{\mathrm{square}}=\frac{1}{2},
\end{equation}
as established by Kesten~\cite{1980kesten}. The triangular and honeycomb lattices are dual to one another, and their bond thresholds are
\begin{align}
    p_c^{\mathrm{triangle}} &= 2\sin\left(\frac{\pi}{18}\right)\simeq0.347296,\\
    p_c^{\mathrm{honeycomb}} &= 1-2\sin\left(\frac{\pi}{18}\right)\simeq0.652704.
\end{align}
Their sum is equal to one~\cite{1964sykes}. The triangular lattice has more alternative paths and a smaller threshold, while the honeycomb lattice has fewer edges at each node and needs a larger occupation probability.

Some representative values are collected in \Cref{tab:percolation-thresholds}. The table also shows that bond and site percolation need not have the same threshold, even when they are defined on the same lattice.

\begin{table}[t]
    \centering
    \begin{tabular}{lcc}
        \toprule
        Lattice & Site percolation & Bond percolation \\
        \midrule
        One-dimensional chain & $1$ & $1$ \\
        Square & $\simeq0.5927460508$ & $1/2$ \\
        Triangular & $1/2$ & $2\sin(\pi/18)$ \\
        Honeycomb & $\simeq0.69704$ & $1-2\sin(\pi/18)$ \\
        \bottomrule
    \end{tabular}
    \caption[Representative percolation thresholds for regular lattices]{Representative site- and bond-percolation thresholds for regular lattices. The square-lattice site threshold is numerical~\cite{2015jacobsen}, while the listed two-dimensional bond thresholds are exact~\cite{1964sykes,1980kesten}.}
    \label{tab:percolation-thresholds}
\end{table}

\subsection{Finite-Size Effects and Numerical Percolation}
\label{sec2:finite-size-percolation}

\paragraph{Thermodynamic limit and finite-size effects}
The sharp transition described above exists only in the thermodynamic limit. A finite lattice has neither an infinite cluster nor a perfectly sharp threshold. Instead, the change in $P_\infty$ is rounded over a range of probabilities, as we saw in \Cref{fig2:percolation-transition}.

Finite-size scaling tells us how this rounded transition approaches the infinite-system result. For a lattice with linear size $L$, one can write
\begin{equation}
    P_\infty(p,L)=L^{-\beta/\nu}\mathcal{F}\left[(p-p_c)L^{1/\nu}\right],
\end{equation}
where $\mathcal{F}$ is a scaling function. Increasing $L$ narrows the region around $p_c$. We can use this relation to estimate the threshold and the critical exponents from simulations of finite lattices.

\paragraph{The Newman--Ziff algorithm}
One useful numerical method is the Newman--Ziff algorithm~\cite{2001newmana}. We start from a graph with no occupied bonds and add the bonds one at a time in a random order. Every time a bond is added, we only have to check whether it joins two previously separate clusters. A union--find data structure can keep track of this operation very efficiently, making the algorithm particularly effective for percolation simulations.

Suppose the original graph has $M$ bonds, and let $Q_n$ be an observable measured after exactly $n$ of them have been occupied. After averaging over many random orders, the observable in the usual ensemble with occupation probability $p$ is
\begin{equation}
    Q(p)=\sum_{n=0}^{M}\binom{M}{n}p^n(1-p)^{M-n}Q_n.
\end{equation}
The binomial factor is the probability of having exactly $n$ occupied bonds. This means that one sweep through all bond numbers gives us the behaviour for the full interval $0\leq p\leq1$, rather than requiring an independent simulation for every value of $p$.

\subsection{Percolation in Complex Networks}
\label{sec2:percolation-complex-networks}

\paragraph{Degree heterogeneity}
The same percolation problem can be studied on a complex network. Unlike a regular lattice, its nodes do not all have the same number of neighbours. Some are poorly connected, others are hubs, and different regions can contain different numbers of alternative paths. The threshold then depends on the degree distribution and on other global properties of the network~\cite{2008dorogovtsev,2021li,2017duminil-copin}.

\paragraph{Generating functions}
The configuration model gives a simple example because it can be solved using generating functions~\cite{2001newman,2000callaway}. Let $P(k)$ be the degree distribution and define
\begin{equation}
    G_0(x)=\sum_{k=0}^{\infty}P(k)x^k.
\end{equation}
If we select a node uniformly, its degree is distributed according to $P(k)$. If we reach it by following a random edge, instead, a node with degree $k$ is $k$ times more likely to be reached than a node with degree 1. The number of other edges available after arriving at that node is described by
\begin{equation}
    G_1(x)=\frac{G_0'(x)}{G_0'(1)}=\sum_k\frac{kP(k)}{\avg{k}}x^{k-1}.
\end{equation}

We now keep every edge independently with probability $p$. Let $u$ be the probability that, after choosing an edge and following its direction, we do not reach the giant occupied component. There are two ways this can happen. The selected edge is absent with probability $1-p$, or the edge is present but all the remaining branches also fail. We then get
\begin{equation}
    u=1-p+p\,G_1(u).
    \label{eq2:percolation-self-consistency}
\end{equation}

\paragraph{Giant-component size and percolation threshold}
A node with degree $k$ lies outside the giant component when all its $k$ branches fail, which has probability $u^k$. Averaging over the degree distribution gives the fraction $S$ of nodes in the giant component:
\begin{equation}
    S=1-G_0(u).
\end{equation}

To find the threshold, we expand \Cref{eq2:percolation-self-consistency} around the solution $u=1$, which corresponds to the absence of a giant component. This gives the following result for an uncorrelated, locally tree-like configuration model.

\begin{proposition}[Bond-percolation threshold of the configuration model]
    \label{th2:configuration-percolation-threshold}
    A giant occupied component appears when
    \begin{equation}
        p\, G_1'(1)>1.
    \end{equation}
    Hence, when $G_1'(1)>1$, the bond-percolation threshold is
    \begin{equation}
        p_c=\frac{1}{G_1'(1)}=\frac{\avg{k}}{\avg{k^2}-\avg{k}}.
        \label{eq2:configuration-percolation-threshold}
    \end{equation}
\end{proposition}

This result shows directly that the average degree is not enough. The threshold also depends on $\avg{k^2}$, which measures how broad the degree distribution is.

\paragraph{The Molloy--Reed criterion}
The same condition can be written without using the generating functions. For the original network, where $p=1$, a giant component exists when
\begin{equation}
    \sum_k k(k-2)P(k)=\avg{k^2}-2\avg{k}>0.
\end{equation}
This is known as the Molloy--Reed criterion~\cite{1995molloy}. A simple way to understand it is to follow a randomly selected edge. The node reached in this way has, on average,
\begin{equation}
    \frac{\avg{k(k-1)}}{\avg{k}}
\end{equation}
other edges that can continue the path. A giant component can grow only when this number is larger than one. If every edge is kept with probability $p$, the average number of available branches is multiplied by $p$, and the condition gives again \Cref{eq2:configuration-percolation-threshold}.

\paragraph{Erdős--Rényi networks}
The Erdős--Rényi model gives a concrete application of the configuration-model result.

\begin{example}[Bond percolation on an Erdős--Rényi network]
    For an Erdős--Rényi network with average degree $z$, the Poisson distribution gives
    \begin{equation}
        \avg{k^2}-\avg{k}=z^2.
    \end{equation}
    For $z>1$, the percolation threshold is
    \begin{equation}
        p_c=\frac{1}{z},
    \end{equation}
    and the size of the giant component satisfies
    \begin{equation}
        S=1-e^{-zpS}.
    \end{equation}
    If $p=1$, no additional edges are removed and the transition occurs at $z=1$, exactly as in the ordinary Erdős--Rényi model.
\end{example}

\paragraph{Broad degree distributions}
The situation changes significantly when the degree distribution is broad. From \Cref{eq2:configuration-percolation-threshold}, if $\avg{k^2}$ becomes large while $\avg{k}$ remains finite, the percolation threshold decreases. In the ideal infinite and uncorrelated configuration model, a power-law degree distribution $P(k)\sim k^{-\gamma}$ with $2<\gamma\leq3$ has a divergent second moment and therefore gives $p_c\rightarrow0$ in the thermodynamic limit. 

\begin{figure}[t]
    \centering
    \includegraphics[width=\textwidth]{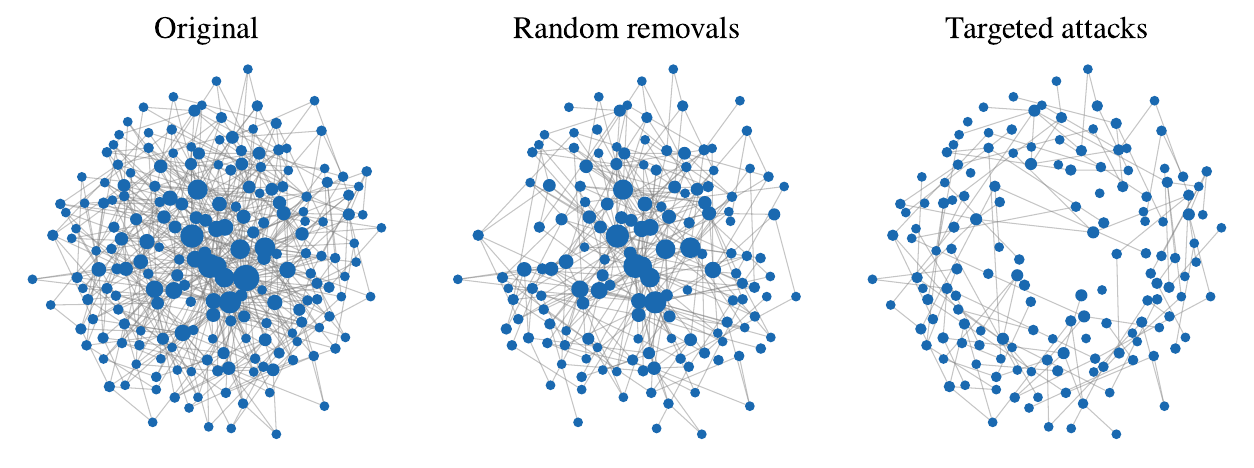}
    \caption[Random failures and targeted attacks in a heterogeneous network]{A heterogeneous network before and after random or targeted node removal. Under random failures, most removed nodes have a small degree and the hubs are likely to remain. A targeted attack, instead, removes the highest-degree nodes first and can rapidly destroy the main connections between different parts of the network.}
    \label{fig2:random-targeted-attacks}
\end{figure}

\paragraph{Random failures and targeted attacks}
A closely related question is what happens when nodes, rather than edges, are removed from the network. Broad degree distributions behave very differently depending on how these nodes are selected, as illustrated in \Cref{fig2:random-targeted-attacks}. Intuitively, the presence of hubs creates many alternative paths through the network, making random failures less effective at destroying global connectivity. This is because most selected nodes have a relatively small degree and the few hubs are likely to survive~\cite{2000cohen}.

Under a targeted attack, instead, the highest-degree nodes are removed first, eliminating precisely the nodes that provide many of the alternative paths through the network~\cite{2000albert}. The same degree heterogeneity that makes the network robust against random failures can therefore make it particularly vulnerable to targeted removal.

\paragraph{Limits of the configuration-model result}
The result in \Cref{eq2:configuration-percolation-threshold} is not universal. Its derivation assumes a locally tree-like network without non-trivial degree correlations. Clustering, spatial constraints, community structure, degree correlations, multilayer organization, or heterogeneous occupation probabilities can all modify the percolation transition~\cite{2021li}. These features naturally appear in realistic networks, and the last case will be particularly important in the next chapter, where different quantum states associated with the edges will lead to different singlet-conversion probabilities.

\section{From Complex Networks to Quantum Networks}
\label{sec2:complex-to-quantum}

Up to now, we have described classical networks and their percolation properties. We have seen how a complicated system can be reduced to a graph and then characterized through its topology, connectivity, heterogeneity, and transport properties using a small set of mathematical tools.

The interesting point is that the same language can also be used to study quantum systems~\cite{2019biamonte,2024nokkalaa}. A quantum network can again be represented as a graph, where the nodes describe local quantum systems and the edges describe the quantum resources shared between them. In \Cref{ch:ent-perc}, for example, each edge will correspond to a bipartite entangled state, while its singlet-conversion probability will determine the probability of obtaining an occupied bond. Once this correspondence is established, the problem of distributing entanglement across the quantum network can be studied using the percolation tools introduced in this chapter.

This is one of the central ideas of this thesis. A direct description of a many-body quantum system is generally expensive: the dimension of its Hilbert space grows exponentially with the number of subsystems, and so does the cost of simulating it on a classical computer. If, instead, one can identify a suitable mapping between the relevant quantum properties and a classical network, then we can use the extensive toolbox of complex networks to study quantities that can then be mapped back to the original quantum system. Quantities such as connectivity, robustness, heterogeneity, or the emergence of large-scale structures may give us relevant insights into the physical quantum problem.

The same philosophy will appear again later in \Cref{ch:correlation-qml} in a different setting. There, networks will not represent physical communication links, but correlations between different parts of a quantum system. In both cases, the network provides a reduced description of an otherwise much more complicated quantum structure, allowing us to study some of its properties using classical graph-theoretical tools.

A natural generalization of graphs is given by hypergraphs, in which a single connection is not restricted to a pair of nodes but can involve multiple nodes at the same time. Hyperedges can provide a natural representation of genuinely multipartite relations between quantum systems, such as entanglement. A discussion of hypergraphs is beyond the scope of this thesis, and the study of their percolation properties is still developing~\cite{2024bianconi}.

%% file: chapters/3-ent-perc.tex
\chapter{Entanglement Percolation in Heterogeneous Networks}
\label{ch:ent-perc}

The previous chapter introduced percolation as a problem involving transport and connectivity: links are kept or removed at random and, above a critical occupation probability, a giant connected component appears. We will now move into quantum information. Here, we will focus on quantum networks that consist of spatially separated nodes capable of performing local quantum operations, while the edges represent quantum states shared between them~\cite{2019biamonte}. The problem is then to understand whether these imperfect resources and local operations can be used to establish maximal entanglement between distant parts of the network.

Reliable long-distance entanglement distribution is one of the central challenges behind the development of a future Quantum Internet~\cite{2008kimble,2018wehner}. Experimental quantum networks have already been demonstrated on increasingly large and heterogeneous platforms~\cite{2023ramakrishnan,2022wei,2020joshi,2020brekenfeld,2024thomas}, and distributed entanglement is a resource for tasks ranging from quantum cryptography and key distribution to teleportation, dense coding, conference key agreement, and more recently distributed quantum-information processing~\cite{1991ekert,2014bennett,2014lo,1993bennett,1992bennett,2020murta,2025nguyen}. The difficulty is that loss and decoherence make the direct generation of high-quality entanglement over long distances increasingly demanding~\cite{2017yin,2022neumann}.

Quantum repeaters address this problem by dividing a long channel into shorter elementary links and connecting the resulting resources through operations at intermediate nodes~\cite{1997cirac,1998briegel,1999dur}. Entanglement purification or concentration can also trade several imperfect pairs for fewer pairs with more useful entanglement~\cite{1996bennetta,1996bennett,1996bennettb,1996deutsch,2000lewenstein}. These strategies have shown good experimental results, but they also face rate, loss, fidelity, and resource limitations~\cite{2017pirandola,2022winnel}. Multiplexed architectures provide another route to increase the number of simultaneously available entangled links~\cite{2025ruskuc}.

In this chapter we focus on a different approach: \emph{entanglement percolation}~\cite{2007acin,2008perseguers,2009cuquet,2009lapeyre,2013perseguers,2016siomau,2023menga,2024wang}. Instead of selecting a single one-dimensional route in advance, one exploits the many alternative paths present in a network. The amount of initial entanglement and the network topology then determine whether maximally entangled pairs can form a connected structure over arbitrarily long distances. This also makes entanglement percolation a natural meeting point between quantum information and the complex-network tools introduced in \Cref{ch:complex-networks} as the robustness of the underlying architecture itself becomes part of the entanglement-distribution problem~\cite{2018das}.

\paragraph{Chapter outline}
We first introduce the standard homogeneous network setting in \Cref{sec3:ent-perc-networks}, in which every edge contains the same partially entangled pure state. This gives the Classical Entanglement Percolation (CEP) protocol and its extension, Quantum Entanglement Percolation (QEP). We then relax the assumption of identical links and study heterogeneous quantum networks in \Cref{sec3:heterogeneous-ent-perc}. We will see that this heterogeneity affects CEP and QEP in very different ways. This more realistic setting is motivated by several physical effects: optical links have different lengths and losses, distributed quantum memories can have link-dependent efficiencies, and disorder can generate spatially nonuniform entanglement~\cite{2018wehner,2025meng,2026cirigliano}. We examine a physical example of heterogeneity in \Cref{sec3:physical-heterogeneity}, then discuss the results and future perspectives in \Cref{sec3:ent-perc-discussion}.

\section{Entanglement Percolation in Quantum Networks}
\label{sec3:ent-perc-networks}

Here we study entanglement percolation in its standard setting, in which every edge of the network contains the same partially entangled state. We review the quantum information basics of entanglement manipulation in \Cref{sec3:entanglement-manipulation}, then discuss the mapping between entanglement distribution and percolation in \Cref{sec3:classical-ent-perc}. We end with \Cref{sec3:quantum-ent-perc}, where local quantum operations reduce the initial resources required by the protocol.

\subsection{Entanglement Manipulation}
\label{sec3:entanglement-manipulation}

\paragraph{Local operations and classical communication}
Consider two distant laboratories $A$ and $B$. Both are allowed to perform local quantum operations on their respective systems and can also communicate classical information to each other. Everything that can be decomposed into these two actions falls under the umbrella of Local Operations and Classical Communication (LOCC)~\cite{2010nielsen,2014chitambar,2019chitambar}. LOCCs are the free operations when entanglement is treated as a resource: they cannot create entanglement between initially unentangled parties, but they can transform entangled states in several useful ways.

\paragraph{Majorization and deterministic transformations}
Let
\begin{equation}
    \ket\psi = \sum_{i=1}^d \sqrt{\lambda_i^\psi} \ket{i}_A \ket{i}_B, \qquad \lambda_1^\psi \geq \ldots \geq \lambda_d^\psi,
\end{equation}
be the Schmidt decomposition of a pure bipartite state. Deterministic transformations between pure bipartite states are characterized by majorization~\cite{1997bhatia,2011marshall,2001nielsen}. Given two ordered Schmidt vectors, we write $\lambda^\psi\prec\lambda^\phi$ when
\begin{equation}
    \sum_{i=1}^k \lambda_i^\psi \leq \sum_{i=1}^k \lambda_i^\phi, \qquad
    k=1, \ldots, d,
\end{equation}
with equality for $k=d$.

\begin{theorem}[Nielsen's theorem]
    \label{th3:nielsen}
    Consider two pure bipartite states $\ket{\psi}$ and $\ket{\phi}$ with ordered Schmidt vectors $\lambda^\psi$ and $\lambda^\phi$. The deterministic transformation $\ket{\psi}\rightarrow\ket{\phi}$ can be performed by LOCC if and only if $\lambda^\psi\prec\lambda^\phi$~\cite{1999nielsen}.
\end{theorem}

Nielsen's theorem tells us when an entanglement transformation is possible deterministically using LOCC, and also shows that entanglement cannot be increased in this way. For example, entanglement distillation~\cite{2000lewenstein} starts with $N$ partially entangled states $\ket{\psi}^{\otimes N}$ and produces a state $\ket{\phi}$ with stronger entanglement, provided that $\lambda^{\psi^{\otimes N}} \prec \lambda^\phi$. For a maximally entangled state (also called a singlet), we have
\begin{equation}
    \lambda^{\Psi^-} = \left(\frac12,\frac12\right) \prec \lambda^\psi, \qquad
    \forall \ket{\psi}\neq\ket{\Psi^-},
\end{equation}
which means that we can transform a singlet into any other state, but we can never deterministically transform a partially entangled state into a singlet~\cite{2014chitambar}.

\paragraph{SLOCC and the singlet-conversion probability}
Another possibility is what is called ``gambling with entanglement''. We try to convert a partially entangled state into a more entangled one, accepting that the transformation succeeds only with a certain probability. If it fails, we end up with a product state. Such transformations belong to the class of stochastic LOCC (SLOCC) operations~\cite{1999lo}.

Vidal generalized Nielsen's result and derived the maximum probability of converting one pure bipartite state into another using the optimal SLOCC protocol~\cite{1999vidal}.

\begin{theorem}[Vidal's formula]
    \label{th3:vidal}
    For two pure bipartite states $\ket{\psi}$ and $\ket{\phi}$ with $d$ ordered Schmidt coefficients, the optimal SLOCC conversion probability is
    \begin{equation}
        p(\psi\rightarrow\phi) = \min_{k=1,\ldots,d}
        \frac{\sum_{i=k}^d \lambda_i^\psi}{\sum_{i=k}^d\lambda_i^\phi}.
        \label{eq3:vidal}
    \end{equation}
\end{theorem}

For the two-qubit state $\ket{\omega} = \sqrt{\lambda_1^\omega}\ket{00}+\sqrt{\lambda_2^\omega}\ket{11}$, where $\lambda_1^\omega\geq\lambda_2^\omega$, Vidal's formula gives the optimal probability of conversion into a Bell pair:
\begin{equation}
    p_\omega = p(\omega\rightarrow\Psi^-)
    = \min \left\{
        \frac{\lambda_1^\omega + \lambda_2^\omega}{\frac12 + \frac12},
        \frac{\lambda_2^\omega}{\frac12}
    \right\} = 2\lambda_2^\omega.
    \label{eq3:scp}
\end{equation}
We call $p_\omega$ the \emph{singlet-conversion probability} (SCP). It is zero for a product state and one for a maximally entangled state, so it gives a convenient entanglement measure. The optimal single-copy concentration can be implemented by a local filter, as in the Procrustean method~\cite{1996bennett,1999lo}.

\begin{example}[Procrustean method for singlet-conversion probability]
    The conversion of $\ket\omega$ into a maximally entangled Bell state can be implemented using the so-called ``Procrustean method''~\cite{1996bennett}. Starting with the state $\ket\omega = \sqrt{\lambda_1} \ket{00} + \sqrt{\lambda_2} \ket{11}$, the method uses the following generalized measurement:
    \begin{equation}
        M_1 = \begin{pmatrix}
            \sqrt{\dfrac{\lambda_2}{\lambda_1}} & 0 \\
            0 & 1
        \end{pmatrix}, \qquad
        M_2 = \begin{pmatrix}
            \sqrt{1 - \dfrac{\lambda_2}{\lambda_1}} & 0 \\
            0 & 0
        \end{pmatrix}.
    \end{equation}
    These operators satisfy $M^\dagger_1 M_1 + M^\dagger_2 M_2 = I$. The POVM outcomes are
    \begin{align}
        \ket{\omega_1} &= \frac{(M_1 \otimes I) \ket{\omega}}{\sqrt{\bra{\omega}(M^\dagger_1 \otimes I)(M_1 \otimes I) \ket{\omega}}}
        = \ket{\Phi^+}, \\
        \ket{\omega_2} &= \frac{(M_2 \otimes I) \ket{\omega}}{\sqrt{\bra{\omega}(M^\dagger_2 \otimes I)(M_2 \otimes I) \ket{\omega}}}
        = \ket{00},
    \end{align}
    which have probabilities
    \begin{equation}
        p(\ket{\Phi^+}) = 2\lambda_2, \qquad
        p(\ket{00}) = 1 - 2\lambda_2.
    \end{equation}
    Here, the state $\ket{\Phi^+} = \frac{1}{\sqrt{2}} (\ket{00} + \ket{11})$ is locally equivalent to $\ket{\Psi^-}$. The SCP $p_\omega$ is then defined as $p(\ket{\Phi^+}) = p(\ket{\Psi^-})$. With probability $p(\ket{00}) = 1 - p_\omega$, instead, we are left with no entanglement at all.
\end{example}

\begin{figure}[t]
    \centering
    \includegraphics[width=0.5\textwidth]{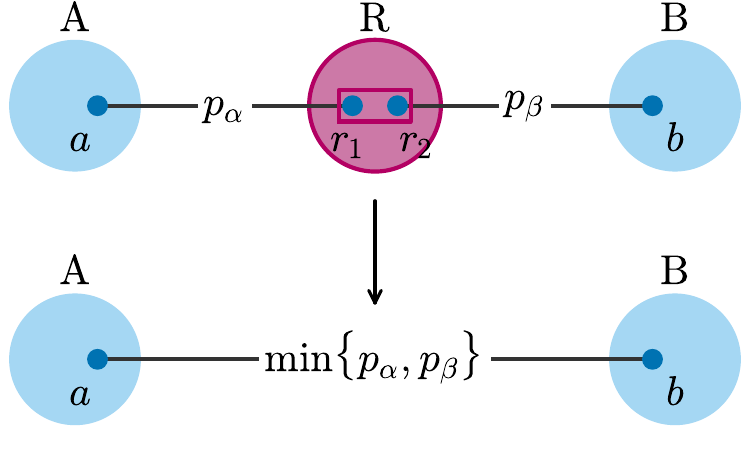}
    \caption[Entanglement swapping]{Entanglement swapping between two neighbouring links. A Bell measurement on the two systems held by the intermediate node $R$ creates a new entangled state shared by the external nodes $A$ and $B$.}
    \label{fig3:entanglement-swapping}
\end{figure}

\paragraph{Allowed operations for entanglement percolation}
In entanglement distribution, we will limit ourselves to LOCC operations. Specifically, we will mostly use two types: the SLOCC conversion discussed above and entanglement swapping~\cite{1993bennett,1993zukowski}, shown in \Cref{fig3:entanglement-swapping}. In the latter, we consider two states $\ket{\alpha}_{ar_1}$ and $\ket{\beta}_{r_2b}$ shared between three nodes $A$, $B$, and $R$. A joint Bell measurement is performed at $R$ on systems $r_1$ and $r_2$. This creates a new entangled state between $A$ and $B$, while the intermediate node is removed from the path. The resulting average SCP is given by \Cref{th3:swap-scp}.

\begin{proposition}[SCP after entanglement swapping]
    \label{th3:swap-scp}
    If two input states have singlet-conversion probabilities $p_\alpha$ and $p_\beta$, entanglement swapping followed by the optimal conversion of the resulting state yields a singlet between the external nodes with average probability~\cite{1999bose,2023zangi}
    \begin{equation}
        p_\mathrm{swap} = \min\{p_\alpha,p_\beta\},
        \label{eq3:swap-scp}
    \end{equation}
    where the average is over the Bell-measurement outcomes.
\end{proposition}

We then have two basic operations that can be used to manipulate entanglement in a network, which are summarized in the following list.
\begin{itemize}
    \item \emph{SLOCC purification:} suppose nodes $i$ and $j$ are connected by the partially entangled state $\ket{\omega}_{ij}$. The optimal SLOCC purification protocol is applied locally to the two qubits. The state is converted into a singlet $\ket{\Psi^-}_{ij}$ with probability $p_\omega$ or, if the operation is unsuccessful, into a product state with probability $1-p_\omega$.

    \item \emph{Entanglement swapping:} suppose two nodes $A$ and $B$ are connected through an intermediate node $R$, sharing states $\ket{\alpha}_{ar_1}$ and $\ket{\beta}_{r_2b}$. A joint Bell measurement is performed at $R$ on systems $r_1$ and $r_2$. This creates a new entangled state between $A$ and $B$, while the intermediate node is removed from the path. If the two initial SCPs are $p_\alpha$ and $p_\beta$, \Cref{th3:swap-scp} gives $p_\mathrm{swap}=\min\{p_\alpha,p_\beta\}$. In the homogeneous setting considered first, $p_\mathrm{swap}=p_\alpha=p_\beta$, while the minimum will be crucial in heterogeneous networks in \Cref{sec3:random-quantum-ent-perc}.
\end{itemize}

\subsection{Classical Entanglement Percolation}
\label{sec3:classical-ent-perc}

\paragraph{Quantum networks}
We begin the discussion of entanglement distribution by defining a quantum network. In this scenario, a quantum network is a graph in which the vertices represent users capable of local quantum operations and the edges represent bipartite quantum states shared between pairs of nodes~\cite{2007acin}.

\begin{figure}[t]
    \centering
    \includegraphics[width=0.4\textwidth]{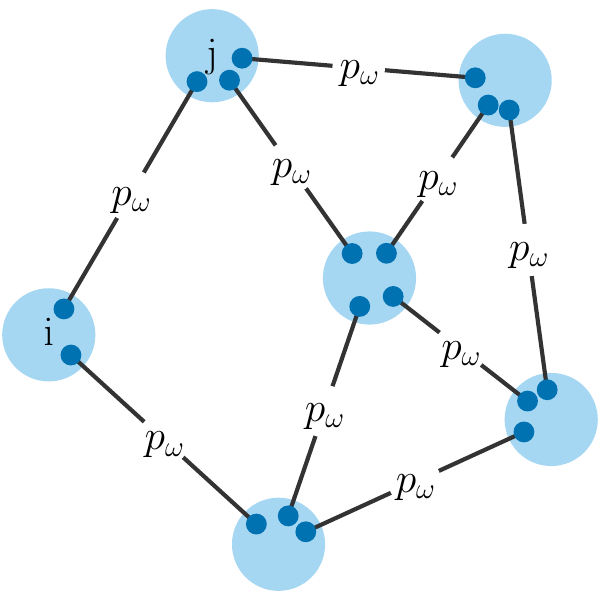}
    \caption[Quantum network of partially entangled states]{A quantum network in which every edge contains the same partially entangled state $\ket{\omega}$. Each state can be converted into a Bell pair with singlet-conversion probability $p_\omega=2\lambda_2^\omega$.}
    \label{fig3:quantum-network}
\end{figure}

As in the standard entanglement percolation problem, we start by considering the case in which every edge contains a pure two-qubit state $\ket{\omega}$, as in \Cref{fig3:quantum-network}, and has the same SCP $p_\omega$.

\begin{figure}[t]
    \centering
    \begin{subfigure}[t]{0.4\textwidth}
        \centering
        \includegraphics[width=\linewidth]{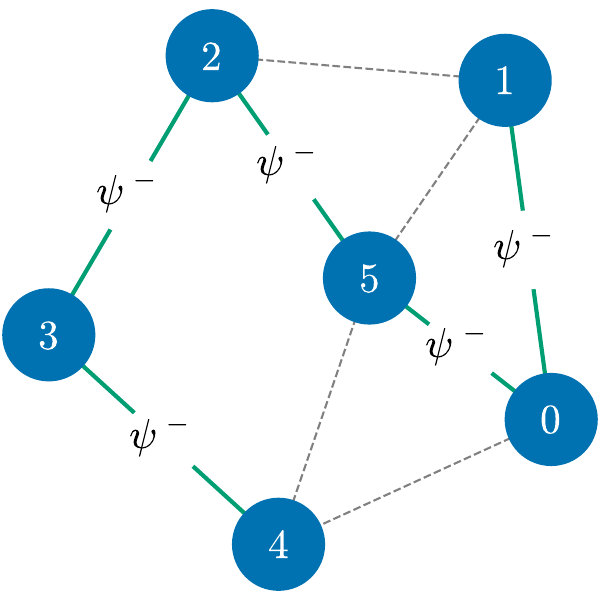}
        \caption{Network after the stochastic conversions.}
        \label{fig3:cep-purified}
    \end{subfigure}
    \hspace{2em}
    \begin{subfigure}[t]{0.4\textwidth}
        \centering
        \includegraphics[width=\linewidth]{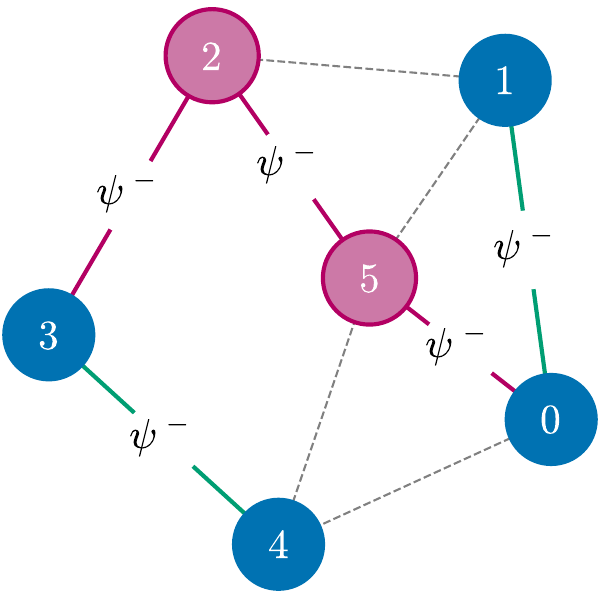}
        \caption{A connected path of Bell pairs.}
        \label{fig3:cep-path}
    \end{subfigure}
    \caption[A successful run of Classical Entanglement Percolation]{A successful realization of CEP. Each initial link is independently converted into a Bell pair or removed. Once a connected path is identified, Bell measurements on the intermediate nodes create the final maximally entangled pair between the endpoints.}
    \label{fig3:cep-run}
\end{figure}

\paragraph{The CEP protocol}
The Classical Entanglement Percolation (CEP) protocol~\cite{2007acin} consists of the following procedure. The word ``classical'' refers only to the mapping onto classical bond percolation after the local conversions; the operations themselves are quantum. A successful realization of the complete protocol is shown in \Cref{fig3:cep-run}.

\begin{enumerate}
    \item[(i)] The optimal SLOCC purification operation is applied independently to each link in the network. Every link is either successfully converted into a singlet with probability $p_\omega$ or removed from the network with probability $1-p_\omega$.

    \item[(ii)] If the initial SCP is high enough, the successful conversions generate a connected path of singlets between the desired nodes. Identifying this path requires classical communication across the network to determine which links were successfully converted. Once the path is established, entanglement swapping is applied at the intermediate nodes, generating the final singlet between the endpoints.
\end{enumerate}

\paragraph{Mapping onto bond percolation}
After the first step, the quantum problem is exactly the bond percolation problem introduced in \Cref{sec2:percolation-theory}. Every edge is independently occupied with probability $p_\omega$; otherwise, it is removed. This means that, in the thermodynamic limit, when $p_\omega > p_c$, where $p_c$ is the bond-percolation threshold of the original network, a giant component is present. Any two arbitrarily distant nodes can then be connected with strictly positive probability~\cite{2007acin,2009cuquet}. Thus,
\begin{equation}
    p^\mathrm{CEP} = p_c,
\end{equation}
which means that, with CEP, the minimum initial SCP per state required for long-range entanglement distribution in the thermodynamic limit is given by the bond-percolation threshold of the network~\cite{2013perseguers,2009lapeyre,2008perseguers,2016siomau}.

\begin{example}[CEP on the square lattice]
    For a square-lattice quantum network, the bond-percolation threshold is $p_c^{\mathrm{square}}=1/2$~\cite{1980kesten}, which means that CEP requires $p_\omega>1/2$. The quantum resource enters through $p_\omega=2\lambda_2^\omega$, while the network topology enters through $p_c$. This separation is the main reason why classical percolation theory can be imported so directly into the quantum problem.
\end{example}

\paragraph{Multigraph quantum networks}
We can also analyze CEP in networks whose nodes share multiple links. These are the multigraphs discussed briefly in \Cref{sec2:graphs-networks}. Suppose that, in our \emph{multigraph quantum network}, two neighbouring users share two identical copies of $\ket\omega$. We can use Vidal's formula in \Cref{eq3:vidal} to calculate the optimal SCP for this double link~\cite{2008perseguers}.

\begin{proposition}[SCP of a double link]
    \label{th3:double-state-scp}
    The optimal probability of converting $\ket{\omega}^{\otimes2}$ into one singlet is
    \begin{equation}
        p_{\omega^{\otimes2}}=\min\left\{1,2p_\omega-\frac{p_\omega^2}{2}\right\}.
        \label{eq3:double-state-scp}
    \end{equation}
\end{proposition}

This result can be generalized to the case of $N$-state distillation as $p_{\omega^{\otimes N}} = 2(1 - (\lambda^\omega_1)^N)$.

\paragraph{CEP for a double-bond network}
Consider a double-bond network in which every edge contains two identical copies of $\ket\omega$. The CEP protocol is applied to each double link independently. The minimum amount of entanglement per copy of the initial state is then obtained from $p_{\omega^{\otimes 2}} = p_c$. Using \Cref{eq3:double-state-scp}, we get
\begin{equation}
    p^\text{CEP, double-bond} = 2 - \sqrt{4 - 2 p_c}.
    \label{eq3:cep-double-bond}
\end{equation}
This, as expected, is always lower than the CEP threshold for a single-bond network, which is $p^\text{CEP, single-bond} = p_c$ (less initial entanglement per state is needed).

\subsection{Quantum Entanglement Percolation (QEP)}
\label{sec3:quantum-ent-perc}

\paragraph{Why CEP can be improved}
CEP is simple, but it is not optimal for many quantum networks~\cite{2007acin,2009cuquet,2011cuquet,2013perseguers}. It converts every edge independently before exploiting the topology of the network fully. Quantum Entanglement Percolation (QEP) improves on that using local quantum preprocessing to transform the graph before the percolation step.

\begin{figure}[t]
    \centering
    \begin{subfigure}[t]{0.4\textwidth}
        \centering
        \includegraphics[width=\linewidth]{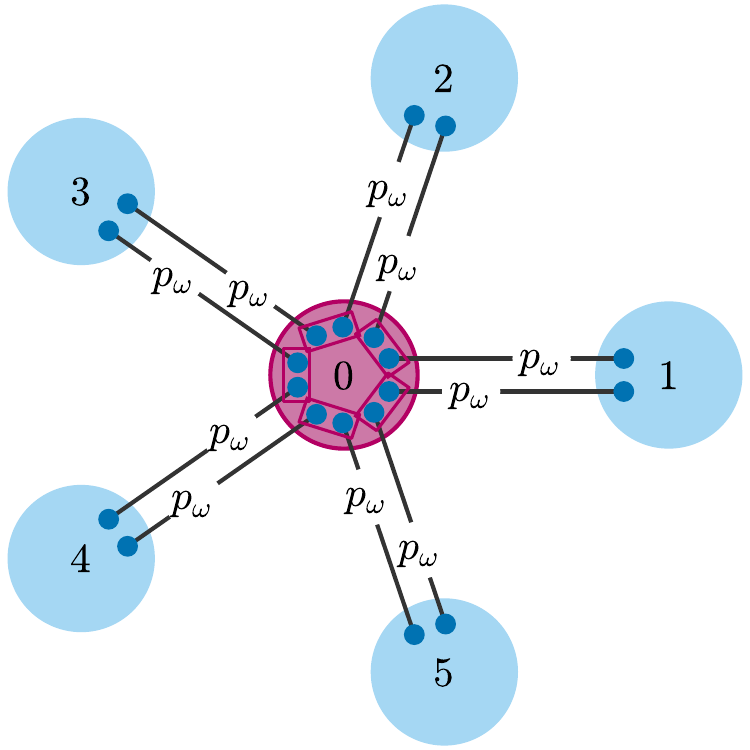}
        \caption{Initial double-bond star $S_5$.}
    \end{subfigure}
    \hspace{2em}
    \begin{subfigure}[t]{0.4\textwidth}
        \centering
        \includegraphics[width=\linewidth]{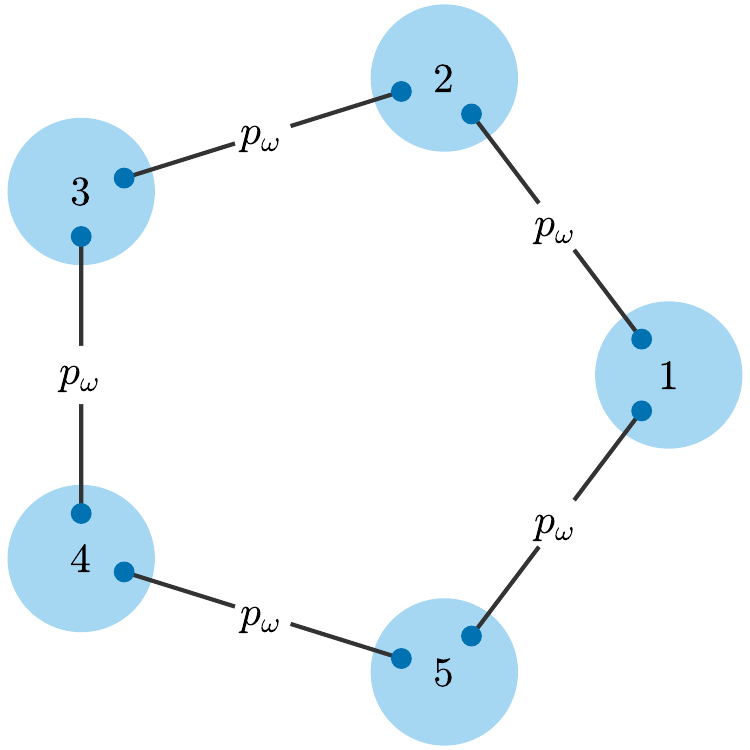}
        \caption{Cycle $C_5$ after the $5$-swap.}
    \end{subfigure}
    \caption[Example of a $q$-swap]{Example of a $5$-swap. Local Bell measurements at the central node transform the initial star into a cycle connecting the external nodes. In the homogeneous case the effective links retain the same SCP $p_\omega$.}
    \label{fig3:qswap}
\end{figure}

\paragraph{The $q$-swap}
An interesting operation that can be done using entanglement swapping is the $q$-swap~\cite{2009cuquet,2011cuquet}. It consists of applying entanglement-swapping operations at the center of a star subgraph $S_q$, transforming it into a cycle $C_q$ connecting the external nodes. An example for $q=5$ is shown in \Cref{fig3:qswap}. The central node disappears from the effective graph, while the surrounding nodes become directly connected.

\paragraph{The QEP protocol}
Using $q$-swaps we can then define the QEP protocol~\cite{2007acin,2009cuquet}.
\begin{enumerate}
    \item[(i)] The original multigraph is preprocessed by applying suitable $q$-swaps at selected nodes. These operations transform the network topology before any percolation step is performed.

    \item[(ii)] CEP is applied to the transformed network: the effective links are converted stochastically and a connected path of singlets is used to create the final long-distance entangled pair.
\end{enumerate}
In this setting the preprocessing can be very favourable. Every effective edge is generated from two states with the same SCP, so \Cref{eq3:swap-scp} gives $p_{\mathrm{swap}}=p_\omega$. This means that if we get a new network topology with a better percolation threshold, we can reduce the initial entanglement required for percolation without paying any penalty on the new edges.

\begin{figure}[t]
    \centering
    \begin{subfigure}[t]{0.4\textwidth}
        \centering
        \includegraphics[width=\linewidth]{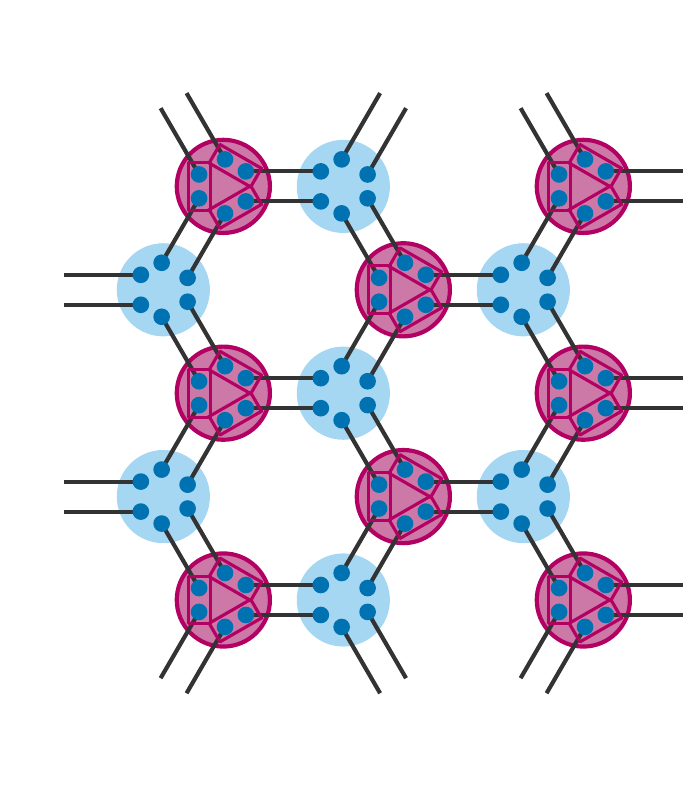}
        \caption{Double-bond honeycomb lattice.}
    \end{subfigure}
    \hspace{2em}
    \begin{subfigure}[t]{0.4\textwidth}
        \centering
        \includegraphics[width=\linewidth]{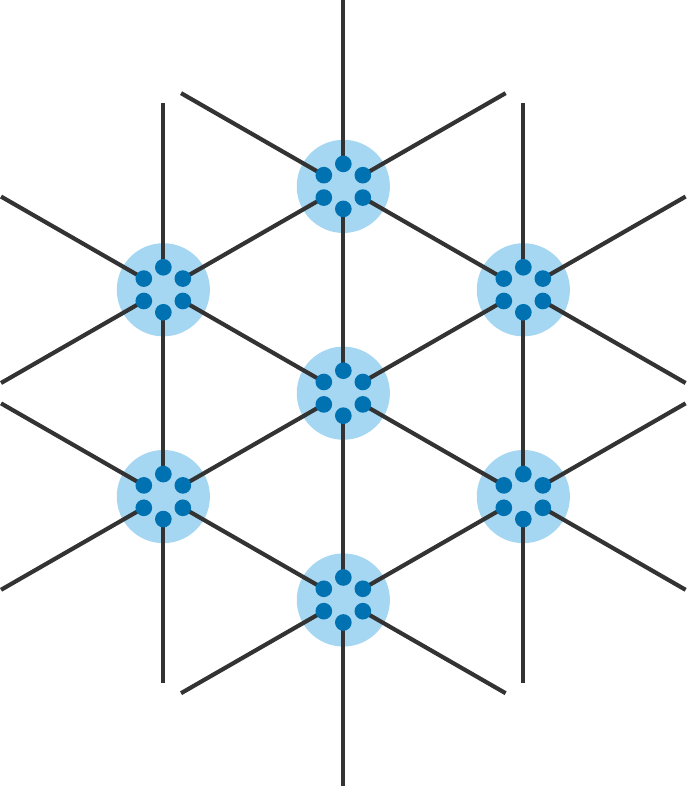}
        \caption{Triangular lattice after the $3$-swaps.}
    \end{subfigure}
    \caption[Honeycomb-to-triangular transformation in QEP]{The standard honeycomb-to-triangular QEP transformation. The preprocessing lowers the bond-percolation threshold while preserving the SCP of the effective links in the homogeneous case.}
    \label{fig3:honeycomb-triangle}
\end{figure}

\paragraph{Honeycomb-to-triangular transformation}
The standard example is a double-bond honeycomb lattice~\cite{2007acin}. The corresponding QEP transformation is shown in \Cref{fig3:honeycomb-triangle}.

\begin{example}[Double-bond honeycomb lattice]
    If CEP is applied directly to a double-bond honeycomb lattice, we can use \Cref{eq3:cep-double-bond} with $p_c^{\mathrm{hexagon}}=1-2\sin(\pi/18)$ to calculate
    \begin{equation}
        p^\mathrm{CEP} = 2 \left[1-\sqrt{\frac{1}{2}+\sin\left(\frac{\pi}{18}\right)}\right]
        \approx 0.358.
        \label{eq3:cep-honeycomb}
    \end{equation}
    If, instead, suitable $3$-swaps are performed first, the honeycomb lattice is transformed into a triangular lattice with bond threshold $p_c^{\mathrm{triangle}}=2\sin(\pi/18)$. QEP then requires
    \begin{equation}
        p^\mathrm{QEP} = 2\sin\left(\frac{\pi}{18}\right)
        \approx 0.347.
        \label{eq3:qep-honeycomb}
    \end{equation}
    The difference is small for this particular lattice, but the important point is the mechanism: local quantum preprocessing changes the effective topology and can reduce the initial entanglement required for percolation. The effect can be much more significant in more complex networks~\cite{2009cuquet,2011wu}.
\end{example}

\paragraph{Beyond the basic QEP protocol}
The same basic idea has been developed in several directions. Entanglement percolation has been studied for mixed states~\cite{2009broadfoot,2026wang}, multipartite resources~\cite{2010perseguers,2024khanna}, noisy channels~\cite{2024oh}, continuous-variable Gaussian states~\cite{2025zhao}, and networks where the allowed path length is itself constrained~\cite{2011cuquet,2024kim}. QEP is nevertheless not known to be the optimal LOCC protocol for an arbitrary network. The ordering and choice of local operations can be adapted to the topology, and the general optimization problem remains open~\cite{2013perseguers,2025degirolamo}.

\section{Entanglement Percolation in Heterogeneous Quantum Networks}
\label{sec3:heterogeneous-ent-perc}

\paragraph{Random edge entanglement}
In all the scenarios considered so far, we have assumed that the initial entanglement is homogeneous across all links. Realistic quantum networks, though, are intrinsically heterogeneous: physical links can have different lengths and losses, distributed quantum memories can have link-dependent coherence times and efficiencies, and disordered dynamics can naturally generate nonuniform entanglement patterns~\cite{2018wehner,2025meng,2026cirigliano}. In this section, we study entanglement percolation when we relax this assumption and test whether CEP and QEP remain effective in this more realistic setting~\cite{2026romancino,2026romancinoa}.

\begin{figure}[t]
    \centering
    \begin{subfigure}[t]{0.4\textwidth}
        \centering
        \includegraphics[width=\linewidth]{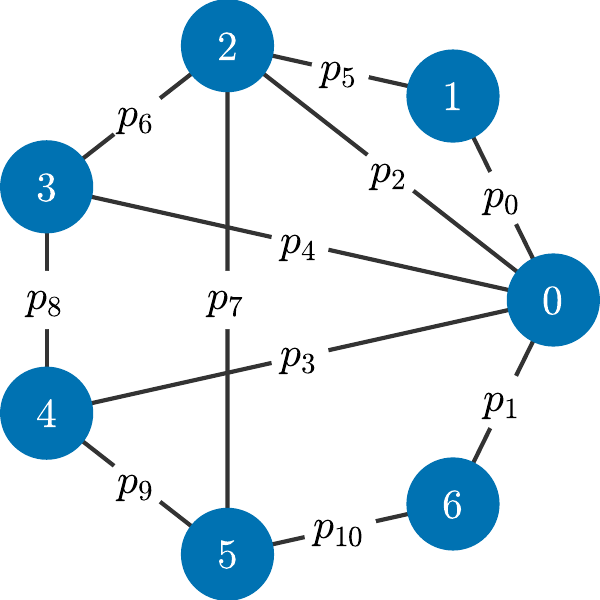}
        \caption{A network with edge-dependent SCPs $p_k$.}
    \end{subfigure}
    \hspace{2em}
    \begin{subfigure}[t]{0.4\textwidth}
        \centering
        \includegraphics[width=\linewidth]{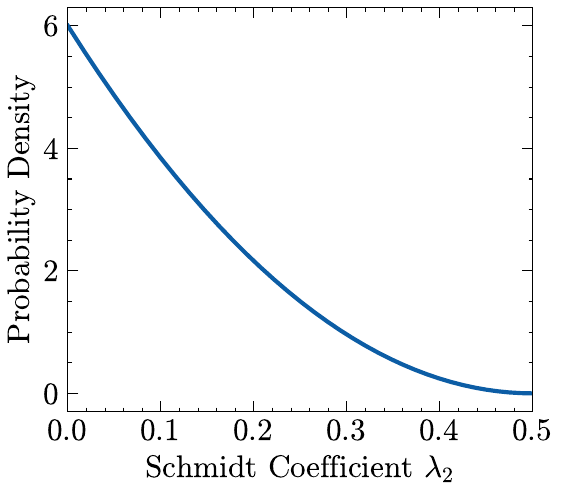}
        \caption{Smallest-Schmidt-coefficient distribution for Haar-random two-qubit states.}
    \end{subfigure}
    \caption[Random quantum network and an example edge distribution]{A heterogeneous quantum network has a different SCP on each edge. Haar-random two-qubit pure states provide one example of an edge ensemble, but the random-percolation construction applies to arbitrary SCP distributions.}
    \label{fig3:random-quantum-network}
\end{figure}

Let the $k$th edge contain a pure two-qubit state $\ket{\psi_k}$. Its singlet-conversion probability is
\begin{equation}
    p_k \equiv 2\lambda_2^{\psi_k},
\end{equation}
where $\lambda_2^{\psi_k}$ is its smallest Schmidt coefficient. In general, the $p_k$ are randomly distributed; here, we regard them as realizations of a random variable $X\in[0,1]$ with density $f_X(x)$. Unless stated otherwise, the variables associated with distinct edges are independent and identically distributed. We refer to this model as a \emph{random quantum network} (RQN); an example is shown in \Cref{fig3:random-quantum-network}.

\begin{example}[Haar-random two-qubit states]
    Haar-random pure states provide a useful example, but they should not be confused with the general random-edge model. Random pure states are distributed according to the unitarily invariant Haar measure~\cite{2005diaconis,2007mezzadri,2011zyczkowski}. For two qubits, the smallest Schmidt coefficient has density~\cite{1988lloyd,1998hall}
    \begin{equation}
        f_{\lambda_2}(\lambda_2) = 6(1-2\lambda_2)^2, \qquad
        0 \leq \lambda_2 \leq \frac12.
    \end{equation}
    Since $X=2\lambda_2$, the corresponding SCP follows a $\mathrm{Beta}(1,3)$ distribution,
    \begin{equation}
        f_X(x)=3(1-x)^2, \qquad 0\leq x\leq1,
    \end{equation}
    with average $\mathbb{E}[X] = 1/4$. Haar-random states therefore correspond to one particular distribution of Schmidt coefficients, while the random-percolation construction allows arbitrary $f_X$. In a physical network the edge distribution should instead be determined by the mechanism that generates and transmits the entangled states.
\end{example}

\subsection{Random Classical Entanglement Percolation}
\label{sec3:random-classical-ent-perc}

\paragraph{The RCEP protocol}
The implementation of CEP in a random quantum network is straightforward. The optimal SLOCC purification is applied to each edge, now with a different probability of success for each edge. Edge $k$ is converted into a singlet with probability $p_k$ and removed with probability $1-p_k$. If the initial amount of entanglement is high enough, a giant cluster of singlets emerges and establishes long-range connectivity. As before, we assume that the realized link SCPs are locally known to the two nodes sharing each edge, since this information is necessary to implement the optimal local filter.

\paragraph{Uniform-distribution benchmark}
As a benchmark, consider a uniform distribution for the SCPs,
\begin{equation}
    f_X(x) = \begin{cases}
        \dfrac{1}{b-a}, & a\leq x\leq b,\\
        0, & \text{otherwise},
    \end{cases}
\end{equation}
with mean $\mu = (a+b)/2$ and width $w = b-a$. We apply the random local conversions to a $100\times100$ square lattice and calculate the percolation strength $P_\infty$ introduced in \Cref{sec2:percolation-transition}. The simulation is repeated for several widths while varying $\mu$. Since the edge SCPs are independently drawn, every realization corresponds to a different random assignment of probabilities to the links.

\begin{figure}[t]
    \centering
    \includegraphics[width=0.5\textwidth]{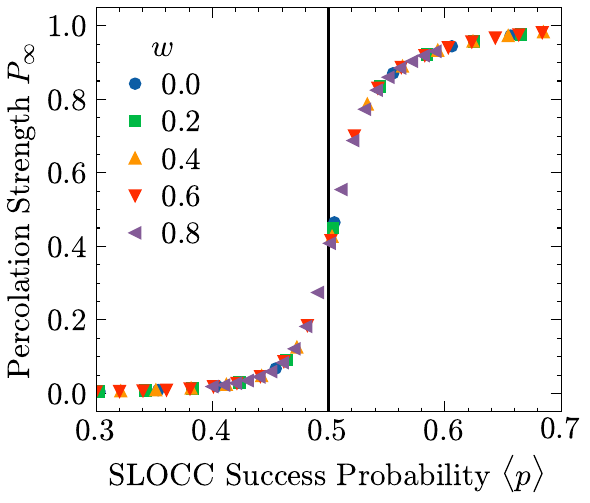}
    \caption[Random classical entanglement percolation on a square lattice]{Percolation strength for a $100\times100$ square lattice with uniformly distributed edge SCPs. Different curves correspond to different widths $w$, while the control parameter is the mean SCP $\mu=\langle p\rangle$. The transition remains at the square-lattice threshold $p_c=1/2$.}
    \label{fig3:rcep-simulation}
\end{figure}

As shown in \Cref{fig3:rcep-simulation}, the results obtained for the different widths collapse onto the same curve when plotted as a function of the average SCP. Changing the width does not move the transition. This suggests that only the average value of the distribution is relevant for Random Classical Entanglement Percolation (RCEP). The statement is in fact exact for independent edge SCPs.

\begin{theorem}[RCEP is CEP of the average]
    \label{th3:rcep-average}
    Let the SCPs of the edges be independent and identically distributed random variables $X\in[0,1]$ with density $f_X$ and mean $\mu=\mathbb{E}[X]$. After the independent optimal SLOCC conversions, the ensemble of occupied-edge graphs is exactly the same as homogeneous bond percolation with occupation probability $\mu$. Thus, we can write
    \begin{equation}
        \mathrm{RCEP}(f_X)=\mathrm{CEP}(\mu).
        \label{eq3:rcep-equivalence}
    \end{equation}
    In particular, the random network percolates in the thermodynamic limit when $\mu>p_c$.
\end{theorem}

\begin{proof}
    Consider a graph with $M$ edges, and let $\omega_i\in\{0,1\}$ indicate whether edge $i$ is absent or occupied after the local conversion. A complete occupied-edge configuration is then the microstate $\bm{\omega}=(\omega_1,\ldots,\omega_M)$. Conditioned on a given realization of the edge SCPs $\{p_i\}$, the conversion outcomes are independent and
    \begin{equation}
        \Pr(\bm{\omega}\mid\{p_i\})=\prod_{i=1}^{M}p_i^{\omega_i}(1-p_i)^{1-\omega_i}.
    \end{equation}
    We can now average over the independent probability distribution of the $p_i$:
    \begin{equation}
        \Pr(\bm{\omega})
        =\prod_{i=1}^{M}\int_0^1 p_i^{\omega_i}(1-p_i)^{1-\omega_i}f_X(p_i)\,dp_i
        =\prod_{i=1}^{M}I(\omega_i).
    \end{equation}
    Because $\omega_i$ can only be zero or one,
    \begin{equation}
        I(0)=\int_0^1(1-p)f_X(p)\,dp=1-\mu, \qquad I(1)=\int_0^1pf_X(p)\,dp=\mu.
    \end{equation}
    Hence, in general,
    \begin{equation}
        I(\omega_i)=\mu^{\omega_i}(1-\mu)^{1-\omega_i}.
    \end{equation}
    If $r=\sum_i\omega_i$ is the number of occupied edges in the microstate, we finally obtain
    \begin{equation}
        \Pr(\bm{\omega})=\mu^r(1-\mu)^{M-r}.
    \end{equation}
    This is exactly the probability of the same configuration in ordinary homogeneous bond percolation with occupation probability $\mu$. Since RCEP and CEP of the average generate every occupied-edge graph with the same probability, all macroscopic topological observables, including the percolation transition, are identical.
\end{proof}

\paragraph{Beyond the uniform distribution}
The result is not specific to the uniform benchmark. The same collapse is obtained for other edge distributions, such as truncated-Gaussian and bimodal distributions, and for different underlying topologies including Erd\H{o}s--R\'enyi, Barab\'asi--Albert, and Watts--Strogatz networks. It is also consistent with dynamical entanglement-percolation models in which, in the absence of spatial correlations, the macroscopic order parameter collapses onto that of uniform bond percolation~\cite{2026cirigliano}.

The independence assumption is crucial to \Cref{th3:rcep-average}. If neighbouring link qualities are spatially correlated, the average in the proof no longer factorizes into independent one-edge integrals and the cluster statistics can retain information beyond the mean~\cite{2026cirigliano}. RCEP should be understood as exactly mean-controlled for independently distributed edge qualities, rather than as a statement that arbitrary disorder is irrelevant.

\subsection{Random Quantum Entanglement Percolation (RQEP)}
\label{sec3:random-quantum-ent-perc}

\paragraph{Random $q$-swaps}
The situation changes when QEP preprocessing is applied to a random quantum network. Entanglement swapping between two states with SCPs $X_1$ and $X_2$ produces an effective link with $X_{\min}=\min\{X_1,X_2\}$. In the homogeneous case, this is the same fixed value $p_\omega$. In a heterogeneous network, instead, the weaker input link determines the effective one. The $q$-swap in a random quantum network modifies both the network topology and the distribution of SCPs.

\begin{figure}[t]
    \centering
    \begin{subfigure}[t]{0.4\textwidth}
        \centering
        \includegraphics[width=\linewidth]{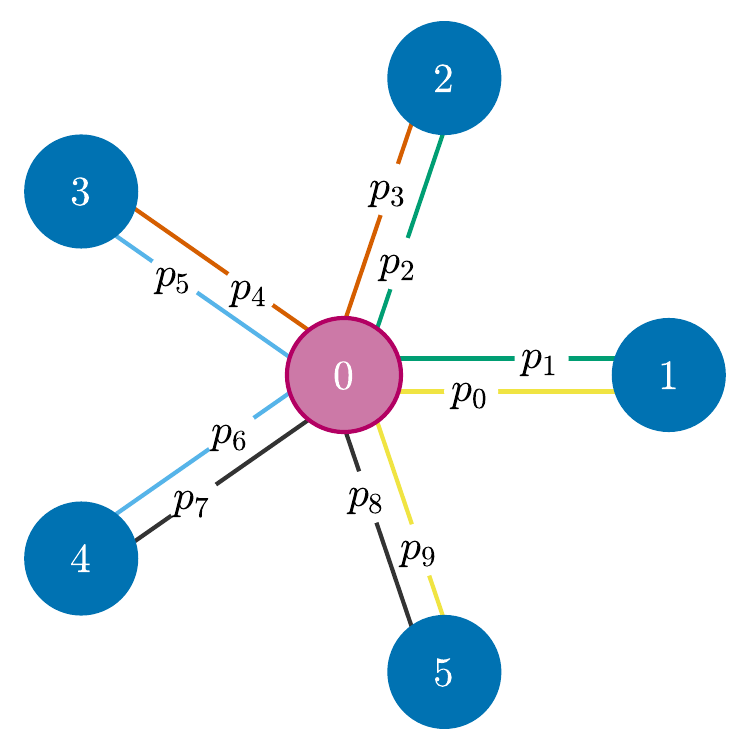}
        \caption{Random double-bond star.}
    \end{subfigure}
    \hspace{2em}
    \begin{subfigure}[t]{0.4\textwidth}
        \centering
        \includegraphics[width=\linewidth]{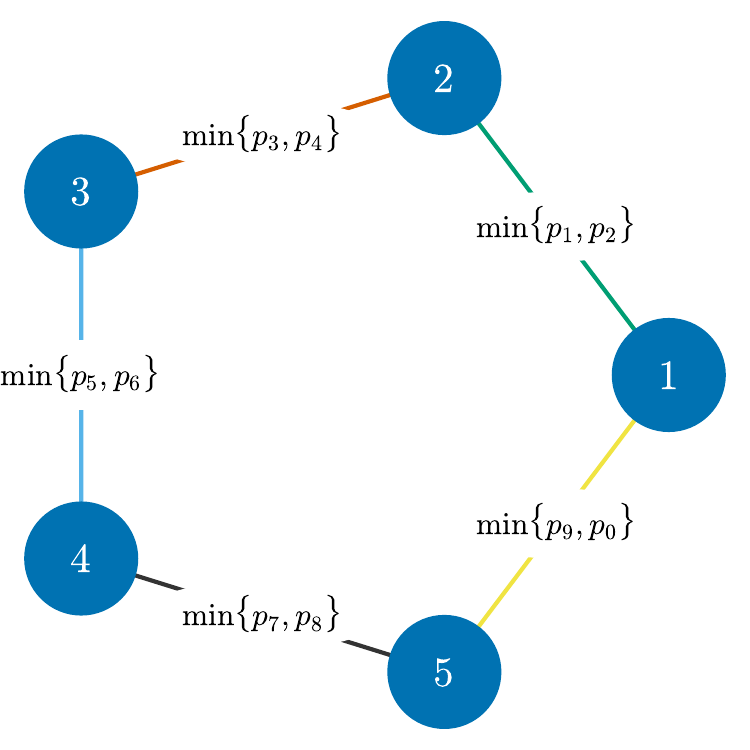}
        \caption{Effective edges after the $5$-swap.}
    \end{subfigure}
    \caption[A $q$-swap in a heterogeneous quantum network]{A $5$-swap in a random quantum network. Every effective edge is generated from two distinct initial edges and has SCP equal to the minimum of two independent draws. When the original multiedges are independent, the new effective edges remain independent.}
    \label{fig3:random-qswap}
\end{figure}

It is important that each swap in the multigraph uses distinct initial edges. When the original multiedges are independently drawn, the newly generated links in the transformed lattice then remain independent random variables, as illustrated in \Cref{fig3:random-qswap}.

\paragraph{Distribution of the minimum}
The statistics of the minimum of independent random variables are standard in extreme-value theory~\cite{1983leadbetter}.
\begin{proposition}[Distribution of the minimum]
    Let $F(x)$ and $f_X(x)$ be the CDF and PDF of the initial SCP. For $X_{\min}=\min\{X_1,X_2\}$,
    \begin{equation}
        F_{\min}(x)=\Pr(X_{\min}\leq x)=1-[1-F(x)]^2.
    \end{equation}
    Differentiating this expression gives
    \begin{equation}
        f_{\min}(x) = 2f_X(x)[1-F(x)].
        \label{eq3:minimum-distribution}
    \end{equation}
    The distribution is shifted towards smaller values because obtaining a large value of the minimum requires both initial links to be large.
\end{proposition}

\paragraph{The quantum penalty}
The average of the minimum has a particularly useful form. For two independent copies of $X$ with mean $\mu$,
\begin{equation}
    \mathbb{E}[X_{\min}] = \int_0^1[1-F(x)]^2\,dx=\mu-\frac{\Delta}{2}, \qquad
    \Delta = \mathbb{E}\left[|X_1-X_2|\right].
    \label{eq3:minimum-mean}
\end{equation}
The quantity $\Delta$ is the mean absolute difference between two independent draws, a standard measure of dispersion related to mean-range statistics~\cite{1947plackett}. The difference
\begin{equation}
    \mu - \mathbb{E}[X_{\min}] = \frac{\Delta}{2}
\end{equation}
is the quantum penalty introduced by the random $q$-swap relative to RCEP. If all edges have the same SCP, then $\Delta=0$ and the penalty vanishes. As the edge values spread apart, $\Delta$ increases and the average SCP of the effective links decreases.

\begin{example}[Uniformly distributed SCPs]
    Consider a uniform distribution on $[a,b]$ with width $w=b-a$. For two independent draws from this distribution, the mean absolute difference is $\Delta = \frac{w}{3}$. Using \Cref{eq3:minimum-mean}, the average SCP after the swap is then
    \begin{equation}
        \mathbb{E}[X_{\min}] = \mu - \frac{\Delta}{2} = \mu - \frac{w}{6}.
        \label{eq3:uniform-minimum}
    \end{equation}
    The penalty is then $\Delta/2=w/6$, and it grows linearly with the width of the distribution. For the Haar-random two-qubit ensemble introduced above, where $X\sim\mathrm{Beta}(1,3)$ and $\mu=1/4$, we instead have $\Delta=3/14$ and $\mathbb{E}[X_{\min}]=1/7$.
\end{example}

\paragraph{RCEP on multigraph networks}
Before comparing RCEP and RQEP, we need to extend the average argument to multigraph networks. We consider the simplest case, in which each double link contains two independently drawn states with SCPs $X_1$ and $X_2$.

\begin{proposition}[Average SCP of a random double link]
    \label{th3:random-double-state-scp}
    Let $X_1$ and $X_2$ be independent copies of an SCP $X$ with mean $\mu$. In the regime before the conversion probability saturates at one, the optimal SCP of the double link and its average are
    \begin{equation}
        X_{1\otimes2}=X_1+X_2-\frac{X_1X_2}{2}, \qquad \mathbb{E}[X_{1\otimes2}]=2\mu-\frac{\mu^2}{2}.
        \label{eq3:random-double-state-scp}
    \end{equation}
\end{proposition}

\begin{proof}
    The first expression follows from Vidal's formula in \Cref{eq3:vidal}, applied to the tensor product of the two states as in \Cref{th3:double-state-scp}. Taking the average and using independence, $\mathbb{E}[X_1X_2]=\mathbb{E}[X_1]\mathbb{E}[X_2]=\mu^2$, gives the second expression.
\end{proof}

If the conversion probability saturates with nonzero probability, the average falls below \Cref{eq3:random-double-state-scp} and depends on the whole distribution of $X$. This only happens for broad distributions with large SCPs and does not change the comparison below.

\begin{figure}[t]
    \centering
    \begin{subfigure}[t]{0.4\textwidth}
        \centering
        \includegraphics[width=\linewidth]{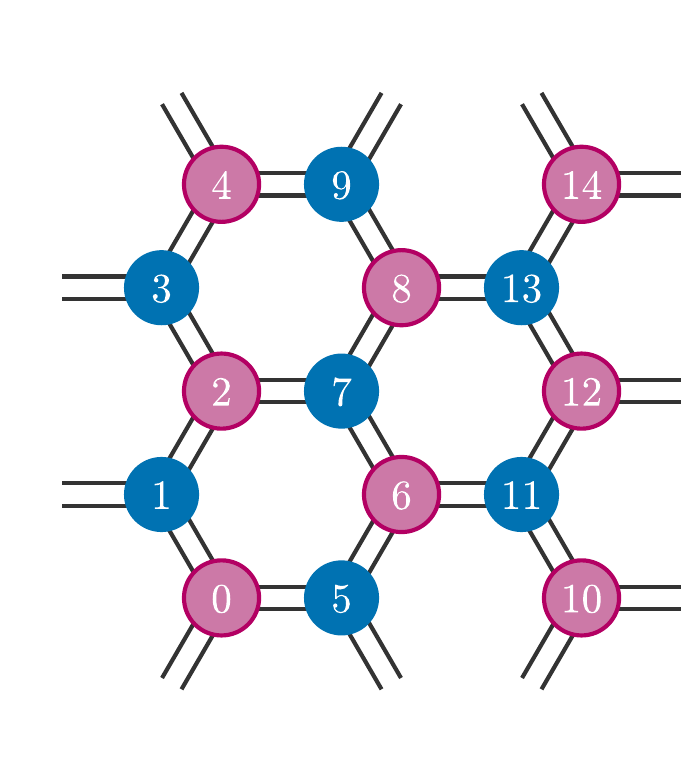}
        \caption{Random double-bond honeycomb lattice.}
    \end{subfigure}
    \hspace{2em}
    \begin{subfigure}[t]{0.4\textwidth}
        \centering
        \includegraphics[width=\linewidth]{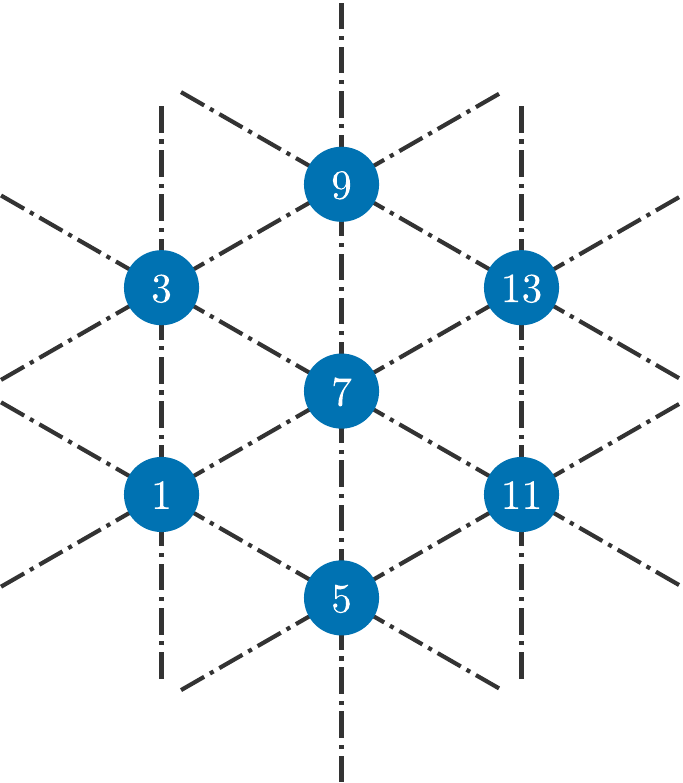}
        \caption{Triangular lattice after the $3$-swaps.}
    \end{subfigure}
    \caption[Honeycomb-to-triangular transformation with random edges]{The QEP transformation in a heterogeneous network. The topology is improved as in the homogeneous case, but the effective triangular-lattice edges now follow the distribution of the minimum of two initial SCPs.}
    \label{fig3:random-honeycomb-triangle}
\end{figure}

\paragraph{Random double-bond honeycomb lattice}
We can now return to the transformation used in the homogeneous case. There, CEP on the double-bond honeycomb lattice requires $p^\mathrm{CEP}\simeq0.358$ from \Cref{eq3:cep-honeycomb}, while QEP requires $p^\mathrm{QEP}\simeq0.347$ from \Cref{eq3:qep-honeycomb}. We will compare the random versions of these two results, which give the main crossover studied in Ref.~\cite{2026romancino}. The random transformation is shown in \Cref{fig3:random-honeycomb-triangle}.

We start with RCEP. Every double link has average SCP given by \Cref{eq3:random-double-state-scp}. The threshold condition is the same as in \Cref{eq3:cep-double-bond}, with $p_\omega$ replaced by $\mu$, so
\begin{equation}
    p^\text{RCEP, 2-honeycomb} = p^\text{CEP, 2-honeycomb}
    \approx 0.358.
    \label{eq3:rcep-honeycomb}
\end{equation}

For RQEP, instead, the $3$-swaps transform the double-bond honeycomb lattice into a triangular lattice whose effective edges have average SCP $\mu-\Delta/2$ from \Cref{eq3:minimum-mean}. The triangular lattice percolates when this average reaches the homogeneous QEP threshold in \Cref{eq3:qep-honeycomb}. The critical average SCP is then
\begin{equation}
    p^\text{RQEP, 2-honeycomb} = p^\text{QEP, 2-honeycomb} + \frac{\Delta}{2} \simeq 0.347 + \frac{\Delta}{2}.
    \label{eq3:rqep-honeycomb}
\end{equation}
For the uniform distribution of the previous example, $\Delta = w/3$, and this reduces to $p^\text{RQEP, 2-honeycomb}_\text{uniform} \approx 0.347 + w/6$.

We can now compare \Cref{eq3:rcep-honeycomb,eq3:rqep-honeycomb}. The two thresholds coincide at
\begin{equation}
    \Delta^* = 2\left(p^{\mathrm{RCEP}}-p^{\mathrm{QEP}}\right)\simeq0.022.
    \label{eq3:random-honeycomb-crossover}
\end{equation}
For a uniform distribution this corresponds to $w^*=3\Delta^*\simeq0.067$. When $\Delta<\Delta^*$, the advantage of RQEP is still larger than the quantum penalty and RQEP requires a lower average SCP. When $\Delta>\Delta^*$, instead, RCEP has the lower threshold. The same preprocessing that improves the homogeneous network becomes disadvantageous once the initial link distribution is heterogeneous enough.

\paragraph{Location-scale families}
The linear dependence on the width is actually much more general. A location-scale family keeps a fixed standardized shape and changes only its location and scale. We can write
\begin{equation}
    X = \mu + \sigma Z,
\end{equation}
where $Z$ has a fixed distribution with CDF $G$, zero mean, and unit variance. In this convention $\sigma$ is exactly the standard deviation of $X$. For SCP distributions one should of course restrict the parameters to the admissible range for which the support remains inside $[0,1]$.

\begin{proposition}[Linear location-scale penalty]
    \label{th3:location-scale-penalty}
    Let $X_1$ and $X_2$ be independent copies of a non-degenerate random variable $X=\mu+\sigma Z$ belonging to a location-scale family, where the standardized variable $Z$ has CDF $G$, $\mathbb{E}[Z]=0$, and $\operatorname{Var}(Z)=1$. Then
    \begin{equation}
        \mathbb{E}[X_{\min}]=\mu-C_G\sigma,
        \label{eq3:location-scale-penalty}
    \end{equation}
    where
    \begin{equation}
        C_G=\frac{1}{2}\mathbb{E}[|Z_1-Z_2|]=\int_{-\infty}^{\infty}G(z)[1-G(z)]\,dz>0
    \end{equation}
    depends only on the standardized shape $G$, and not on $\mu$ or $\sigma$.
\end{proposition}

\begin{proof}
For any two real numbers,
\begin{equation}
    \min\{x_1,x_2\}=\frac{x_1+x_2-|x_1-x_2|}{2}.
\end{equation}
Taking the expectation for two independent copies of $X$ gives
\begin{equation}
    \mathbb{E}[X_{\min}]=\mu-\frac{1}{2}\mathbb{E}[|X_1-X_2|].
\end{equation}
Using the location-scale representation $X_i=\mu+\sigma Z_i$, the location cancels in the difference and the positive scale factors out:
\begin{equation}
    \mathbb{E}[|X_1-X_2|]=\sigma\mathbb{E}[|Z_1-Z_2|].
\end{equation}
It remains to express the mean absolute difference in terms of the fixed CDF $G$. We can use the identity
\begin{equation}
    |Z_1-Z_2|=\int_{-\infty}^{\infty}\left|\bm{1}_{\{Z_1>z\}}-\bm{1}_{\{Z_2>z\}}\right|\,dz.
\end{equation}
Taking the expectation and using independence,
\begin{align}
    \mathbb{E}[|Z_1-Z_2|]
    &=\int_{-\infty}^{\infty}\left[\Pr(Z_1>z,Z_2\leq z)+\Pr(Z_2>z,Z_1\leq z)\right]dz \\
    &=2\int_{-\infty}^{\infty}G(z)[1-G(z)]\,dz.
\end{align}
Substituting this into the previous expression gives \Cref{eq3:location-scale-penalty}. The integral depends only on the standardized distribution $G$ and is strictly positive whenever the distribution is not concentrated at a single point.
\end{proof}

\paragraph{Optimality of RCEP}
The result in \Cref{th3:location-scale-penalty} makes the effect of heterogeneity particularly transparent. RCEP is invariant under changes in the width of an independent location-scale distribution, while the average SCP entering RQEP decreases linearly with $\sigma$. Equivalently, the mean absolute difference scales as $\Delta=2C_G\sigma$, which means that whenever the homogeneous QEP advantage is finite, a crossover width exists beyond which RCEP outperforms RQEP.

This is the main qualitative difference introduced by edge heterogeneity. RCEP sees only the mean because the local conversions average independently. RQEP applies a nonlinear operation to pairs of random resources, and the resulting minimum depends on the entire distribution. For location-scale families, this appears as the linear quantum penalty $C_G\sigma$; in general, the penalty is $\Delta/2$ from \Cref{eq3:minimum-mean}. All of these results suggest the following conjecture.

\begin{conjecture}[RCEP is the optimal entanglement distribution strategy]
    For sufficiently heterogeneous random quantum networks, RCEP is the optimal LOCC strategy for long-range entanglement distribution.
\end{conjecture}

Here, we have only considered SLOCC purification and entanglement-swapping or $q$-swap protocols. These represent only one family of quantum preprocessing strategies, so another LOCC construction could in principle exploit heterogeneous resources more efficiently, for example by alternating swapping and purification in a cyclic manner. More general dynamics, especially in the presence of noise, can also change the simple pure-state picture used here~\cite{2026xing}.

\section{A Physical Source of Heterogeneity}
\label{sec3:physical-heterogeneity}

\paragraph{Polarization-dependent loss}
The random-edge model introduced in \Cref{sec3:heterogeneous-ent-perc} is very general: it starts with a distribution of SCPs without specifying how that distribution was generated. In this section, we show a concrete physical mechanism that results in a distribution of edge SCPs~\cite{2026romancinoa}. In photonic quantum networks, qubits can be encoded in orthogonal polarization modes~\cite{2020wengerowsky}. A natural physical source of randomness in this setting is polarization-dependent loss (PDL), in which the polarization modes experience different losses while propagating through the same optical channel~\cite{2024kucera}.

\paragraph{PDL as a local filter}
Starting from the pure Bell state
\begin{equation}
    \ket{\Phi^+}=\frac{\ket{HH}+\ket{VV}}{\sqrt{2}},
\end{equation}
PDL acts effectively as a local filter on one photon of the polarization-entangled pair~\cite{2018jones,2019kirby}. If the transmitted intensities of the two principal polarization modes are $\eta_1\geq\eta_2$, then, after post-selection, the state is no longer maximally entangled and its SCP is
\begin{equation}
    X=\frac{2\eta_2}{\eta_1+\eta_2}.
\end{equation}
The PDL magnitude is conventionally expressed in decibels as
\begin{equation}
    P=10\log_{10}\left(\frac{\eta_1}{\eta_2}\right).
\end{equation}
Expressing the imbalance through $P$ gives a direct map from the physical channel parameter to the edge SCP:
\begin{equation}
    X(P)=\frac{2}{1+10^{P/10}}.
    \label{eq3:pdl-scp-map}
\end{equation}
For $P=0$ both polarization components are transmitted equally and $X=1$. Increasing PDL lowers the SCP continuously towards zero.

\paragraph{Induced SCP distributions}
Any physically motivated distribution of the channel imbalance $P$ induces a corresponding distribution of edge SCPs. If $P$ has density $f_P(P)$, the inverse transformation is
\begin{equation}
    P(x)=10\log_{10}\left(\frac{2-x}{x}\right),
\end{equation}
and the change-of-variables formula gives
\begin{equation}
    f_X(x)=f_P\left[10\log_{10}\left(\frac{2-x}{x}\right)\right]\frac{20}{\ln 10}\frac{1}{x(2-x)}.
    \label{eq3:pdl-scp-density}
\end{equation}
This provides a direct bridge between a physical distribution of optical-channel parameters and the abstract SCP distribution used in random entanglement percolation.

\begin{figure}[t]
    \centering
    \includegraphics[width=\textwidth]{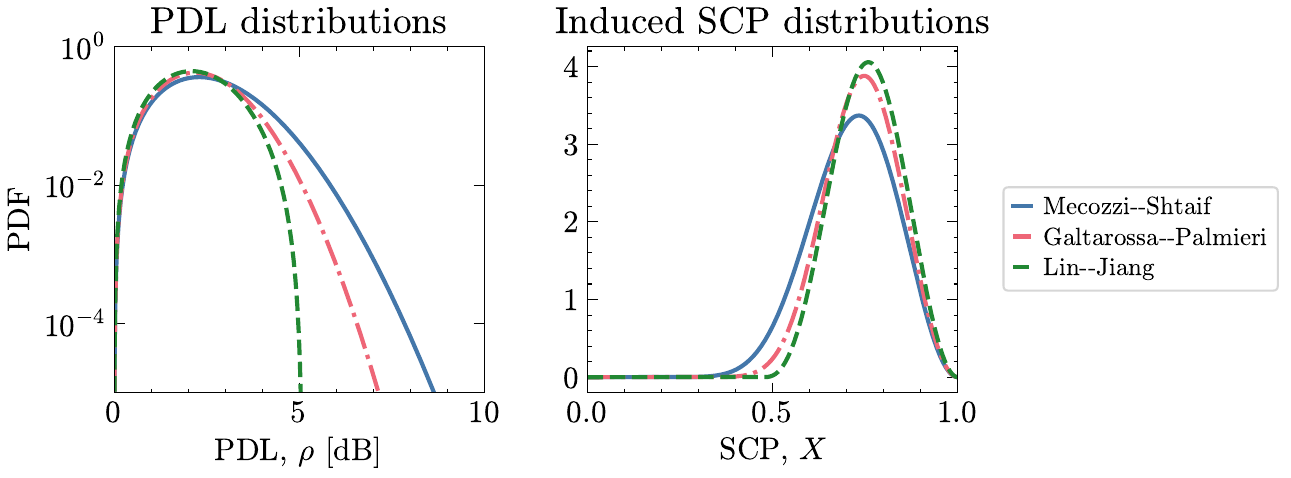}
    \caption[From polarization-dependent loss to SCP distributions]{Representative PDL distributions and the induced SCP distributions obtained from \Cref{eq3:pdl-scp-density}. The models are those of Mecozzi--Shtaif, Galtarossa--Palmieri, and Lin--Jiang~\cite{2002mecozzi,2003galtarossa,2024lin}.}
    \label{fig3:pdl-scp}
\end{figure}

\paragraph{Representative PDL models}
Some examples of real-world PDL distributions are shown in \Cref{fig3:pdl-scp}. The Mecozzi--Shtaif model describes the asymptotic regime in which the total PDL is accumulated from many weak independent contributions~\cite{2002mecozzi}; Galtarossa and Palmieri derived the exact accumulated PDL statistics for fiber-optic links~\cite{2003galtarossa}; and Lin and Jiang considered a generalized finite-element model for terrestrial optical links~\cite{2024lin}.

For the representative parameters used in the corresponding calculation, the induced mean SCPs are $\mu_{\mathrm{MS}}\simeq0.714$, $\mu_{\mathrm{GP}}\simeq0.739$, and $\mu_{\mathrm{LJ}}\simeq0.755$. For RCEP these means are sufficient to determine the percolation behaviour as long as different physical links can be treated as independent. For RQEP, instead, two PDL distributions with the same mean SCP can produce different performance because the minimum statistics retain information about the shape of the distribution. PDL therefore gives a concrete physical example of the distinction found in the previous section.

\paragraph{Weak-PDL regime}
In the weak-PDL regime, \Cref{eq3:pdl-scp-map} can be expanded around $P=0$ and then averaged~\cite{2024kucera}:
\begin{equation}
    \mathbb{E}[X]=1-\frac{\ln 10}{20}\mathbb{E}[P]+\mathcal{O}(P^3).
\end{equation}
To leading order, the mean PDL directly determines the mean SCP and therefore the RCEP control parameter. The physical model is more specific than the random-percolation theory, but it shows that broad edge distributions arise naturally from ordinary imperfections of realistic quantum channels rather than from an artificial assignment of random probabilities.

\section{Discussion}
\label{sec3:ent-perc-discussion}

\paragraph{Summary of entanglement percolation}
In this chapter, we have studied how entanglement distribution using only LOCC can be mapped onto classical percolation through a two-step protocol. Using CEP, we found that the percolation threshold corresponds to the minimum SCP per state required to establish arbitrarily long-range connectivity. Quantum networks, though, allow us to modify the network topology through local quantum operations, namely $q$-swaps. In QEP, we apply a preprocessing operation before the CEP steps to lower the percolation threshold as much as possible. In the homogeneous quantum networks studied here, QEP has been shown to be advantageous over CEP.

\paragraph{Summary of random entanglement percolation}
In heterogeneous networks, the picture changes. We studied independent, randomly distributed edge SCPs and showed that CEP in these random networks, that is, RCEP, is equivalent to ordinary CEP evaluated at the mean SCP. RQEP, instead, is affected by the full distribution of edge SCPs, as entanglement-swapping operations reduce the effective SCP to the minimum of two random variables. We have quantified this quantum penalty and shown that it grows linearly with the width of location-scale distributions. This means that, for sufficiently heterogeneous networks, RCEP can outperform RQEP, and the advantage of QEP over CEP can be removed by heterogeneity.

\paragraph{Limits of the model}
The model still makes several simplifying assumptions. The shared states are pure bipartite qubit states, the local Schmidt coefficients are known, the link variables are independent, and the local operations are ideal. Mixed-state entanglement and noisy links require more general measures of useful entanglement~\cite{2009broadfoot,2024oh,2026wang}, while noisy swapping can alter the effective resource in a channel-dependent way~\cite{2026xing}. Correlated disorder is also qualitatively different because it invalidates the factorization responsible for \Cref{eq3:rcep-equivalence}~\cite{2026cirigliano}.

\paragraph{Proving the conjecture}
The conjecture that RCEP is the optimal entanglement distribution strategy in sufficiently heterogeneous networks is still open. Even in homogeneous quantum networks, the optimal LOCC protocol is not known in general~\cite{2013perseguers,2025degirolamo}, so proving the random version is necessarily a harder problem. In particular, one would have to go beyond the comparison with the $q$-swap-based RQEP protocol and consider a much larger class of LOCC strategies, where several edges may be processed jointly and the choice of later operations may depend on the outcomes of the previous ones.

A possible route would be to derive an upper bound on the long-range singlet-generation probability achievable by arbitrary local preprocessing and then show that, above some measure of heterogeneity, this bound is saturated by the independent conversions used in RCEP. The main difficulty is that a general LOCC strategy can exploit the local knowledge of the realized SCPs and combine the available resources in a state-dependent way, so the effective network after preprocessing is no longer described by a simple independent bond model. It may therefore be useful to identify an entanglement monotone, or a majorization-based quantity, whose average cannot be improved by this preprocessing and that can be related directly to the percolation threshold. Such a result would promote the crossover found here from a property of the $q$-swap construction to a statement about the full class of LOCC protocols.

\paragraph{Beyond bipartite singlet percolation}
There are also interesting directions beyond bipartite percolation. In general, pairwise entanglement cannot be shared freely among many parties~\cite{2000coffman}. Because of this, genuine multipartite entanglement can be represented through hypergraph-like structures and can substantially change the available connectivity. Hyperbond percolation on a hypergraph can be mapped onto node percolation on what are called ``bipartite'' networks: networks in which some nodes represent those of the original network, while others represent the hyperedges~\cite{2010perseguers,2024khanna}. Percolation theory on general hypergraphs is itself still an active subject~\cite{2024bianconi}. Other approaches replace the binary singlet-conversion picture with continuous entanglement measures such as concurrence or negativity~\cite{2021meng,2022malik,2023meng,2026nath,2026zhao}. In those settings, the competition between network topology and heterogeneous quantum resources remains, but the effective percolation problem is different.

\paragraph{Perspectives}
The main point needed for the rest of the thesis is more general. Once a quantum problem is mapped onto a network, the topology gives us a language to understand the global structures that emerge from many local quantum resources, while the allowed quantum operations determine how this effective network can be modified. In the problem studied here this interplay is very explicit: SLOCC turns entanglement into bond occupation probabilities, $q$-swaps reshape the topology, and heterogeneity changes the statistics of the effective edges. This means that quantities defined locally at the level of single quantum states can determine a collective transition at the scale of the whole network.

This point of view is not restricted to entanglement distribution. In the last part of this thesis we will use complex-network tools in a different direction, not to describe physical communication links, but to represent the correlations generated inside quantum machine learning models. The objects and observables will be different, but the basic idea will be the same: map a high-dimensional quantum problem into an effective network and use its structure to understand the collective behaviour of the system. Entanglement percolation therefore provides the first concrete example of the broader role that graphs and complex networks can play throughout quantum information theory.

%% file: chapters/4-qml.tex
\chapter{Introduction to Quantum Machine Learning}
\label{ch:qml}

Machine learning has become one of the most visible areas of modern computer science. A particularly striking example is given by large language models (LLMs), which can generate text, translate between languages, write computer code, and process large amounts of information directly from natural-language instructions. In only a few years, these systems have moved from research laboratories to everyday use. By July 2025, ChatGPT alone had been adopted by around $10\%$ of the world's adult population, with more than $70\%$ of its usage being unrelated to work~\cite{2025chatterji}. People now routinely use LLMs to search for information, write documents, fill in forms, and obtain assistance with ordinary tasks.

These abilities, though, come at a considerable computational cost. Modern machine learning models can contain hundreds of billions of parameters, and sparse neural networks with more than one trillion parameters have already been demonstrated~\cite{2022fedus}. The size and training requirements of many recent frontier models are also becoming harder to determine, since developers often do not disclose parameter counts, training datasets, or complete computational requirements~\cite{2026sajadieh}. What is clear is that the amount of computation used to train frontier models has continued to increase rapidly and is still growing.

\paragraph{Energy demands}
The energy requirements are also becoming significant. Modern accelerators have become more efficient, but model size and training computation have grown faster than hardware efficiency. Recent estimates indicate that some of the largest training runs require an instantaneous power above $100\,\mathrm{MW}$, while the total power capacity associated with AI data centres has grown to several tens of gigawatts~\cite{2026sajadieh}. Training is only part of the problem. After deployment, inference must be performed for every user request. Using a large general-purpose generative model can thus require much more energy than using a smaller model specialized for the same task~\cite{2024luccioni}. Even a simple operation can become computationally expensive when it is performed by a very large model and repeated by millions of users at global scale.

These requirements extend beyond the models themselves. The servers, accelerators, networking hardware and cooling infrastructure required to train and deploy modern AI systems are hosted in increasingly large data centres. In 2024, data centres consumed approximately $415\,\mathrm{TWh}$ of electricity, corresponding to about $1.5\%$ of global electricity consumption, and this demand is expected to grow rapidly with the deployment of AI~\cite{2025internationalenergyagency}. Because of this, their environmental impact is becoming an additional consideration when studying how future machine learning systems should be designed.

\paragraph{Quantum machine learning}
This raises a natural question: can useful machine learning models be constructed with fundamentally different computational resources? Quantum machine learning (QML) explores this possibility by using quantum systems to represent, transform and process information~\cite{2017dunjko,2022cerezo}. The motivation is not simply to reproduce a classical neural network on a quantum device, but to determine whether quantum mechanics can provide a computational advantage for specific learning problems.

Such an advantage could eventually also translate into different energetic requirements. In fact, quantum computation can in principle exhibit an energy-consumption advantage over classical computation for particular computational problems~\cite{2025meier}. This does not imply that present quantum computers, or present QML algorithms, are intrinsically more energy efficient. Current implementations are still limited by the quantum hardware overheads, noise and the cost of repeatedly executing quantum circuits, and empirical comparisons can even find classical machine learning models to be faster and less energy consuming than their present quantum counterparts~\cite{2025tripathi}.

Still, QML is very far from the level of maturity that has been reached by classical machine learning. It offers a fundamentally different way of constructing learning models and provides an interesting setting where ideas from quantum information, optimization and statistical learning meet. Whether QML can ultimately provide a useful computational or energetic advantage remains an open question.

\paragraph{Chapter outline}
We begin with the classical neural network concepts needed later, especially feature maps and linear readouts, in \Cref{sec4:neural-networks}. We then introduce quantum machine learning in \Cref{sec4:qml-overview} and discuss variational quantum algorithms and their limitations in \Cref{sec4:vqa}. In \Cref{sec4:qlr}, we turn to models with fixed quantum dynamics and a trained classical readout, which we will call quantum linear regression models, including quantum extreme learning machines (\Cref{sec4:qelm}), quantum reservoir computing (\Cref{sec4:qrc}), and quantum kernels and related protocols (\Cref{sec4:other-qlr}).

\section{A Minimal Introduction to Neural Networks}
\label{sec4:neural-networks}

Before turning to quantum machine learning, let us recall the few ideas about classical neural networks that we will need. We will then look at models where most of the system stays fixed and only the final readout is trained. For a more complete introduction, see Ref.~\cite{2016goodfellow}.

\subsection{Neural Network Basics}
\label{sec4:nn-basics}

\paragraph{Basic concepts}
Machine learning at its core is the reconstruction of unknown functions from examples. Instead of writing down every rule that turns an input into an output, we use examples to teach a model that relation. These examples form what is called the training dataset.

There are different ways to learn from data. In supervised learning, the training inputs are associated with labels. These may be categories, for example in image classification, or continuous values, for example in regression. In unsupervised learning, there are no target outputs, and we look for patterns in the data. In reinforcement learning, an agent learns which actions to take by interacting with the environment and receiving rewards or penalties based on a cost function. In this chapter, we will focus on supervised learning, but the ideas can be extended to other settings as well.

\begin{figure}[t]
    \centering
    \includegraphics[width=0.6\textwidth]{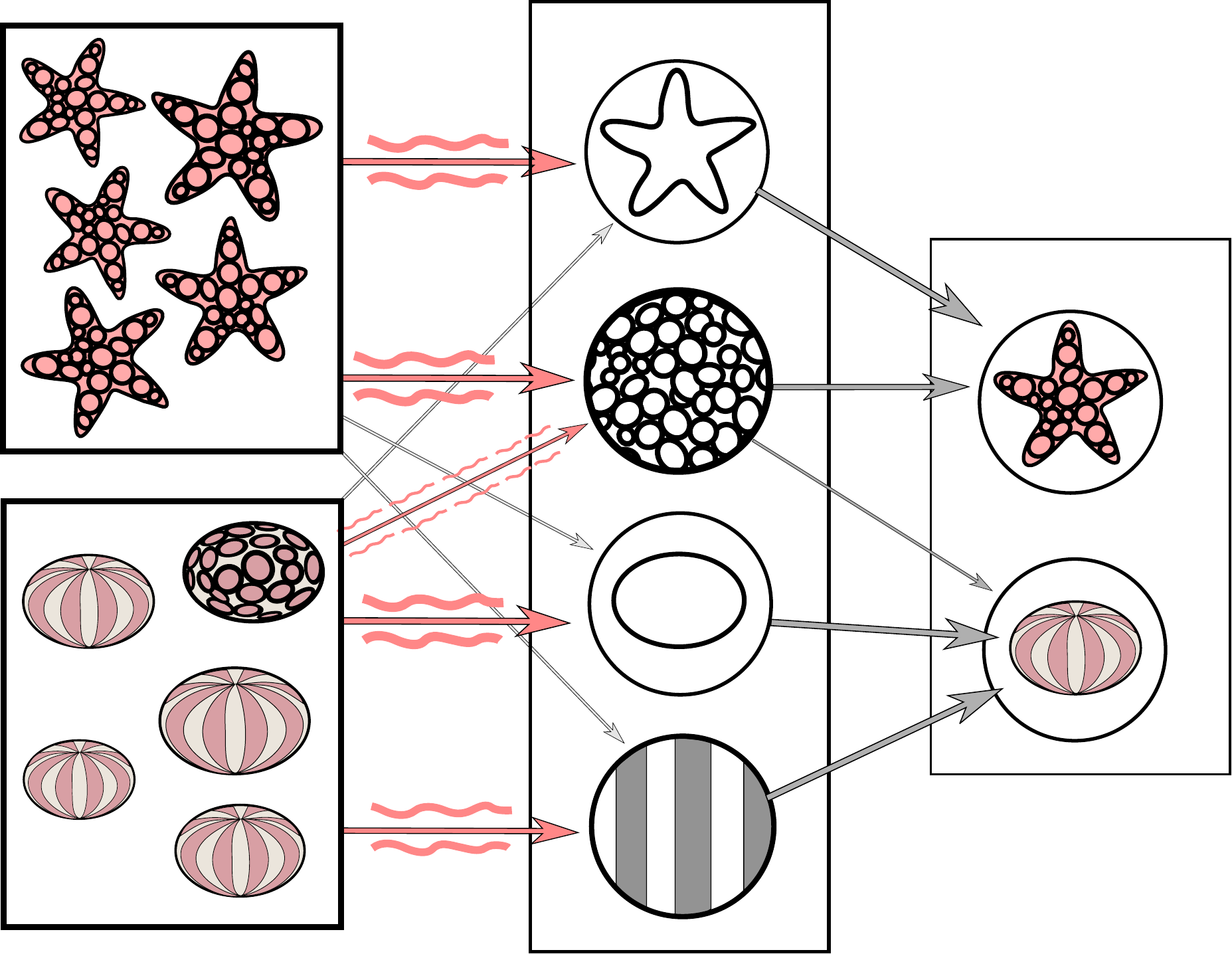}
    \caption[Training a neural network]{Supervised training of a neural network. Examples from two classes pass through the network, whose internal features are used to produce the corresponding outputs. Adapted from illustrations by Häggström~\cite{2023haggstrom}.}
    \label{fig4:nn-train}
\end{figure}

\paragraph{Supervised learning}
Let us start with a set of examples for which we know the desired outputs. This is the training dataset:
\begin{equation}
    \mathcal{D}_{\mathrm{tr}} = \{(\bm{x}_i,\bm{y}_i)\}_{i=1}^{\ntr}.
\end{equation}
Here, $\bm{x}_i$ is the input and $\bm{y}_i$ is the output we want for it. We choose a model $f_{\bm{\theta}}$, whose parameters are collected in $\bm{\theta}$, and then ask it to reproduce the training examples:
\begin{equation}
    f_{\bm{\theta}}(\bm{x}_i) \simeq \bm{y}_i.
\end{equation}
Finding suitable values of $\bm{\theta}$ is what we call \emph{training}~\cite{2016goodfellow}. The two cases we will need are:
\begin{itemize}
    \item \emph{Regression}: the output is a number or a vector, $\bm{y}_i\in\R^m$. Examples are the price of a house over time or the position of an object in an image.
    \item \emph{Classification}: the output selects one of $K$ classes, $\bm{y}_i\in\{1,\dots,K\}$, such as the label of objects in a picture or the category of a text document.
\end{itemize}
The output is different in the two cases, but in both we compare the model's prediction with the desired answer and adjust the model accordingly. This training stage is illustrated in \Cref{fig4:nn-train}.

\paragraph{Loss and accuracy}
How can we measure the difference between a prediction and the desired answer? We use a \emph{loss function} $\mathcal{L}$. For regression, a common choice is the mean squared error (MSE)
\begin{equation}
    \mathcal{L}(\bm{\theta}) = \frac{1}{\ntr}\sum_{i=1}^{\ntr} \norm{f_{\bm{\theta}}(\bm{x}_i)-\bm{y}_i}^2.
\end{equation}
Training tries to choose $\bm{\theta}$ so that this error is as small as possible.

For classification tasks, the accuracy metric is often used; it is defined as the fraction of correctly classified examples in a test dataset. To train classification models, though, we usually use a smoother loss, such as cross-entropy, because accuracy itself is not differentiable~\cite{2016goodfellow}.

\begin{figure}[t]
    \centering
    \includegraphics[width=0.6\textwidth]{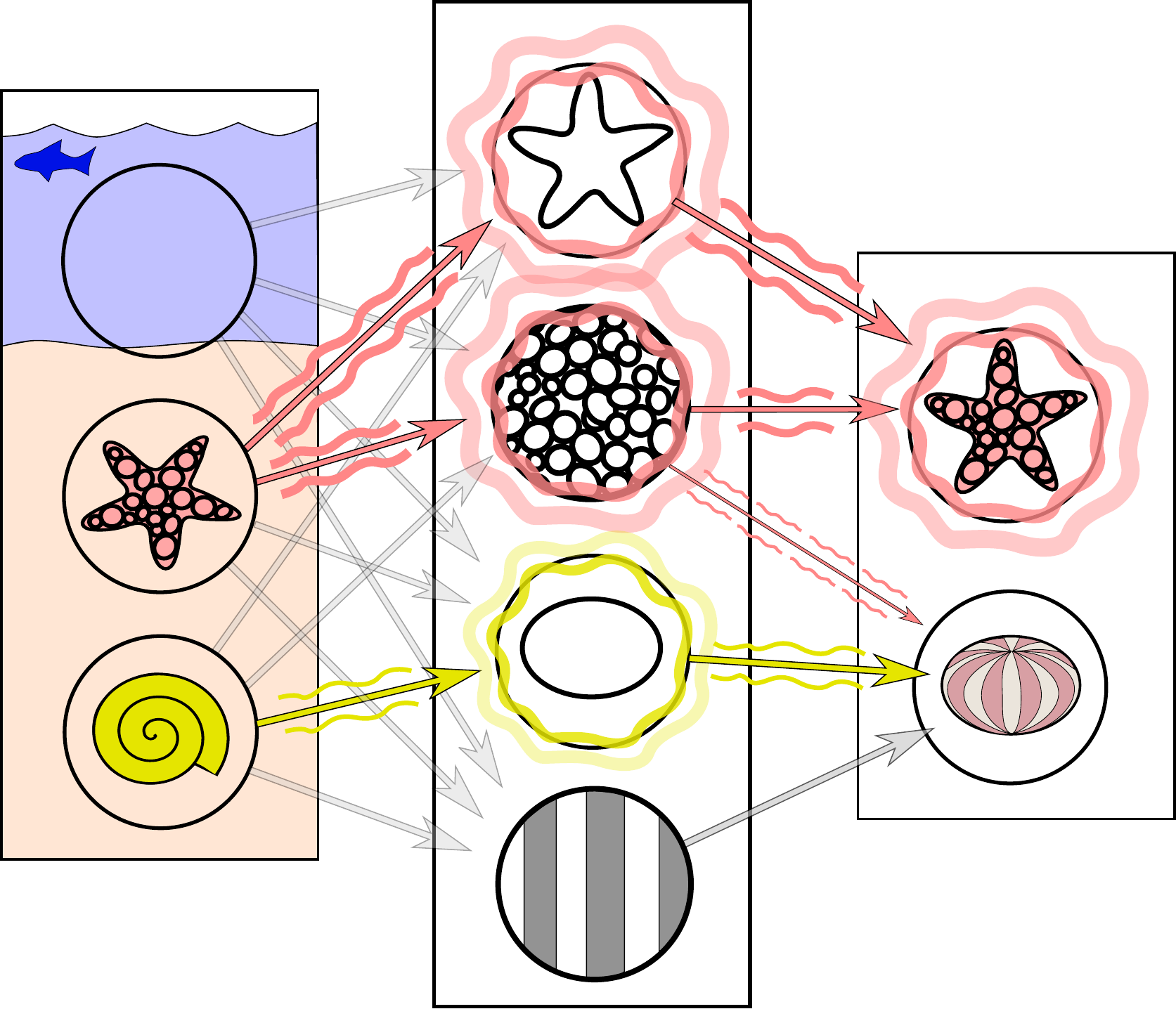}
    \caption[Testing a neural network]{Testing a trained neural network. New inputs pass through the same network, which uses its learned features to assign them to the output classes. Reproduced from Häggström~\cite{2023haggstrom}.}
    \label{fig4:nn-test}
\end{figure}

\paragraph{Generalization}
A model should also work on inputs it has never seen before. We call this \emph{generalization}. This is why we use one set of examples for training and a separate test set to check the final result. We may also keep a validation set to choose model settings without looking at the test set. If the model works well on its training examples but poorly on new ones, it has \emph{overfit} the training data~\cite{2016goodfellow}. As the training set grows, the generalization error often follows systematic learning curves that have been thoroughly studied~\cite{2017hestness,2022viering}. Testing the trained network on new examples is illustrated in \Cref{fig4:nn-test}.

\paragraph{The artificial neuron}
Neural networks build a function from simple units called artificial neurons~\cite{2016goodfellow}. A neuron takes an input vector $\bm{x}$ and first forms a weighted sum, with an added bias
\begin{equation}
    z = \bm{w}^{\mathsf T}\bm{x}+b,
\end{equation}
where $\bm{w}$ is a vector of weights and $b$ is the bias. We then apply a nonlinear \emph{activation function} $\sigma$
\begin{equation}
    h = \sigma\!\left(\bm{w}^{\mathsf T}\bm{x}+b\right).
\end{equation}
The activation is what lets the network go beyond a linear function. If we left it out, stacking more layers would still give only one affine transformation.

\begin{example}[Rectified linear unit]
    A common activation is the Rectified Linear Unit (ReLU)~\cite{2010nair}:
    \begin{equation}
        \operatorname{ReLU}(z) = \max(0,z).
    \end{equation}
    It sets negative inputs to zero and leaves positive inputs unchanged.
\end{example}

There are many other choices for $\sigma$, but we will not need their details. The important point is that each neuron combines a weighted sum with a nonlinear step.

\paragraph{From neurons to neural networks}
We make a network by connecting many neurons in layers. If one layer gives the vector $\bm{h}^{(\ell-1)}$, the next one calculates
\begin{equation}
    \bm{h}^{(\ell)} = \sigma\!\left(W^{(\ell)}\bm{h}^{(\ell-1)}+\bm{b}^{(\ell)}\right).
\end{equation}
Here, $W^{(\ell)}$ and $\bm{b}^{(\ell)}$ are the weights and biases of that layer, and $\sigma$ acts on each component. We start with $\bm{h}^{(0)}=\bm{x}$ and repeat the same kind of step until we get an output.

In a \emph{feedforward neural network} (FNN), the information moves from the input to the output without looping back. With $L$ intermediate layers, we have:
\begin{equation}
    \bm{x}\longrightarrow\bm{h}^{(1)}\longrightarrow\bm{h}^{(2)}\longrightarrow\cdots\longrightarrow\bm{h}^{(L)}\longrightarrow\bm{y}.
\end{equation}
These intermediate layers are called \emph{hidden} because the training data give us the input and target output, not the values inside the network.

\paragraph{Representations and expressivity}
Each layer changes the representation of the input. Early layers may expose simple features, which later layers combine to make a prediction. This is called \emph{representation learning}~\cite{2014bengio} and is shown also in \Cref{fig4:nn-test}.

With enough neurons, a network can represent a very large family of functions. In fact, under suitable conditions on the activation, feedforward networks can approximate any continuous function on a bounded domain as closely as we want~\cite{1989cybenko,1991hornik,1993leshno}. This tells us what is possible in principle. It does not tell us how much data we need or whether training will find the right weights.

\paragraph{Training the network}
To train an ordinary neural network, we collect all its weights and biases into $\bm{\theta}$. We give them initial values and then change them step by step to reduce the loss. A way to do so is gradient descent, where at step $t$ we update the parameters as
\begin{equation}
    \bm{\theta}_{t+1} = \bm{\theta}_t-\eta\nabla_{\bm{\theta}}\mathcal{L}(\bm{\theta}_t).
\end{equation}
The gradient points towards increasing loss, so we move in the opposite direction. The learning rate $\eta$ tells us how large a step to take.

For a neural network, \emph{backpropagation} calculates this gradient by applying the chain rule from the output layer back through the network~\cite{1986rumelhart,2016goodfellow}. Methods such as Adam use the same gradients but adapt the size of the updates~\cite{2017kingma}. In each case, training changes the internal weights and biases many times.

\paragraph{Optimization difficulties}
Finding good weights is not always easy. In a deep network, that is a network with many hidden layers, gradients may become very small as they pass through the layers, making some weights hard to train~\cite{1994bengio,2010glorot}. A related difficulty will appear later for variational quantum models, where we try to train parameters inside a quantum circuit, although the underlying reasons are different.

\subsection{Fixed Feature-Generating Models}
\label{sec4:fixed-features}

\paragraph{Feature maps and linear readouts}
Now let us split the prediction into two steps. First, we turn the input into a set of features
\begin{equation}
    \bm{x}\longmapsto\bm{\phi}(\bm{x}).
\end{equation}
Here, $\bm{\phi}(\bm{x})\in\R^{\nfeat}$ is the feature vector and $\bm{\phi}$ is called the \emph{feature map}. We then use those features to produce an output through a final linear step:
\begin{equation}
    f_W(\bm{x}) = W\bm{\phi}(\bm{x}),
\end{equation}
where $W\in\R^{m\times \nfeat}$ gives the weights of the final \emph{readout}. We can include a bias by adding one constant feature.

The map $\bm{\phi}$ may be nonlinear, even though the prediction is linear in $W$. In an ordinary neural network, we train both parts together. But we can also keep $\bm{\phi}$ fixed and train only $W$. This works when the fixed features already capture what matters for the task.

Various classical methods use this idea. Three examples are:
\begin{itemize}
    \item \emph{Extreme learning machines (ELMs)} choose the weights of a hidden layer at random and train only its output weights~\cite{2006huang,2006huanga}.
    \item \emph{Reservoir computing (RC)} passes a sequence of inputs through a fixed system with memory and trains a readout from its changing state~\cite{2009lukosevicius}.
    \item \emph{Kernel methods} start from a fixed measure of similarity between inputs. This lets us use a feature space without having to calculate every feature explicitly~\cite{1995cortes,2001scholkopf,2007rahimi}.
\end{itemize}
ELMs and reservoirs give us feature vectors directly. Kernels usually work with similarities between inputs instead.

\paragraph{Training a fixed readout}
With a fixed feature map, we can put the features of our training inputs into one matrix:
\begin{equation}
    \Phi = \begin{pmatrix}
        \vert & \vert & & \vert \\
        \bm{\phi}(\bm{x}_1) & \bm{\phi}(\bm{x}_2) & \cdots & \bm{\phi}(\bm{x}_{\ntr}) \\
        \vert & \vert & & \vert
    \end{pmatrix}.
\end{equation}
We also put their target outputs into a matrix:
\begin{equation}
    Y = \begin{pmatrix}
        \vert & \vert & & \vert \\
        \bm{y}_1 & \bm{y}_2 & \cdots & \bm{y}_{\ntr} \\
        \vert & \vert & & \vert
    \end{pmatrix}.
\end{equation}
Each column of $\Phi$ comes from one input, and the matching column of $Y$ gives its target. We want $W$ to make these matrices agree:
\begin{equation}
    Y \simeq W\Phi.
\end{equation}
So once the features are ready, training becomes a linear-regression problem. We no longer have to adjust the internal weights one step at a time.

\paragraph{Training by least-squares regression}
For least-squares regression~\cite{2009hastie}, we choose $W$ to minimize the remaining error
\begin{equation}
    W_\star = \argmin_W \norm{Y-W\Phi}_{\mathrm{F}}^2.
\end{equation}

One solution uses the Moore--Penrose pseudoinverse~\cite{1955penrose,1956penrose}:
\begin{equation}
    W_\star = Y\Phi^+.
\end{equation}

\paragraph{Conditioning and regularization}
Although convenient, the pseudoinverse can be sensitive to small errors in the features. This happens, for example, when some features carry almost the same information. In the singular-value decomposition of $\Phi$, the corresponding small singular values become large numbers in $\Phi^+$, which can amplify noise. Ridge regression makes the readout more stable by also penalizing large weights~\cite{1970hoerl}.

\begin{proposition}[Ridge regression]
    \label{th4:ridge}
    For $\lambda>0$, the regularized least-squares problem
    \begin{equation}
        W_\lambda = \argmin_W \left(\norm{Y-W\Phi}_{\mathrm{F}}^2+\lambda\norm{W}_{\mathrm{F}}^2\right)
    \end{equation}
    has the unique solution
    \begin{equation}
        W_\lambda = Y\Phi^{\mathsf T}\left(\Phi\Phi^{\mathsf T}+\lambda I\right)^{-1}.
        \label{eq4:ridge}
    \end{equation}
\end{proposition}

\begin{proof}
    The objective is a strictly convex quadratic function of $W$, so its minimizer is the unique stationary point. Setting the derivative with respect to $W$ to zero gives
    \begin{equation}
        W\left(\Phi\Phi^{\mathsf T}+\lambda I\right)=Y\Phi^{\mathsf T}.
    \end{equation}
    Since $\Phi\Phi^{\mathsf T}$ is positive semidefinite, the matrix in parentheses is positive definite for $\lambda>0$, and hence invertible. Multiplying on the right by its inverse gives~\eqref{eq4:ridge}.
\end{proof}

Increasing $\lambda$ reduces the influence of poorly resolved feature directions, although it may also make the fit less accurate. This will be useful later, when quantum measurements give us noisy estimates of the features.

\paragraph{Extreme learning machines}
An ELM is a simple example of a fixed-feature model. It has one hidden layer, whose input weights and biases are chosen at random and then left alone~\cite{2006huang}. With $\nfeat$ hidden units, we can write its features and prediction as
\begin{equation}
    \phi_j(\bm{x})
    = \sigma\!\left(\bm{w}_j^{\mathsf T}\bm{x}+b_j\right), \qquad
    f_W(\bm{x})=W\bm{\phi}(\bm{x}).
\end{equation}
The vector $\bm{\phi}(\bm{x})=(\phi_1(\bm{x}),\ldots,\phi_{\nfeat}(\bm{x}))^{\mathsf T}$ contains the outputs of the hidden units. We leave their random weights fixed and learn only $W$, using the pseudoinverse or ridge regression.

Random hidden weights may sound limiting, but increasing the number of hidden units can make the model very flexible. Under suitable conditions, this family of networks can approximate arbitrary continuous functions as closely as we want~\cite{2006huanga}.

\paragraph{Reservoir computing}
In RC we now move to inputs that are sequential, for example, time series. Instead of processing each input independently, every input changes the state of a fixed dynamical system.

\begin{example}[Echo state network]
    In an echo state network (ESN), the state and output at time $t$ are~\cite{2009lukosevicius}
    \begin{equation}
        \bm{r}_t
        = \sigma\!\left(A\bm{r}_{t-1}+B\bm{x}_t+\bm{b}\right), \qquad
        \bm{y}_t=W\bm{r}_t.
    \end{equation}
    Here $A$, $B$, and $\bm{b}$ stay fixed, while we train only $W$. Because the new state depends on $\bm{r}_{t-1}$, it carries information about earlier inputs.
\end{example}

The \emph{echo-state property} says that the effect of the initial state eventually disappears. With \emph{fading memory}, recent inputs matter more than distant ones~\cite{2009lukosevicius}. This memory is the main difference from an ELM, which starts afresh for each input, and it is what enables a reservoir to process and predict sequences.

\paragraph{Kernel methods}
Kernel methods take a slightly different route. They start with a fixed function $k(\bm{x},\bm{x}')$ that compares two inputs. For a positive-definite kernel, we can imagine a feature map for which this comparison is an inner product
\begin{equation}
    k(\bm{x},\bm{x}')
    = \avg{\bm{\phi}(\bm{x}), \bm{\phi}(\bm{x}')}.
\end{equation}
We do not need to write down these features explicitly: we can calculate their inner product from $k$, even if the feature space is very large. Support-vector machines use this idea~\cite{1995cortes}. The representer theorem tells us that, for many regularized learning problems, we can express the answer using only the training inputs~\cite{2001scholkopf}.

\begin{example}[Kernel ridge regression]
    In kernel ridge regression with a single output, the prediction is
    \begin{equation}
        f(\bm{x})=\sum_{i=1}^{\ntr}\alpha_i k(\bm{x}_i,\bm{x}), \qquad \bm{\alpha}=(K+\lambda I)^{-1}\bm{y},
        \label{eq4:kernel-ridge}
    \end{equation}
    where $K_{ij}=k(\bm{x}_i,\bm{x}_j)$ compares two training inputs, and $\bm{y}$ collects their targets. We keep the kernel fixed and learn the coefficients $\bm{\alpha}$. There is one coefficient per training example, so their number grows with the dataset.
\end{example}

If we prefer an explicit finite set of features, we can approximate the kernel with random features and train a linear readout instead~\cite{2007rahimi}.

\paragraph{Physical feature generators}
An interesting possibility is to use a physical system to generate the features. Instead of calculating them with computational tools, we can send in a signal, let the physical system transform it, and then use its measured responses as features.

An example is a photonic ELM that uses the propagation of light in this way~\cite{2021pierangeli}. Such a device is sometimes called a physical reservoir, even if it has no memory and processes each input independently~\cite{2019tanaka}.

This is the idea behind quantum machine learning. First, we will look at variational circuits, whose parameters are trained. We will then consider fixed quantum systems, whose measured outputs (through quantum measurements) are processed by a trained classical readout. We will call protocols with a linear readout \emph{quantum linear regression} models.

\section{What Is Quantum Machine Learning?}
\label{sec4:qml-overview}

The physical feature generators introduced in \Cref{sec4:fixed-features} already suggest a simple way to move towards quantum machine learning: use a quantum system as the feature generator.

\paragraph{Quantum encoding}
The input can either be quantum itself or, as is common in QML, classical data that are first encoded into a quantum object. The most standard way to do so is to encode the input into a quantum state. For example, for a classical input $\bm{x}$, we can write
\begin{equation}
    \rho(\bm{x}) = U_{\mathrm{enc}}(\bm{x})\rho_0 U_{\mathrm{enc}}^\dagger(\bm{x}),
\end{equation}
where $\rho_0$ is some fixed initial state and $U_{\mathrm{enc}}(\bm{x})$ is the encoding unitary. We can then process $\rho(\bm{x})$ through a quantum evolution and extract classical information through measurements. If we measure an observable $O_j$ after a quantum channel $\mathcal{E}$, for example, the corresponding feature is
\begin{equation}
    \phi_j(\bm{x}) = \Tr\!\left[O_j\mathcal{E}\!\left(\rho(\bm{x})\right)\right].
\end{equation}
The quantum system hence plays a role very similar to the nonlinear feature maps introduced for classical machine learning, with the important difference that the feature space is generated by quantum dynamics and measurements~\cite{2019schuld,2019havlicek}.

\paragraph{Models of quantum machine learning}
There are different ways of using these quantum features. One can train parameters directly inside the quantum dynamics, obtaining a parameterized quantum circuit or quantum neural network, as we will see in \Cref{sec4:vqa}. Alternatively, one can keep the quantum evolution fixed and train only a classical model acting on its measured outputs, as we will see in \Cref{sec4:qlr}. Quantum kernels take another closely related route, using overlaps between encoded quantum states rather than explicitly constructing the features~\cite{2019schuld,2019havlicek}.

\paragraph{Motivation behind quantum machine learning}
A recurring motivation for all these methods is the fact that quantum systems naturally explore an exponentially large Hilbert space. An $n$-qubit pure state belongs to a space of dimension $2^n$, so it is tempting to expect an equally exponential advantage in machine learning. We will see, though, that this reasoning alone is not sufficient. What matters is whether the particular information used by the learning algorithm can be generated, measured, and exploited efficiently on a quantum device while remaining difficult to reproduce with a classical learning model.

\paragraph{Quantum machine learning for quantum tasks}
QML also includes problems where the data are quantum and the task is to learn or test properties of quantum states and processes. In this setting, sample and statistical complexity become central questions, connecting QML with quantum property testing, quantum-state learning and the broader problem of learning quantum systems~\cite{2018montanaro,2023anshu,2023gebhart,2025banchi}.

\subsection{Variational Quantum Algorithms}
\label{sec4:vqa}

\paragraph{Parameterized quantum circuits}
Variational quantum algorithms (VQAs) are hybrid quantum--classical algorithms in which a quantum circuit depends on a set of tunable classical parameters $\bm{\theta}$~\cite{2016mcclean,2021cerezo,2025chang}. In QML, the same circuit generally also depends on the input data. A common construction alternates data-encoding gates $V_\ell(\bm{x})$ and trainable gates $W_\ell(\bm{\theta}_\ell)$
\begin{equation}
    U(\bm{x},\bm{\theta})
    = W_L(\bm{\theta}_L)V_L(\bm{x})\cdots W_1(\bm{\theta}_1)V_1(\bm{x}).
\end{equation}
The prediction of the model is obtained by measuring an observable $O$
\begin{equation}
    f_{\bm{\theta}}(\bm{x}) = \Tr\!\left[O\,U(\bm{x},\bm{\theta}) \rho_0 U^\dagger(\bm{x},\bm{\theta})\right].
\end{equation}
For supervised learning we can then construct, exactly as for a classical neural network, an empirical loss over the training dataset
\begin{equation}
    \mathcal{L}(\bm{\theta}) = \frac{1}{\ntr}\sum_{i=1}^{\ntr}\ell\!\left(f_{\bm{\theta}}(\bm{x}_i),\bm{y}_i\right).
\end{equation}
The role of training is now to change the physical gates of the quantum model through the parameters $\bm{\theta}$.

\begin{figure}[t]
    \centering
    \includegraphics[width=0.7\textwidth]{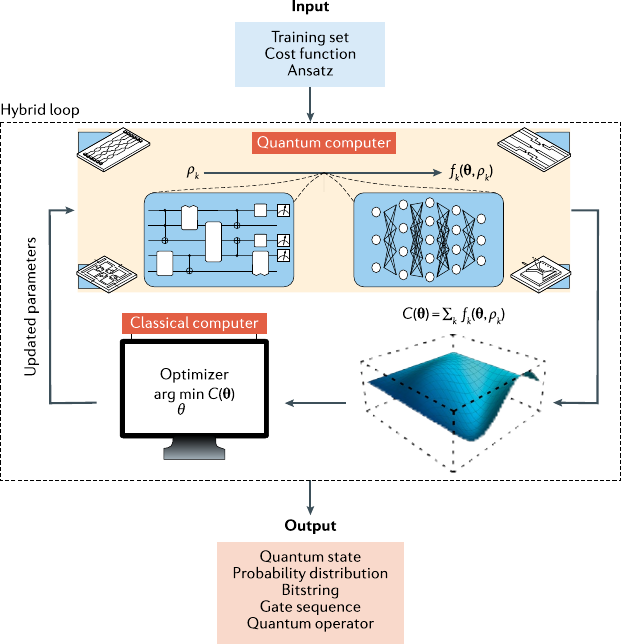}
    \caption[The variational quantum algorithm loop]{The hybrid loop of a variational quantum algorithm. A quantum processor runs a circuit with the current parameters and provides measurement results for the cost function. A classical optimizer uses the estimated cost to update the parameters before the circuit is run again. Reproduced from Ref.~\cite{2021cerezo} with permission from Springer Nature.}
    \label{fig4:vqa}
\end{figure}

\paragraph{The VQA loop}
A VQA follows a simple feedback loop:
\begin{enumerate}
    \item[(i)] prepare a quantum state with the circuit at the current parameters $\bm{\theta}$;
    \item[(ii)] execute the quantum circuit repeatedly and estimate the relevant expectation values;
    \item[(iii)] use these measurements to evaluate the loss, or its gradient, on a classical computer;
    \item[(iv)] update $\bm{\theta}$ and execute the modified circuit again.
\end{enumerate}
This separation was one of the main reasons for the early interest in VQAs: the quantum processor only needs to execute comparatively short circuits, while the difficult optimization loop is delegated to a classical computer~\cite{2016mcclean,2021cerezo}. The hybrid loop is shown in \Cref{fig4:vqa}.

\paragraph{Cost function}
More generally, VQAs are not restricted to machine learning. If there is no input $\bm{x}$, the same construction can be used to minimize a physical or combinatorial cost function
\begin{equation}
    C(\bm{\theta}) = \Tr\!\left[O\,U(\bm{\theta})\rho_0U^\dagger(\bm{\theta})\right].
\end{equation}
The quantum computer evaluates $C(\bm{\theta})$, while a classical optimizer decides which parameters should be tried next.

For many common parameterized gates, gradients can also be obtained directly from quantum expectation values.

\begin{proposition}[Parameter-shift rule]
    \label{th4:parameter-shift}
    Suppose that $\theta_j$ enters the circuit only through a Pauli rotation $\exp(-i\theta_jP/2)$ with $P^2=I$. Then~\cite{2018mitarai}
    \begin{equation}
        \frac{\partial C}{\partial\theta_j} = \frac{1}{2}\left[C\!\left(\bm{\theta}+\frac{\pi}{2}\bm{e}_j\right)-C\!\left(\bm{\theta}-\frac{\pi}{2}\bm{e}_j\right)\right].
    \end{equation}
\end{proposition}

Because of this, the gradient is physically measurable, but each of its components requires additional circuit executions. This measurement cost will become important in \Cref{sec4:vqa-problems}.

\paragraph{Applications of VQAs}
One of the first important VQAs was the Variational Quantum Eigensolver (VQE), where $O$ is a Hamiltonian and the parameters are optimized to approximate its ground state~\cite{2014peruzzo}. VQE was later implemented using hardware-efficient ansätze specifically designed around the gates available on superconducting processors~\cite{2017kandala}.

The Quantum Approximate Optimization Algorithm (QAOA) applies the same general philosophy to combinatorial optimization problems~\cite{2014farhi}. These ideas were then extended to quantum simulation, linear algebra and many other problems, making VQAs one of the dominant approaches to near-term quantum computation~\cite{2016mcclean,2021cerezo}.

The same framework naturally produces quantum machine-learning models. Parameterized circuits can be trained as nonlinear regressors or classifiers~\cite{2018mitarai,2018farhi}, while data-dependent quantum feature maps can be combined either with a variational classifier or with a quantum kernel~\cite{2019schuld,2019havlicek}. Because of their resemblance to classical neural networks, these trainable circuits are usually called \emph{quantum neural networks} (QNNs), although their mathematical structure is quite different from that of an ordinary artificial neural network.

\paragraph{The hope for a quantum advantage}
The interest in QNNs was driven by several observations. Quantum states provide an exponentially large state space, entangling circuits can generate correlations that are difficult to simulate classically, and quantum feature maps can in principle construct kernels whose direct classical evaluation is computationally difficult~\cite{2019schuld,2019havlicek}. Different measures of model capacity have also suggested that appropriately constructed QNNs can have very different expressivity and geometry from comparable classical models~\cite{2021abbas}.

For some learning problems, a quantum advantage can even be proven rigorously. Liu \etal~\cite{2021liu} constructed a supervised classification task, with the input data given classically, in which a fault-tolerant quantum computer can efficiently estimate the relevant quantum kernel. Any efficient classical learner for the same task would break the assumed hardness of the discrete logarithm problem. The result shows that quantum advantage in supervised learning is possible in principle, but it says little about whether a generic variational model on near-term hardware would enjoy a similar advantage.

Machine learning also changes what counts as a quantum advantage. A learning model does not need to reproduce every amplitude of a quantum state or simulate a circuit exactly; it only needs to make good predictions on unseen data. A computation that is hard to simulate can therefore still be easy to learn from examples, as Huang \etal~\cite{2021huang} showed explicitly. The meaningful question is then not whether a classical computer can simulate the quantum circuit, but whether an efficient classical model can match its performance on the learning task. In the following, we discuss two limitations of variational QML that follow from this perspective: trainability and dequantization.

\subsection{The Problems of Barren Plateaus and Dequantization}
\label{sec4:vqa-problems}

\paragraph{Barren plateaus}
The first problem appears directly in the optimization loop. McClean \etal~\cite{2018mcclean} showed that sufficiently expressive random parameterized circuits can develop regions where the gradients of the cost function become exponentially small with the number of qubits. This regime is called a \emph{barren plateau} and has become one of the central trainability problems in variational quantum computing~\cite{2025larocca}.

\begin{theorem}[Barren plateaus]
    \label{th4:barren-plateau}
    For sufficiently expressive random parameterized circuits on $n$ qubits, the gradients of the cost function satisfy~\cite{2018mcclean}
    \begin{equation}
        \mathbb{E}_{\bm{\theta}} \!\left[\partial_{\theta_j}C\right] = 0, \qquad
        \Var_{\bm{\theta}} \!\left[\partial_{\theta_j}C\right]
        \in \mathcal{O}\!\left(e^{-\alpha n}\right),
    \end{equation}
    for some $\alpha>0$.
\end{theorem}

The cost function is not necessarily exactly constant, but its variations become exponentially difficult to resolve, and a classical optimizer receives almost no information about which direction it should move, leaving it stuck.

Barren plateaus can arise from several mechanisms, including highly expressive circuits, the choice of cost function, concentration effects, properties of analog parameterized dynamics, and hardware noise~\cite{2018mcclean,2020tangpanitanon,2021cerezoa,2021franca,2021wang,2022holmes,2022arrasmith}. Their detailed origin is outside the scope of this thesis; here, the important point is that they can strongly suppress the optimization signal as the system grows.

\paragraph{Finite-shot concentration}
Why is an exponentially small gradient so damaging? Expectation values on a quantum computer are not obtained exactly. They are estimated from a finite number $N$ of measurement shots, and the statistical uncertainty of a bounded observable decreases only as $\mathcal{O}(N^{-1/2})$. If two parameter configurations differ by a signal $\Delta$, resolving that difference requires many shots, as the following proposition shows.

\begin{proposition}[Shot cost of resolving a signal]
    \label{th4:shot-cost}
    Let $O$ be an observable with eigenvalues in $[-1,1]$, estimated by the average $\bar{O}_N$ of $N$ measurement shots with variance of order one. Resolving a difference $\Delta$ in its expectation value with a fixed confidence requires
    \begin{equation}
        N \sim \frac{1}{\Delta^2}.
    \end{equation}
\end{proposition}

\begin{proof}
    Each shot returns an eigenvalue of $O$, so its variance is at most $1$, and the variance of the average of $N$ independent shots is at most $1/N$. The statistical error of $\bar{O}_N$ is thus of order $1/\sqrt{N}$, and it becomes smaller than $\Delta$ only when $N\gtrsim 1/\Delta^2$. By Chebyshev's inequality, $N\geq 4/(\varepsilon\Delta^2)$ shots are enough to estimate the expectation value within $\Delta/2$ with probability at least $1-\varepsilon$. Conversely, for outcomes with variance of order one, such as a measurement whose two outcomes $\pm1$ are about equally likely, the error cannot shrink faster than $1/\sqrt{N}$, so fewer shots do not suffice.
\end{proof}

An exponentially small signal therefore produces an exponential measurement cost. In a barren plateau, this is the typical situation: since the gradient has zero mean and exponentially small variance (\Cref{th4:barren-plateau}), it is exponentially small for most parameter values, and by \Cref{th4:shot-cost} even estimating its sign requires exponentially many shots.

Aghaei Saem \etal~\cite{2026aghaeisaem} extended this argument from gradients to the measurement outcome probabilities themselves. If these probabilities concentrate exponentially around parameter-independent values, a polynomial number of shots does not contain enough information to distinguish different parameter configurations, and no classical post-processing can recover information that was never resolved in the measurements. For this reason, changing the optimizer alone does not solve the problem~\cite{2026aghaeisaem}.

\paragraph{Avoiding barren plateaus}
A large literature has then developed around constructing trainable parameterized circuits. Several rather different strategies have been proposed:
\begin{itemize}
    \item use shallow circuits and local cost functions, limiting how far observables can spread through the circuit~\cite{2021cerezoa};
    \item initialize the circuit in specially chosen regions, for example with blocks close to the identity, instead of starting from generic random parameters~\cite{2019grant};
    \item use structured architectures such as quantum convolutional neural networks, for which polynomial gradient scaling can be proven~\cite{2021pesah};
    \item exploit problem structure and restricted dynamical Lie algebras to diagnose and control the effective space explored by the circuit~\cite{2022larocca}.
\end{itemize}
These results show that barren plateaus are not unavoidable. The important question, though, is what structural restriction makes the model trainable. As we will see, this question creates a second problem for quantum advantage.

\paragraph{Dequantization}
Suppose now that a quantum model is trainable and its predictions can be measured efficiently. This is still not sufficient for a quantum advantage. We must also ask whether a classical learning algorithm can reproduce its performance without simulating the complete quantum state.

Let the true risk of a predictor $f$ over an unknown data distribution $\mathcal{P}$ be
\begin{equation}
    \mathcal{R}[f] = \mathbb{E}_{(\bm{x},\bm{y})\sim\mathcal{P}}\!\left[\ell\!\left(f(\bm{x}),\bm{y}\right)\right].
\end{equation}
Let $f_Q$ be the best predictor accessible to the quantum model. For our purposes, a classical model dequantizes the quantum learner if it can efficiently construct a predictor $f_C$ satisfying
\begin{equation}
    \mathcal{R}[f_C]-\mathcal{R}[f_Q] \leq \epsilon
\end{equation}
using resources polynomial in the problem size and $\epsilon^{-1}$~\cite{2021huang,2025sweke,2025sahebi}. Notice what this definition does not require. The classical computer does not have to reproduce the state vector, the quantum dynamics or even each quantum expectation value exactly. It only has to reproduce the useful input--output relation at the level relevant to learning.

This is a much stronger test for QML. A quantum circuit may be classically difficult to simulate while its predictions are nevertheless easy to approximate from data. Conversely, demonstrating that one particular classical model performs poorly is not enough to establish a quantum advantage. The relevant classical comparison has to target the structure actually exploited by the quantum learner.

\paragraph{The Fourier structure of quantum models}
An especially useful way of seeing this problem comes from the Fourier representation of parameterized quantum models.

\begin{proposition}[Fourier series of quantum models]
    \label{th4:fourier-series}
    Suppose that each classical variable $x_j$ is encoded through a Hamiltonian-generated gate
    \begin{equation}
        V_j(x_j) = e^{-ix_jH_j}.
    \end{equation}
    Then, for a broad family of data-encoding circuits, the resulting expectation value can be written exactly as a finite Fourier series~\cite{2021schulda}
    \begin{equation}
        f_{\bm{\theta}}(\bm{x}) = \sum_{\bm{\omega}\in\Omega}c_{\bm{\omega}}(\bm{\theta})e^{i\bm{\omega}\cdot\bm{x}}.
    \end{equation}
\end{proposition}

The allowed frequency set $\Omega$ is determined by the spectra of the encoding Hamiltonians and by how often data are re-uploaded, while the trainable gates determine which Fourier coefficients $c_{\bm{\omega}}(\bm{\theta})$ can be realized. The quantum model is thus not an arbitrary function living somewhere inside a $2^n$-dimensional Hilbert space. As a function of the classical data, it has a very specific spectral structure.

This immediately suggests a classical competitor. Random Fourier features (RFF) sample frequencies $\bm{\omega}_1,\ldots,\bm{\omega}_D$ from a suitable classical distribution and use the functions $\cos(\bm{\omega}_i\cdot\bm{x})$ and $\sin(\bm{\omega}_i\cdot\bm{x})$ as features for a classical linear model~\cite{2007rahimi}. If the frequencies that carry the relevant spectral weight of the quantum model can be sampled efficiently, one does not need to reproduce the quantum circuit, only its function~\cite{2026keller}.

Sweke \etal~\cite{2025sweke} derived necessary and sufficient conditions for this kind of dequantization of variational QML regression problems. Roughly, the classical distribution must be efficient to sample from and must place enough weight on the frequencies that matter for the target problem. Sahebi \etal~\cite{2025sahebi} later extended this picture to classification and to quantum kernels.

So here, we have shown that a QML model has to pass two separate tests to be considered quantum-advantageous: its useful information should be difficult to reproduce classically, but it should remain statistically accessible on the quantum hardware (no barren plateaus).

\paragraph{Does removing barren plateaus remove the quantum advantage?}
This tension becomes particularly clear in the analysis of Cerezo \etal~\cite{2025cerezo}. A VQA cost can be viewed as an overlap in operator space
\begin{equation}
    \ell_{\bm{\theta}}(\rho,O)
    = \Tr\!\left[\rho U^\dagger(\bm{\theta})OU(\bm{\theta})\right]
    = \avg{\rho,U^\dagger(\bm{\theta})OU(\bm{\theta})}_{\mathrm{HS}}.
\end{equation}
For $n$ qubits, the full operator space $\mathcal{B}(\mathcal{H})$ has dimension $4^n$. If the Heisenberg-evolved observable $O(\bm{\theta}) = U^\dagger(\bm{\theta})OU(\bm{\theta})$ spreads generically through this exponentially large space, its overlap with the relevant state components tends to concentrate. Restricting this spreading is then a natural way to maintain a trainable signal.

Cerezo \etal~\cite{2025cerezo} observe that, for many standard architectures with a provable absence of barren plateaus, the proof of trainability identifies precisely such a restricted operator space
\begin{equation}
    O(\bm{\theta})\in\mathcal{B}_{\lambda}\subset\mathcal{B}(\mathcal{H}), \qquad
    \dim(\mathcal{B}_{\lambda})\in\mathcal{O}(\operatorname{poly}(n)).
\end{equation}
Once this subspace is known, the circuit can be followed through a polynomial representation rather than through the full $4^n$-dimensional operator space. In other words, a classical computer only needs to keep track of polynomially many numbers to describe how the observable evolves, and can therefore simulate the circuit efficiently.

What remains is the overlap of the input state with this small subspace. If it can also be computed classically, for example for simple product states, the whole model is classically simulable. Otherwise, the quantum computer is needed only once to measure it, after which the whole optimization can be performed classically. In both cases, the repeated quantum--classical loop that defines a VQA is no longer needed.

This result is striking. Although the authors do not claim that every barren-plateau-free VQA is classically simulable, they find the same pattern in the main architectures. The restriction on dimensionality that makes these models trainable also keeps the dynamically relevant subspace small enough for a classical computer to handle efficiently~\cite{2025cerezo}.

\paragraph{A spectral way forward}
This leaves us with a rather specific design problem. An unconstrained, strongly scrambling model can explore an enormous operator space, but may become impossible to train or even measure. A strongly restricted model can remain trainable, but the same restriction may make its useful dynamics classically trackable. The interesting regime should then lie between these two extremes.

Belis \etal~\cite{2026belis} recently proposed that spectral methods may offer a useful way of thinking about this regime. Spectral structure is already fundamental throughout classical machine learning. At the same time, transformations between computational and Fourier bases are native quantum operations. For example,
\begin{equation}
    \sum_x\psi_x\ket{x}
    \xrightarrow{\mathrm{QFT}}
    \sum_{\omega}\widehat{\psi}_{\omega}\ket{\omega}.
\end{equation}
A quantum processor can then transform these complex amplitudes before measurement, including their relative phases and interference structure. This is not simply the classical Fourier filtering of a probability distribution, because the Born rule is applied only after the amplitude-level transformation.

The proposal of Belis \etal~\cite{2026belis} is thus not to use the size of Hilbert space as the argument for QML, but to look for \emph{inductive biases} that are both useful for learning and naturally implemented by quantum dynamics. In spectral terms, the aim would be to construct a model whose important frequencies are structured enough to remain learnable and measurable, but whose transformation or sampling cannot be efficiently reproduced by the relevant classical random-feature model.

\paragraph{The appeal of quantum linear regression}
This perspective gives an interesting motivation for the fixed quantum models that we will study in the rest of this thesis. Quantum reservoir computing (QRC) and quantum extreme learning machines (QELMs) do not train the internal quantum dynamics at every optimization step. The reservoir is fixed, its measured responses act as features, and only the final classical readout is trained~\cite{2017fujii,2023innocenti}. The specific barren plateau problem associated with optimizing quantum circuit parameters is absent by construction.

This does not make QRCs or QELMs automatically scalable or quantum-advantageous. In fact, QELMs can themselves exhibit exponential concentration due to various reasons~\cite{2025xiong,2026kairon}. But this is a property of the chosen dynamics rather than of the fixed-feature approach itself, since symmetries can strongly suppress it~\cite{2025sannia} and reservoirs can remain informative even beyond the scrambling time~\cite{2025vetrano}. These and other results~\cite{2021liu} suggest that fixed quantum models are a promising platform for genuine quantum advantage, and they have become increasingly popular in recent years.

\section{Quantum Linear Regression}
\label{sec4:qlr}

The discussion of variational models suggests a different way of using a quantum system for machine learning. Instead of training parameters inside the quantum dynamics, we can keep the quantum process fixed and use it as an ``accelerator'' for producing features, as explained in \Cref{sec4:fixed-features}. We then train only a classical readout that acts on the measured quantities.

These models include, among others, quantum kernel methods~\cite{2021kubler,2021schuld,2023jager,2023jerbi,2024thanasilp}, quantum reservoir computing (QRC)~\cite{2017fujii,2019ghosh,2020fujii,2021mujal}, quantum extreme learning machines (QELMs)~\cite{2023innocenti,2024lomonaco,2025vetrano,2025xiong}, and related protocols for quantum property estimation and measurement post-processing~\cite{2023tran,2024li,2024khan}. In this thesis I will use the term \emph{quantum linear regression} (QLR) for this general paradigm.

\paragraph{A remark about QLR}
In the literature, the name \emph{quantum linear regression} usually refers to fault-tolerant algorithms that perform the least-squares fit itself on a quantum computer, typically through linear-system solvers such as HHL~\cite{2009harrow,2012wiebe,2016schuld}, whose speedups depend strongly on the data-access model~\cite{2019tang,2022gilyen}. Here, the roles are reversed: the quantum device generates the representation, and the regression is classical. Since the model is still a linear regression on quantum features, I find the name more natural for this setting.

\paragraph{Quantum linear regression models}
From here on, we write $\avg{A,B}=\Tr(A^\dagger B)$ for the Hilbert--Schmidt inner product of operators. The Hermitian operators on a $d$-dimensional Hilbert space $\mathcal H$ form a $d^2$-dimensional real vector space. Fixing an orthonormal basis of Hermitian operators, we denote by $\bv_A\in\R^{d^2}$ the vector of coordinates of a Hermitian operator $A$, so that $\avg{A,B}=\bv_A^{\mathsf T}\bv_B$~\cite{2018watrous}.

Let $\sigma$ denote the state on which the quantum measurements are performed. It may be a quantum input or a state $\rho(\bm{x})$ encoded from classical data. We consider fixed Hermitian operators $\{\mu_b\}_{b=1}^{\nfeat}$ and define the quantum features
\begin{equation}
    \phi_b(\sigma) = \avg{\mu_b,\sigma}.
\end{equation}
A linear readout with real coefficients $\bw$ then predicts
\begin{equation}
    f_{\bw}(\sigma) = \sum_{b=1}^{\nfeat}w_b\avg{\mu_b,\sigma}.
\end{equation}
Exactly as for the classical feature models of \Cref{sec4:fixed-features}, the quantum part determines the representation while the final regression is classical.

With real readout weights, the measured operators combine into one effective observable:
\begin{equation}
    f_{\bw}(\sigma) = \avg{\Ob_{\bw},\sigma}, \qquad \Ob_{\bw} = \sum_{b=1}^{\nfeat}w_b\mu_b.
    \label{eq4:effective-observable}
\end{equation}
Whatever training algorithm is used, a QLR model hence constructs an \emph{effective observable} $\Ob_{\bw}$ inside the real span of the measured operators. This is the basic object that will connect QELMs, QRCs, kernels and quantum-state property estimation.

There are two important differences from an ordinary classical fixed-feature model that will be very important later.
\begin{itemize}
    \item[(i)] The features cannot be an arbitrary function of $\sigma$: the Born rule forces them to be linear functionals of the state, $\phi_b(\sigma)=\avg{\mu_b,\sigma}$. This does not limit the model's expressivity in $\bm{x}$, since the encoding $\bm{x}\mapsto\sigma(\bm{x})$ can still be highly nonlinear.
    \item[(ii)] The features are not directly available as exact real numbers but, in the real world, they have to be estimated from quantum measurements. The usefulness of the representation thus depends both on which operator directions are accessible and on how efficiently they can be obtained experimentally.
\end{itemize}

\subsection{Quantum Extreme Learning Machines}
\label{sec4:qelm}

\paragraph{From ELMs to QELMs}
A classical ELM uses a fixed hidden layer and trains only the output weights. In a QELM, the hidden layer is replaced by fixed quantum dynamics followed by a measurement~\cite{2021mujal,2023innocenti}. Each input is processed independently and the reservoir is reset before the next sample, so no temporal memory is required.

Let the input be a state $\rho$ on a Hilbert space $\mathcal{H}$ of dimension $d$. The reservoir applies a fixed quantum channel $\mathcal{E}$, possibly after coupling the input to ancillary degrees of freedom prepared in a fixed state. The output is then measured through a POVM $\{\mu_a^{\mathrm{phys}}\}_{a=1}^{\nout}$ with $\nout$ outcomes, producing
\begin{equation}
    p_a(\rho) = \avg{\mu_a^{\mathrm{phys}},\mathcal{E}(\rho)}.
\end{equation}
These outcome probabilities form the features of the QELM. In the notation of \Cref{sec4:qlr}, the number of features of a QELM is therefore the number of outcomes of its measurement, $\nfeat=\nout$, and the features are labeled by the outcome index $a$.

\begin{example}[Expectation values are POVM probabilities]
    Examples of reservoir features that fit this picture are expectation values of observables. If $O$ is a Hermitian observable with spectral decomposition $O=\sum_\lambda\lambda\Pi_\lambda$, the eigenprojectors $\{\Pi_\lambda\}$ already form a POVM, and its outcome probabilities $p_\lambda(\rho)=\avg{\Pi_\lambda,\rho}$ reproduce the expectation value as a linear combination, exactly as in \Cref{eq4:effective-observable} with effects $\mu_\lambda=\Pi_\lambda$ and weights $w_\lambda=\lambda$, so that $\Ob_{\bw}=O$:
    \begin{equation}
        \langle O\rangle_\rho = \avg{O,\rho} = \sum_\lambda\lambda\,p_\lambda(\rho).
    \end{equation}
    For a single qubit, take $O=\sigma_z$, whose eigenprojectors onto the computational basis are $\Pi_+=\ket0\!\bra0$ and $\Pi_-=\ket1\!\bra1$, with eigenvalues $\pm1$. Measuring $\sigma_z$ gives access to the outcome probabilities $p_\pm(\rho)=\avg{\Pi_\pm,\rho}$, with $p_++p_-=1$, and
    \begin{equation}
        \langle\sigma_z\rangle_\rho = p_+(\rho)-p_-(\rho).
    \end{equation}
    The probability vector and the expectation value therefore come from the same measurement: the expectation value is a fixed linear combination of the probabilities and, for two outcomes, normalization makes this relation invertible, $p_\pm=(1\pm\langle\sigma_z\rangle_\rho)/2$.
\end{example}

\paragraph{The effective measurement}
An interesting tool for QELMs is that the dynamics and the physical measurement can be compressed into a single measurement acting directly on the input~\cite{2023innocenti}. Let $\mathcal{E}^\dagger$ be the adjoint channel, defined by $\avg{X,\mathcal{E}(\rho)}=\avg{\mathcal{E}^\dagger(X),\rho}$.

\begin{proposition}[Effective POVM]
    \label{th4:effective-povm}
    The operators
    \begin{equation}
        \mu_a = \mathcal{E}^\dagger(\mu_a^{\mathrm{phys}}), \qquad a=1,\ldots,\nout,
        \label{eq4:effective-povm}
    \end{equation}
    form a POVM on $\mathcal{H}$ and satisfy $p_a(\rho)=\avg{\mu_a,\rho}$ for every input state $\rho$.
\end{proposition}

\begin{proof}
    The probability identity follows directly from the definition of the adjoint. Complete positivity of $\mathcal{E}$ implies complete positivity of $\mathcal{E}^\dagger$, so $\mu_a\geq0$. Moreover, because $\mathcal{E}$ is trace preserving, $\mathcal{E}^\dagger$ is unital, and so $\sum_a\mu_a=\mathcal{E}^\dagger(I)=I$.
\end{proof}

We call $\bmu=\{\mu_a\}_{a=1}^{\nout}$ the \emph{effective POVM} and collect the features $p_a(\rho)$ of a state $\rho$ in the vector
\begin{equation}
    \bp(\rho)\equiv\avg{\bmu,\rho}\in\R^{\nout}.
\end{equation}

From the point of view of the classical readout, a QELM is therefore simply a fixed effective measurement, generally a complicated one, performed on the input state. The internal reservoir does not need to be fully characterized: examples can teach the readout how to combine its outcomes. Photonic implementations have reconstructed quantum states after a quantum walk~\cite{2023zia,2024suprano} and estimated entanglement properties~\cite{2025assil,2025zia,2026bartolo,2026brusaschi}. For classical inputs, QELMs have been explored on superconducting and photonic platforms for molecular, collider-data and classification tasks~\cite{2024lomonaco,2026maier,2026montesinos}.

\paragraph{What can a QELM learn?}
Combining \Cref{eq4:effective-observable,eq4:effective-povm}, a QELM with a scalar linear readout predicts
\begin{equation}
    f_{\bw}(\rho) = \avg{\sum_a w_a\mu_a,\rho}.
\end{equation}
This gives an exact characterization of which properties of an arbitrary quantum input are accessible~\cite{2023innocenti}.

\begin{proposition}[Learnable observables]
    \label{th4:qelm-learnability}
    A QELM reproduces $y(\rho)=\avg{\Ob,\rho}$ for every input state if and only if
    \begin{equation}
        \Ob\in\operatorname{span}_{\R}\{\mu_a\}_{a=1}^{\nout}.
    \end{equation}
    In particular, every observable can be reconstructed if and only if the effective POVM is informationally complete, which requires at least $d^2$ linearly independent outcomes.
\end{proposition}

\begin{proof}
    If $\Ob=\sum_a w_a\mu_a$, the statement follows immediately. Conversely, if $\avg{\Ob-\Ob_{\bw},\rho}=0$ for every density operator, then the same identity holds for every Hermitian operator because density matrices span the real vector space $\mathrm{Herm}(\mathcal H)$. Choosing $\Ob-\Ob_{\bw}$ itself gives $\avg{\Ob-\Ob_{\bw},\Ob-\Ob_{\bw}}=0$, and hence $\Ob=\Ob_{\bw}$.
\end{proof}

\paragraph{Classical inputs and the role of the encoding}
For a classical input $\bm{x}$, the state $\rho(\bm{x})$ is itself a feature map and the prediction becomes
\begin{equation}
    f_{\bw}(\bm{x}) = \avg{\Ob_{\bw},\rho(\bm{x})}.
\end{equation}
The model is linear in the encoded state but generally nonlinear in $\bm{x}$. The encoding determines which functions of the classical data can appear at all, while the reservoir and the measurement determine which combinations of them are exposed to the readout. In fact, the complete function class available to any QELM based on a fixed encoding is contained in
\begin{equation}
    \mathcal{F}_{\mathrm{enc}} = \left\{\bm{x}\mapsto\avg{O,\rho(\bm{x})} : O\in\mathrm{Herm}(\mathcal H)\right\}.
\end{equation}
A more complicated reservoir can change the coefficients inside this class, but it cannot generate functional components that are absent from the encoding~\cite{2025xiong,2026gross}.

This is especially transparent in the Fourier representation introduced in \Cref{sec4:vqa-problems}. For Hamiltonian encodings, the accessible frequencies are fixed by the spectra of the encoding generators, while the quantum dynamics determine the coefficients multiplying those frequencies~\cite{2021schulda}. Simple angle encodings therefore provide a limited trigonometric spectrum, while entangling feature maps can introduce correlations between input variables~\cite{2019havlicek}. Re-uploading the data several times enlarges the accessible frequency set and can turn even very small circuits into universal function approximators~\cite{2020perez-salinas,2021schulda}. In general, the encoding is a crucial design choice for QELMs, and it is still an open question which encodings are most useful for which learning problems.

\paragraph{Training the QELM readout}
Let $\rhotr=\{\rho_i\}_{i=1}^{\ntr}$ be the training states and $y_i$ their targets. We collect the vectorized training states and effects as the columns of the matrices
\begin{equation}
    \Mrho\equiv\begin{pmatrix}\bv_{\rho_1}&\cdots&\bv_{\rho_{\ntr}}\end{pmatrix}\in\R^{d^2\times\ntr},
    \qquad
    \Mmu\equiv\begin{pmatrix}\bv_{\mu_1}&\cdots&\bv_{\mu_{\nout}}\end{pmatrix}\in\R^{d^2\times\nout}.
\end{equation}
The QELM feature matrix has one column $\bp_i\equiv\bp(\rho_i)$ for each training state,
\begin{equation}
    P_{ai} = \avg{\mu_a,\rho_i}, \qquad \bP=\avg{\bmu,\rhotr}=\Mmu^{\mathsf T}\Mrho\in\R^{\nout\times\ntr}.
    \label{eq4:qelm-probability-matrix}
\end{equation}
With $N$ measurements per state, the outcome counts $\hbn_i\sim\mathrm{Mult}(N,\bp_i)$, whose component $\es n_{ai}$ records how many times the outcome $a$ was observed, give the empirical frequencies $\hbp_i=\hbn_i/N$. These form the columns of the empirical probability matrix $\PN$, with entries $(\PN)_{ai}=\es n_{ai}/N$. We collect the targets in the column vector $\by=(y_1,\ldots,y_{\ntr})^{\mathsf T}$ and train the readout just as in \Cref{sec4:fixed-features}: for a single output, the readout matrix $W$ is the row $\bw^{\mathsf T}$ and the feature matrix $\Phi$ is replaced by $\PN$, so that we look for $\PN^{\mathsf T}\bw\simeq\by$. The minimum-norm least-squares solution uses the pseudoinverse~\cite{2023innocenti},
\begin{equation}
    \hw_\pinv=(\PN^{\mathsf T})^+\by.
\end{equation}
We can instead use ridge regression to reduce sensitivity to noisy or nearly dependent features
\begin{equation}
    \hw_\lambda=\left(\PN\PN^{\mathsf T}+\lambda I\right)^{-1}\PN\by, \qquad \lambda>0.
    \label{eq4:qelm-ridge}
\end{equation}
This is \Cref{eq4:ridge}, transposed, with the measured quantum feature matrix in place of $\Phi$.

\paragraph{Finite-shot training}
The exact probabilities in $\bP$ describe the features generated by the QELM, while training uses their finite-shot estimates in $\PN$. Shot noise can make the measured features appear to contain directions that are absent from the exact model and limit which functions can be resolved reliably~\cite{2023hu}. The pseudoinverse may then fit these noisy directions and retain a systematic error even as we add more training states~\cite{mind-the-rank}. We return to this problem in \Cref{ch:online-qml}, where we introduce online training, which uses the same measurement data in a different way~\cite{online}.

\paragraph{Which reservoirs are useful?}
A useful reservoir should expose information about the input through features that we can resolve with the available measurements. Scrambling can spread that information without immediately preventing state reconstruction, as shown by Vetrano \etal~\cite{2025vetrano}. For larger systems, however, strongly random dynamics can make the features of different inputs increasingly similar~\cite{2025xiong,2026dao}. We then need to consider both the information generated by a reservoir and how easily it can be measured. This question will also guide our comparison of reservoirs with different symmetries in \Cref{ch:correlation-qml}.

\subsection{Quantum Reservoir Computing}
\label{sec4:qrc}

\paragraph{Processing sequences}
Quantum reservoir computing extends the same fixed-dynamics philosophy to temporal data~\cite{2017fujii,2020fujii,2021mujal}. The reservoir is no longer reset after every input. Instead, an input sequence $x_1,x_2,\ldots$ drives a quantum state recursively through
\begin{equation}
    \rho_t = \mathcal{T}_{x_t}(\rho_{t-1}),
    \label{eq4:qrc-update}
\end{equation}
where $\mathcal{T}_{x_t}$ is an input-dependent quantum channel. At every time step we measure a set of observables and construct
\begin{equation}
    \phi_j(t) = \avg{O_j,\rho_t}, \qquad \bm{y}_t=W\bm{\phi}(t).
\end{equation}
Only $W$ is trained, usually after discarding an initial transient, exactly as in classical reservoir computing~\cite{2009lukosevicius}. Since $\rho_t$ depends on $\rho_{t-1}$, the current feature vector contains information about previous inputs and can solve tasks that a memoryless QELM cannot.

The original proposal by Fujii and Nakajima used a disordered interacting spin system as the reservoir~\cite{2017fujii}. At each time step the first qubit is reset to an input-dependent state, the complete spin system evolves under a fixed transverse-field Ising Hamiltonian, and local observables are sampled during the interval before the next input. Sampling several intermediate times creates additional \emph{virtual nodes}, increasing the number of readout features without increasing the number of physical qubits. This construction and other subsequent QRC architectures are reviewed in Ref.~\cite{2020fujii}.

QRC can also process quantum inputs. Ghosh \etal~\cite{2019ghosh} introduced a quantum reservoir-processing framework capable of recognizing entangled states and estimating nonlinear properties on families of quantum states. Quantum reservoir processing has also been demonstrated experimentally for bosonic state reconstruction and tomography~\cite{2025krisnanda}. The same basic principle remains: complicated quantum dynamics are kept fixed and only a simple classical output map is learned.

\paragraph{Echo-state and fading-memory properties}
A reservoir must remember the recent past, but it should not remember everything. The current state should eventually become independent of the arbitrary initial condition of the reservoir. This is the quantum version of the echo-state property (ESP)~\cite{2019chen,2024kobayashi}.

Consider two initial reservoir states $\rho_0$ and $\rho_0'$ driven by the same input sequence. For the standard full-state ESP we require
\begin{equation}
    \norm{\rho_t-\rho_t'}_1\longrightarrow0
\end{equation}
for large $t$. A simple sufficient condition is uniform contraction.

\begin{proposition}[Contraction and fading memory]
    \label{th4:qrc-contraction}
    Suppose that there is a constant $r<1$ such that
    \begin{equation}
        \norm{\mathcal{T}_x(X)}_1\leq r\norm{X}_1
    \end{equation}
    for every input $x$ and every traceless Hermitian $X$. Then two reservoir trajectories driven by the same sequence satisfy
    \begin{equation}
        \norm{\rho_t-\rho_t'}_1\leq2r^t.
    \end{equation}
    If two input histories coincide during their last $k$ steps, their present expectation values satisfy
    \begin{equation}
        \left|\avg{O_j,\rho_t-\rho_t'}\right|\leq2r^k\norm{O_j}_\infty.
    \end{equation}
\end{proposition}

\begin{proof}
    The difference $\rho_t-\rho_t'$ is traceless and evolves linearly through the same channel. Applying the contraction bound recursively gives the first inequality, using $\norm{\rho_0-\rho_0'}_1\leq2$. For histories that share the last $k$ inputs, the same argument starts $k$ steps in the past. The observable bound then follows from H\"older's inequality.
\end{proof}

The second statement is a direct form of fading memory. It also clarifies why some irreversible ingredient is required for the standard full-state ESP. A sequence of unitary channels preserves trace distance exactly and cannot forget two distinct initial states. The microscopic evolution can still be unitary, but the \emph{effective} reservoir update must include a non-unitary step, for example resetting an input subsystem, tracing out an ancilla, performing a measurement, or coupling the reservoir to an environment.

Chen and Nurdin showed that classes of dissipative quantum systems can approximate arbitrary nonlinear fading-memory maps~\cite{2019chen}, while Sannia \etal~\cite{2024sannia} demonstrated that dissipation (that is, the jump operators in a Lindblad equation) can itself be a computational resource and proved universality for a broad family of dissipative reservoirs. More recent work has generalized the ESP to non-stationary settings and to cases in which only a subsystem of the full reservoir needs to forget its initial condition~\cite{2024kobayashi}. These results seek to balance the memory and forgetting needed for functional quantum reservoir dynamics.

\paragraph{Memory and information-processing capacity}
Memory can be measured by training the readout to reproduce delayed inputs. For an independent zero-mean sequence, one possible capacity at delay $\tau$ is
\begin{equation}
    C_\tau = 1-\frac{\min_W\mathbb{E}\!\left[(W\bm{\phi}(t)-x_{t-\tau})^2\right]}{\mathbb{E}[x_t^2]}.
\end{equation}
Replacing the delayed input with nonlinear functions of previous inputs probes nonlinear processing. More generally, the information-processing capacity formalism shows that the sum of mutually orthogonal capacities is bounded by the number of linearly independent reservoir features~\cite{2012dambre}. Spin-based QRCs exhibit the corresponding trade-off between memory and nonlinear processing, and their capacity depends strongly on their dynamical phase~\cite{2021martinez-pena}. In these systems, good processing was found close to the transition towards thermalization, again suggesting that neither perfectly regular nor completely scrambled dynamics are generically optimal.

The reservoir, though, does not need to be a spin network. Continuous-variable systems provide another interesting platform: Nokkala \etal~\cite{2021nokkala} proved that Gaussian quantum systems are already sufficient for universal reservoir computing, with the input encoding supplying and tuning the nonlinearity of the overall input--output map. This reinforces the same lesson encountered for QELMs: a sophisticated nonlinear feature map can arise from the combination of encoding and dynamics even when the physical evolution is simple. For a fixed reservoir, the choice of measured observables is another design variable, and kernel-based training can be used to identify an effective measurement operator for a given task~\cite{2026grossa}.

\paragraph{The measurement problem}
QRC has an additional experimental difficulty that does not appear in a memoryless QELM. Measuring a single quantum reservoir generally disturbs the very state that stores its memory. With the standard approach~\cite{2017fujii}, the entire input history is repeated for every measurement to avoid this back-action. This means, though, that the number of reservoir evolutions grows linearly with the number of measurement shots and quadratically with the length of the input sequence, since every shot at time step $k$ requires replaying all $k$ previous inputs.

Mujal \etal~\cite{2023mujal} studied this problem explicitly and proposed two practical strategies. One exploits fading memory and repeats only a finite window of recent inputs after a projective measurement. The other uses weak measurements, which extract less information at each step but disturb the reservoir less strongly and allow genuine online processing. A different solution is to embrace the measurement back-action~\cite{2024kobayashia}.

\paragraph{Implementations and scalability}
QRC has now been explored on a wide range of physical platforms. Dissipative gate-based reservoirs have been demonstrated on noisy superconducting quantum processors~\cite{2020chen}, and large analog neutral-atom devices have recently implemented reservoir learning with up to $108$ qubits~\cite{2024kornjaca}. For chaotic time-series forecasting, the finite number of measurement shots also changes how the readout should be trained~\cite{2024ahmed}. These studies show why fixed-dynamics approaches are attractive: the quantum system can be used essentially as it is, without an outer loop that repeatedly optimizes its internal gates.

Scalability still depends on whether the measured features remain distinguishable. Sannia \etal~\cite{2025sannia} showed that time-series QRC with scrambling reservoirs can suffer exponential concentration and that Hamiltonian symmetries can help with it. Xiong \etal~\cite{2026xiong} similarly analyzed temporal quantum processing with scrambling and noise, finding that large scrambling reservoirs can lose distinguishability exponentially with system size.

\subsection{Other Quantum Linear-Regression Protocols}
\label{sec4:other-qlr}

\paragraph{Quantum kernels}
Quantum kernel methods use a fixed quantum encoding to evaluate similarities between inputs rather than explicitly constructing a finite feature vector~\cite{2019schuld,2019havlicek}. For an encoding $\bm{x}\mapsto\rho(\bm{x})$, the most common example is the fidelity kernel
\begin{equation}
    k_Q(\bm{x},\bm{x}') = \avg{\rho(\bm{x}),\rho(\bm{x}')}.
    \label{eq4:fidelity-kernel}
\end{equation}
For pure states this becomes
\begin{equation}
    k_Q(\bm{x},\bm{x}') = \left|\langle\psi(\bm{x})|\psi(\bm{x}')\rangle\right|^2.
\end{equation}
The quantum processor estimates the Gram matrix $K_{ij}=k_Q(\bm{x}_i,\bm{x}_j)$, which is then passed to an ordinary classical kernel method like in \Cref{eq4:kernel-ridge}. This construction underlies both early quantum feature-space proposals~\cite{2019schuld,2019havlicek} and rigorous examples of supervised quantum advantage~\cite{2021liu,2023jager}. The quantum circuit cost of training a support-vector machine from estimated kernel entries must also be accounted for~\cite{2024gentinetta}.

The connection with QLR is immediate when the inputs are themselves quantum states. A kernel predictor has the form
\begin{equation}
    f(\rho) = \sum_{i=1}^{\ntr}\alpha_i\avg{\rho_i,\rho} = \avg{\sum_i\alpha_i\rho_i,\rho}.
\end{equation}
The training states themselves act as the feature operators and the learned effective observable is $\Ob_{\bm{\alpha}}=\sum_i\alpha_i\rho_i$. A QELM fixes its operators through a physical measurement, while a fidelity-kernel model uses the training data themselves to define them.

\paragraph{Inductive bias and kernel concentration}
The usefulness of a kernel is determined by its geometry rather than by the dimension of its feature space: a useful quantum kernel should provide an inductive bias aligned with the target while being difficult to reproduce classically~\cite{2021kubler}. In large fidelity feature spaces, encoded inputs tend to become almost orthogonal and the kernel entries concentrate exponentially, requiring exponentially many shots to resolve them~\cite{2022li,2024thanasilp}. Projected kernels and bandwidth tuning have been proposed to control this geometry~\cite{2021huang,2022shaydulin,2023canatar}.

\paragraph{Measurement-based linear post-processing}
The same fixed measurement philosophy also appears outside the usual QELM and kernel terminology, for example in classical shadows~\cite{2020huang,2023innocentia}, in property estimation from fixed analog dynamics or reservoir processing~\cite{2023tran,2024li}, and in linear post-processing of time-correlated readout records~\cite{2024khan}.

\subsection{A Unified View of Quantum Linear Regression}
\label{sec4:qlr-unified}

\paragraph{The quantum representer theorem}
The connection between kernels and QLR seen in \Cref{sec4:other-qlr} can be made formal. Consider the complete family of linear quantum models
\begin{equation}
    f_O(\bm{x}) = \avg{O,\rho(\bm{x})},
\end{equation}
where $O$ can be any Hermitian operator. The classical representer theorem~\cite{2001scholkopf} then applies directly in Hilbert--Schmidt operator space. Schuld~\cite{2021schuld} used this observation to show that supervised linear quantum models can always be kernelized.

\begin{proposition}[Quantum representer theorem]
    \label{th4:quantum-representer}
    Let $\lambda>0$ and let $O_\star$ minimize
    \begin{equation}
        \sum_{i=1}^{\ntr}\ell\!\left(\avg{O,\rho(\bm{x}_i)},y_i\right)+\lambda\norm{O}_{\mathrm{HS}}^2
    \end{equation}
    over $O\in\mathrm{Herm}(\mathcal H)$. Then
    \begin{equation}
        O_\star = \sum_{i=1}^{\ntr}\alpha_i\rho(\bm{x}_i)
    \end{equation}
    for some real coefficients $\alpha_i$, and consequently
    \begin{equation}
        f_{O_\star}(\bm{x}) = \sum_{i=1}^{\ntr}\alpha_i k_Q(\bm{x}_i,\bm{x}).
    \end{equation}
    For the squared loss, one possible solution is
    \begin{equation}
        \bm{\alpha} = (K+\lambda I)^{-1}\bm{y}.
    \end{equation}
\end{proposition}

\begin{proof}
    Decompose $O=O_\parallel+O_\perp$, where $O_\parallel$ lies in the real span of the training states and $O_\perp$ is Hilbert--Schmidt orthogonal to all of them. The empirical loss depends only on $O_\parallel$, while
    \begin{equation}
        \norm{O}_{\mathrm{HS}}^2 = \norm{O_\parallel}_{\mathrm{HS}}^2+\norm{O_\perp}_{\mathrm{HS}}^2.
    \end{equation}
    Since $\lambda>0$, a minimizer cannot contain a nonzero $O_\perp$. Writing $O_\star=\sum_i\alpha_i\rho(\bm{x}_i)$ then gives the kernel expansion. For the squared loss, inserting this expression into the regularized objective yields the kernel-ridge solution above.
\end{proof}

The theorem is important, but it should not be interpreted as saying that every explicit quantum model should actually be replaced by its kernel version. It guarantees an optimal representation for the regularized empirical objective inside a fixed feature space. It does not guarantee that the kernelized model has the best sample complexity, generalization or quantum-resource requirements.

\paragraph{Beyond kernel methods}
This distinction was made explicit by Jerbi \etal~\cite{2023jerbi}, who showed that a broad class of quantum learning models, including data re-uploading circuits, can be written as linear models in quantum feature spaces. Within this common framework, explicit and implicit (kernel) models can still have very different resource requirements: they constructed learning problems where kernel methods need exponentially more training data than the corresponding explicit models. Thus, kernelization establishes a mathematical equivalence but does not guarantee equal learning efficiency.

Quantum kernels can certainly realize classically difficult inductive biases~\cite{2021liu,2023jager}. The harder question is whether the kernel representation is the most resource-efficient way of exploiting that bias for the task at hand.

\paragraph{Unified viewpoint and perspectives}
In the language of \Cref{eq4:effective-observable}, QELMs, QRCs and quantum kernels are all different ways of choosing the operators that define the effective observable. QELMs use a fixed effective measurement, QRCs add a dynamical state whose observables depend on the input history, and kernel methods use the training states themselves as an implicit feature basis. Classical shadows and related measurement-processing protocols show that the same viewpoint also extends naturally to quantum characterization tasks.

The lesson is not that all these models should be reduced to kernels~\cite{2021schuld,2023jerbi}, but that they share the same structure while differing in how the feature operators are chosen and how costly they are to measure. This leaves a broad design space for fixed quantum processors: one can engineer encodings, many-body dynamics, measurements, memory, and classical post-processing together, without introducing the VQA loop (and its problems) and without necessarily paying a kernel-evaluation cost quadratic in the number of training points. The central open question is then the one identified in \Cref{sec4:vqa-problems}: whether structured quantum dynamics can expose task-relevant features (or temporal correlations) that are measurable with realistic resources but are difficult for an equally efficient classical feature generator to reproduce. QELMs and QRCs provide a particularly clean setting in which to ask this question because the quantum representation and the classical learning stage remain separated.

%% file: chapters/5-online.tex
\chapter{Online Training for Quantum Machine Learning}
\label{ch:online-qml}

In \Cref{sec4:qelm}, we saw that a quantum extreme learning machine (QELM) trains a classical readout on the outcomes of a fixed quantum process. In theoretical models, the training states can be measured as many times as needed to estimate the outcome probabilities almost perfectly. In practice, however, each training state may be prepared and measured only a few times. To achieve good quantum learning performance in the NISQ era, we need a training method that can work with as few resources as possible.

Here, we show that the standard training methods for QLR introduced in \Cref{sec4:qelm}, which use pseudoinverse or ridge regression, can have a systematic bias due to the finite number of measurement shots~\cite{mind-the-rank}.

In this chapter, we develop \emph{Online Training} (OT), following our manuscript~\cite{online}. OT uses the same experimental outcomes but combines each observed outcome with its known input state to reconstruct the effective measurement and the readout. We show that OT has a leading error that decreases with the inverse of the total number of training measurements and that it can be implemented online, without storing the complete training history.

\paragraph{Chapter outline}
We begin with the finite-shot problem in \Cref{sec5:finite-shot-qlr}, then build OT and explain its frame interpretation in \Cref{sec5:online-training}. We test its resource scaling numerically in \Cref{sec5:numerical-results}. In \Cref{sec5:ot-priors} we use prior knowledge to reduce the classical cost and track the extra error it introduces, and we discuss the implications in \Cref{sec5:online-discussion}.

\section{Finite-Shot Training of Quantum Linear Regression}
\label{sec5:finite-shot-qlr}

We consider the QELM of \Cref{sec4:qelm} and one target observable $\Ob$ on a $d$-dimensional input space, with $y(\rho)=\avg{\Ob,\rho}$. Its features are the outcome probabilities $\bp(\rho)$ of the effective POVM $\bmu=\{\mu_a\}_{a=1}^{\nout}$ of \Cref{th4:effective-povm}, so that the number of features is the number of outcomes $\nout$. The learnability condition for $\Ob$ is given in \Cref{th4:qelm-learnability}.

As in \Cref{eq4:qelm-probability-matrix}, we measure each of the $\ntr$ known training states $N$ times. The counts $\es n_{ai}$ give the empirical probability matrix $\PN$, with $(\PN)_{ai}=\es n_{ai}/N$, while $P_{ai}=\avg{\mu_a,\rho_i}$ denotes the exact probability. For the labels $\by=(y(\rho_1),\ldots,y(\rho_{\ntr}))^{\mathsf T}$, standard least-squares training gives
\begin{equation}
    \hw_\pinv=(\PN^{\mathsf T})^+\by.
    \label{eq5:pinv-readout}
\end{equation}
Ridge regression instead uses the regularized readout $\hw_\lambda$ of \Cref{eq4:qelm-ridge}.

\paragraph{Why the low-shot regime is different}
With few shots, each column $\hbp_i$ of $\PN$ is a poor estimate of its exact probability vector $\bp_i$. At $N=1$, it is simply a one-hot vector recording the observed outcome. The ideal matrix $\bP=\Mmu^{\mathsf T}\Mrho$ is constrained by the $d^2$-dimensional operator space, so that $\operatorname{rank}(\bP)\leq d^2$, but shot noise can lift its exact linear dependencies and make $\PN$ full rank. Since the Moore--Penrose inverse is continuous only when the rank is preserved, $\E[\PN]=\bP$ does not imply $\E[\PN^+]=\bP^+$~\cite{1977stewart,1990stewart}.

The pseudoinverse readout of \Cref{eq5:pinv-readout} treats shot-noise fluctuations as genuine feature directions, much as in errors-in-variables regression, where noisy inputs change the estimator itself~\cite{1995bishop,2012loh}. More training states cannot then remove the bias: every new column has the same finite-shot noise.

To quantify only the error created during training, we evaluate a trained readout using exact probabilities at test time. If $\Ob_{\hw}=\sum_a\es w_a\mu_a$ is the effective observable of \Cref{eq4:effective-observable} generated by the learned readout $\hw$, we define
\begin{equation}
    \MSE^{(\infty)}(\hw)=\E_{\sigma}\!\left[\avg{\Ob_{\hw}-\Ob,\sigma}^2\right],
    \label{eq5:mse-infinite}
\end{equation}
where the expectation is over the test-state ensemble. The superscript $(\infty)$ indicates that the test probabilities themselves are evaluated in the infinite-shot limit. Finite-shot inference would add the ordinary estimator variance of the final readout on top of \Cref{eq5:mse-infinite}.

\Cref{eq5:mse-infinite} is the error of one trained readout, which is itself random: it depends on the training data $\mathcal D_{\mathrm{tr}}=\{(\rho_i,\hbn_i)\}_{i=1}^{\ntr}$, that is, on which training states were drawn and on which outcomes were observed. Averaging over them gives
\begin{equation}
    \MSE^{(\infty)}(N,\ntr)\equiv\E_{\mathcal D_{\mathrm{tr}}}\!\left[\MSE^{(\infty)}(\hw)\right],
    \label{eq5:mse-avg}
\end{equation}
a function of the training resources $N$ and $\ntr$ only. The asymptotic laws discussed in this chapter refer to this averaged error, which we simply write as $\MSE^{(\infty)}$ with a subscript for the training method.

\begin{proposition}[Finite-shot floor of pseudoinverse training]
    In the perturbative regime considered in Ref.~\cite{mind-the-rank}, standard pseudoinverse training has the leading infinite-test-shot error
    \begin{equation}
        \MSE_\pinv^{(\infty)}\simeq\frac{b^2}{N^2}+\frac{V}{N\ntr}.
        \label{eq5:mse-pinv}
    \end{equation}
    The squared-bias and variance coefficients $b^2$ and $V$, averaged over the test states, depend on the training ensemble, target and effective measurement, but not on $N$ or $\ntr$.
\end{proposition}

The variance term $V/(N\ntr)$ in \Cref{eq5:mse-pinv} decreases with the total number of training measurements. The bias term $b^2/N^2$ is independent of $\ntr$. At fixed shots per state, increasing the size of the training set therefore eventually leaves a residual contribution proportional to $N^{-2}$. This is the finite-shot plateau that OT is designed to remove.

\section{Online Training}
\label{sec5:online-training}

Online Training uses each known input state together with its observed measurement outcome to estimate the effective POVM. It then represents the target observable in the dual frame of that estimate. These two steps use the same experimental outputs as \Cref{eq5:pinv-readout}.

This approach is close to detector tomography, which reconstructs a measurement from known probe states and their observed outcomes~\cite{2001fiurasek,2009lundeen,2023xiao,2026zambrano}. It also resembles shadow methods that turn individual events into reusable estimators~\cite{2020huang,2023kunjummen,2024levy}. Here, though, we reconstruct the effective reservoir POVM relevant to the QELM readout; we do not need a full description of the reservoir channel.

\subsection{The Training Algorithm}
\label{sec5:ot-algorithm}

\begin{figure}[t]
    \centering
    \includegraphics[width=\textwidth]{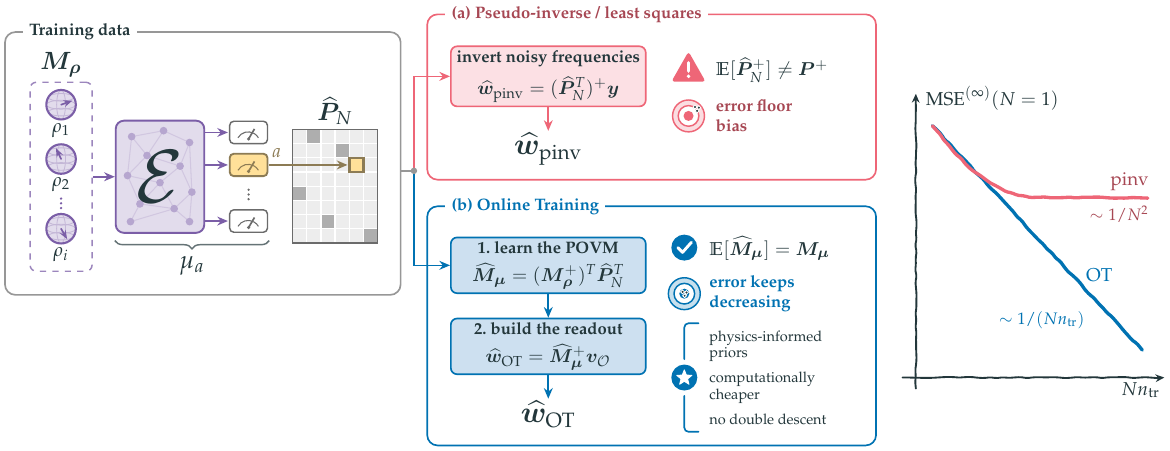}
    \caption[Online Training and pseudoinverse training]{Comparison between Online Training and standard pseudoinverse training. \emph{Left:} the training states $\rho_i$, collected in $\Mrho$, are sent into the reservoir $\mathcal E$ and then measured; each observed outcome $a$ increments the entry $(a,i)$ of the empirical probability matrix $\PN$. \emph{Middle (a):} pseudoinverse (least-squares) training fits the linear readout directly on the noisy frequencies, $\hw_\pinv=(\PN^{\mathsf T})^+\by$. Since $\E[\PN^+]\neq\bP^+$, the readout is biased and its error saturates at the finite-shot floor $b^2/N^2$. \emph{Middle (b):} OT first learns the effective POVM by inverting the known states, $\hatMmu=(\Mrho^+)^{\mathsf T}\PN^{\mathsf T}$, an unbiased estimate, and then builds the readout from it, $\hw_\OT=\hatMmu^+\bv_\Ob$, so that its error keeps decreasing as $1/(N\ntr)$. \emph{Right:} schematic behavior of $\MSE^{(\infty)}$ as a function of the total number of measurement events $N\ntr$.}
    \label{fig5:ot-setup}
\end{figure}

\paragraph{Matrix formulation}
The distinction is particularly simple in the matrix notation of \Cref{eq4:qelm-probability-matrix}. The vectorized training states and effects are the columns of $\Mrho\in\R^{d^2\times\ntr}$ and $\Mmu\in\R^{d^2\times\nout}$, and the exact probability matrix is
\begin{equation}
    \bP=\Mmu^{\mathsf T}\Mrho.
\end{equation}
Writing the target as the vector $\bv_\Ob$, the labels satisfy
\begin{equation}
    \by=\Mrho^{\mathsf T}\bv_\Ob.
\end{equation}

OT first reconstructs the measurement by regressing the empirical probabilities against the known states,
\begin{equation}
    \hatMmu=(\Mrho^+)^{\mathsf T}\PN^{\mathsf T},
    \label{eq5:ot-measurement-matrix}
\end{equation}
whose columns are the estimated effects, and then represents the target observable using the reconstructed effects, as the minimum-norm solution of $\hatMmu\bw=\bv_\Ob$,
\begin{equation}
    \hw_\OT=\hatMmu^+\bv_\Ob=\big((\Mrho^+)^{\mathsf T}\PN^{\mathsf T}\big)^+\bv_\Ob.
    \label{eq5:ot-readout-matrix}
\end{equation}
By $\by=\Mrho^{\mathsf T}\bv_\Ob$, the standard readout of \Cref{eq5:pinv-readout} is $\hw_\pinv=(\PN^{\mathsf T})^+\Mrho^{\mathsf T}\bv_\Ob$. It inverts $\PN$ directly, while \Cref{eq5:ot-readout-matrix} first uses the known states to reconstruct the measurement. \Cref{fig5:ot-setup} compares the two paths.

\paragraph{Online accumulation}
\Cref{eq5:ot-measurement-matrix} does not require us to keep $\Mrho$ or $\PN$ in memory. Using the identity $\Mrho^+=\Mrho^{\mathsf T}(\Mrho\Mrho^{\mathsf T})^+$~\cite{2012barata}, we only need the two accumulators
\begin{equation}
    \es\F_\rho=\Mrho\Mrho^{\mathsf T}=\sum_{i=1}^{\ntr}\bv_{\rho_i}\bv_{\rho_i}^{\mathsf T}, \qquad \Cm=\PN\Mrho^{\mathsf T}=\sum_{i=1}^{\ntr}\hbp_i\bv_{\rho_i}^{\mathsf T},
    \label{eq5:ot-accumulators}
\end{equation}
where $\hbp_i$ is the empirical outcome-frequency vector for training state $\rho_i$. The first accumulator is the state frame that we will meet in \Cref{sec5:ot-frames}. Both accumulators can be updated as the data arrive. When a readout is needed, the estimated measurement is
\begin{equation}
    \hatMmu^{\mathsf T}=\Cm\es\F_\rho^+,
\end{equation}
and \Cref{eq5:ot-readout-matrix} gives the final layer. \Cref{alg5:online-training} summarizes the procedure.

\begin{algorithm}[t]
    \begin{ruledalgorithmic}
        \Require States $\{\rho_i\}_{i=1}^{\ntr}$, counts $\{\hbn_i\}_{i=1}^{\ntr}$, shots per state $N$, target $\bv_\Ob$
        \Ensure Readout $\hw_\OT$
        \State $\es\F_\rho\leftarrow0\in\R^{d^2\times d^2}$
        \State $\Cm\leftarrow0\in\R^{\nout\times d^2}$
        \For{$i=1,\ldots,\ntr$}
            \State $\hbp_i\leftarrow\hbn_i/N$
            \State $\es\F_\rho\leftarrow\es\F_\rho+\bv_{\rho_i}\bv_{\rho_i}^{\mathsf T}$
            \State $\Cm\leftarrow\Cm+\hbp_i\bv_{\rho_i}^{\mathsf T}$
        \EndFor
        \State $\hatMmu^{\mathsf T}\leftarrow\Cm\es\F_\rho^+$
        \State $\hw_\OT\leftarrow\hatMmu^+\bv_\Ob$
        \State \Return $\hw_\OT$
    \end{ruledalgorithmic}
    \caption[Online Training algorithm]{Online Training. The accumulators $\es\F_\rho$ and $\Cm$ of \Cref{eq5:ot-accumulators} are updated one training state at a time, so neither $\Mrho$ nor $\PN$ needs to be stored. The two pseudoinverses are computed only when the readout is requested.}
    \label{alg5:online-training}
\end{algorithm}

\paragraph{Sequential pseudoinverse}
Standard training can also be carried out sequentially. Using the identity $(\PN^{\mathsf T})^+=(\PN\PN^{\mathsf T})^+\PN$~\cite{2012barata}, the readout of \Cref{eq5:pinv-readout} can be written as
\begin{equation}
    \hw_\pinv=\widehat{\bm G}^+\widehat{\bm c},
    \qquad
    \widehat{\bm G}=\PN\PN^{\mathsf T}=\sum_{i=1}^{\ntr}\hbp_i\hbp_i^{\mathsf T},
    \qquad
    \widehat{\bm c}=\PN\by=\sum_{i=1}^{\ntr}y_i\,\hbp_i.
    \label{eq5:pinv-gram}
\end{equation}
The $\nout\times \nout$ matrix $\widehat{\bm G}$ is the Gram matrix of the rows of $\PN$: its entry $\widehat G_{ac}=\sum_i(\PN)_{ai}(\PN)_{ci}$ is the overlap between the empirical frequencies of outcomes $a$ and $c$ across the training set. Like $\es\F_\rho$ and $\Cm$, both sums can be updated as the data arrive, but their size is set by the number of outcomes $\nout$ instead of the operator-space dimension $d^2$. We return to this difference when comparing the computational costs in \Cref{sec5:ot-scaling}.

\subsection{Frame Interpretation}
\label{sec5:ot-frames}

We now look more closely at the two pseudoinverses of \Cref{eq5:ot-measurement-matrix,eq5:ot-readout-matrix}. Each of them is the inversion of a frame operator, which describes how well an overcomplete family of operators probes the directions of operator space~\cite{2004renes,2013casazza,2016casazza}. The first step inverts the frame of the training states and recovers the effective measurement of \Cref{th4:effective-povm}. The second inverts the frame of the reconstructed measurement and gives its dual readout.

\paragraph{The state frame}
For the realized training set, the empirical state-frame operator is
\begin{equation}
    \es\F_\rho(A)=\sum_{i=1}^{\ntr}\avg{\rho_i,A}\rho_i,
    \qquad
    \es\F_\rho=\sum_{i=1}^{\ntr}\bv_{\rho_i}\bv_{\rho_i}^{\mathsf T}=\Mrho\Mrho^{\mathsf T},
\end{equation}
so it is exactly the accumulator of \Cref{eq5:ot-accumulators}. We do not normalize it by the number of training states, so that its eigenvalues grow linearly with $\ntr$. Its support is the operator subspace spanned by the training states. For an exact outcome probability $p_a(\rho_i)=\avg{\mu_a,\rho_i}$ we have
\begin{equation}
    \sum_{i=1}^{\ntr}p_a(\rho_i)\rho_i=\es\F_\rho(\mu_a).
\end{equation}
This means that the inverse state frame is exactly the object that converts the probability-weighted sum of the training states back into the corresponding measurement effect. This is the linear inversion step of quantum detector tomography, with the training states playing the role of the known probe states, which must span the operator space for the detector to be fully reconstructed~\cite{2009lundeen,2012zhang}.

\begin{proposition}[OT measurement estimator]
    For a fixed realization of the training states $\rhotr=\{\rho_i\}_{i=1}^{\ntr}$, define
    \begin{equation}
        \es\mu_a=\frac{1}{N}\sum_{i=1}^{\ntr}\es n_{ai}\,\es\F_\rho^+(\rho_i).
        \label{eq5:ot-povm-estimator}
    \end{equation}
    If the training states span the relevant operator space, then the estimator is conditionally unbiased with respect to the measurement statistics, that is, to all the counts $\{\hbn_i\}_{i=1}^{\ntr}$ at fixed training states,
    \begin{equation}
        \E_{\{\hbn_i\}}\!\left[\es\mu_a\mid\rhotr\right]=\mu_a.
    \end{equation}
    If the state frame is not full rank, the same construction reconstructs the component of $\mu_a$ contained in the support of $\es\F_\rho$.
\end{proposition}

The last statement follows from the projector property of the Moore--Penrose inverse on the support of a rank-deficient operator~\cite{2012barata}. Since $\Mrho^+=\Mrho^{\mathsf T}(\Mrho\Mrho^{\mathsf T})^+$, the $a$th column of $\hatMmu=(\Mrho^+)^{\mathsf T}\PN^{\mathsf T}=(\Cm\es\F_\rho^+)^{\mathsf T}$ is exactly $\bv_{\es\mu_a}$, so this estimator is the first step of \Cref{alg5:online-training}. The empirical inverse in \Cref{eq5:ot-povm-estimator} is crucial, as in the noiseless limit it cancels the state frame of the same realized training sample. This is why full OT does not acquire a separate finite training state error when the probabilities are known exactly.

\paragraph{The measurement frame and its dual}
Once the effects have been estimated, define the corresponding POVM frame
\begin{equation}
    \es\F_\mu(A)=\sum_{a=1}^{\nout}\avg{\es\mu_a,A}\es\mu_a,
    \qquad
    \es\F_\mu=\hatMmu\hatMmu^{\mathsf T}.
\end{equation}
The canonical dual effects are $\dualmu_a=\es\F_\mu^+(\es\mu_a)$. They provide the coefficients needed to represent an observable in the span of the learned measurement. Since $\hatMmu^+=\hatMmu^{\mathsf T}(\hatMmu\hatMmu^{\mathsf T})^+$, the readout $\hw_\OT=\hatMmu^+\bv_\Ob$ of \Cref{eq5:ot-readout-matrix} has exactly these dual coefficients as entries.

\begin{proposition}[Canonical-dual OT readout]
    Define the OT coefficients
    \begin{equation}
        \es w_a=\avg{\dualmu_a,\Ob}=\avg{\es\F_\mu^+(\es\mu_a),\Ob}=\avg{\es\mu_a,\es\F_\mu^+(\Ob)}.
        \end{equation}
    If $\Ob\in\operatorname{span}\{\es\mu_a\}$, then the learned measurement reconstructs the target exactly inside its own model,
    \begin{equation}
        \sum_{a=1}^{\nout}\es w_a\es\mu_a=\Ob.
    \end{equation}
\end{proposition}

The condition of \Cref{th4:qelm-learnability} now applies to the reconstructed measurement. If its span misses $\Ob$, measurement reconstruction alone cannot remove that representation error.

\subsection{Error Scaling and Computational Advantage}
\label{sec5:ot-scaling}

\paragraph{The leading OT law}
For an informationally complete effective POVM, a spanning training ensemble and sufficiently small measurement-estimation error, the leading OT training error is
\begin{equation}
    \MSE_\OT^{(\infty)}\simeq\frac{V_\OT}{N\ntr}.
    \label{eq5:mse-ot}
\end{equation}
The complete derivation can be found in Ref.~\cite{online}. The relevant point is the resource dependence: the error is controlled by the total number $N\ntr$ of resources and does not have a finite-shot plateau like in \Cref{eq5:mse-pinv}.

The coefficient has a simple interpretation. Let $\F_\mu=\Mmu\Mmu^{\mathsf T}$ be the exact POVM frame and consider the ideal readout $\bw_\ex=\Mmu^+\bv_\Ob$, the minimum-norm solution of $\Ob_{\bw}=\Ob$, whose components are the ideal canonical weights
\begin{equation}
    w_{\ex,a}=\avg{\mu_a,\F_\mu^{-1}(\Ob)}.
    \label{eq5:ideal-canonical-weights}
\end{equation}
For $\rho$, the single-shot variance of this ideal readout is the usual variance associated with a linear estimator built from an informationally complete measurement~\cite{2007dariano,2014zhu,2023innocentia}
\begin{equation}
    V_\ex(\rho,\Ob)=\sum_{a=1}^{\nout}p_a(\rho)(w_{\ex,a})^2-\avg{\Ob,\rho}^2.
\end{equation}
The coefficient $V_\OT$ is obtained by averaging this measurement variance after it is transferred through the inverse state frame to the test ensemble. For Haar-random pure training and test states, using the population-frame approximation that we will show in \Cref{eq5:state-average-frame}, this simplifies to
\begin{equation}
    V_\OT=d^2\,\E_\rho[V_\ex(\rho,\Ob)].
    \label{eq5:beta1-variance}
\end{equation}
Comparing \Cref{eq5:mse-ot,eq5:mse-pinv}, both methods have a $1/(N\ntr)$ term, but pseudoinverse training also has the finite-shot floor $b^2/N^2$. We examine their high-shot coefficients in \Cref{sec5:mse-dimension}.

\paragraph{Computational cost}
OT is also naturally cheaper to compute than a dense pseudoinverse regression when the measurement is overcomplete and the number of training samples is large. We use the standard dense-linear-algebra costs for matrix multiplication and SVD-based pseudoinverses~\cite{2012golub}. Consider the regime
\begin{equation}
    \ntr\gg \nout\gg d^2.
\end{equation}
A dense sequential pseudoinverse implementation accumulates the $\nout\times \nout$ Gram matrix $\widehat{\bm G}$ of \Cref{eq5:pinv-gram}. Each rank-one update $\hbp_i\hbp_i^{\mathsf T}$ costs $O(\nout^2)$ operations, while the final pseudoinverse of $\widehat{\bm G}$ costs $O(\nout^3)$, which is subleading for $\ntr\gg \nout$. The leading computational $T$ and memory $S$ costs are then
\begin{equation}
    T_\pinv=O(\ntr \nout^2), \qquad S_\pinv=O(\nout^2).
\end{equation}
OT instead accumulates the matrices of \Cref{eq5:ot-accumulators}, giving
\begin{equation}
    T_{\OT}=O(\ntr \nout d^2), \qquad
    S_{\OT}=O(d^4+\nout d^2).
\end{equation}
Writing $\ntr=\alpha_\rho d^2$ and $\nout=\alpha_\mu d^2$, with the overcompleteness parameters $\alpha_\rho\gg\alpha_\mu\gg1$ that we will define in \Cref{eq5:frame-overcompleteness}, the dense costs become
\begin{equation}
    T_\pinv=O(\alpha_\rho\alpha_\mu^2d^6), \qquad T_\OT=O(\alpha_\rho\alpha_\mu d^6).
\end{equation}
The gain is therefore a factor of order $\alpha_\mu=\nout/d^2$ in this regime.

In this comparison we have only worked with dense matrices. In the case $N=1$, the single-shot matrix $\PN$ is sparse and every feature vector is a one-hot vector. The Gram matrix is diagonal and in this case the pseudoinverse can be cheaper than OT. Still, we have to take into account that the statistical error in this regime is affected by the finite-shot plateau.

\section{Numerical Results}
\label{sec5:numerical-results}

We now compare the performance of OT with standard pseudoinverse training. Ridge regression is not shown in the figures: in these benchmarks it coincides with the pseudoinverse, except that it removes the interpolation peak discussed in \Cref{sec5:prior-error}. 

We will use as a benchmark the reconstruction of a rank-one projector $\Ob=\proj$, with $\ket\phi$ taken Haar random. The training and test states are also Haar-random pure states. The effective POVM is resampled in every repetition as a \emph{Haar POVM}: we use a Haar-random isometry $K\in\mathbb{C}^{\nout\times d}$ with $K^\dagger K=I_d$, sampled as the first $d$ columns of a Haar-random unitary on $\mathbb{C}^{\nout}$, and take the effects~\cite{2020heinosaari}
\begin{equation}
    \mu_a=\ket{k_a}\!\bra{k_a}, \qquad \ket{k_a}=K^\dagger\ket a.
    \label{eq5:haar-povm}
\end{equation}
The only exception is \Cref{sec5:mse-dimension}, where we use a balanced POVM. We always evaluate the test MSE from exact probabilities so that the results isolate the error introduced during training, following \Cref{eq5:mse-infinite}. The three prior-informed variants of OT will be compared on the same task in \Cref{sec5:ot-priors}.

\subsection{Scaling with Training Resources}
\label{sec5:mse-resources}

\begin{figure}[t]
    \centering
    \includegraphics[width=0.6\textwidth]{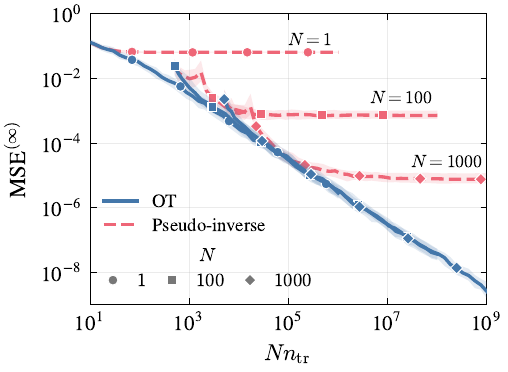}
    \caption[OT and pseudoinverse MSE versus the total measurements]{Infinite-test-shot MSE as a function of the total number of measurement events $N\ntr$, for a single-qubit input ($d=2$) with $\nout=16$ outcomes and $N=1,100,1000$ shots per state (markers), with $\ntr>d^2$. The OT curves collapse onto a single line $\propto1/(N\ntr)$, while each pseudoinverse curve leaves it and saturates at its own floor $b^2/N^2$, which decreases with $N$. The double-descent peak of the pseudoinverse is absent in OT. Ridge regression is not shown, as here it coincides with the pseudoinverse. Curves show the median over $100$ independent repetitions and shaded bands the $30$th to $70$th percentiles.}
    \label{fig5:example-panel}
\end{figure}

The first question is the one that motivated OT: if every state can only be measured with a limited number of shots, can additional training states still improve the model? To answer it, \Cref{fig5:example-panel} shows the error of both methods as a function of the total number of measurement events $N\ntr$, for different numbers of shots per state.

The OT curves for different $N$ collapse onto a single line, as predicted by \Cref{eq5:mse-ot}. For OT, only the total number of measurement events matters: to leading order, measuring a new training state or measuring an old one again reduces the error by the same amount. In particular, even with a single shot per state, the OT error keeps decreasing as $1/\ntr$.

Each pseudoinverse curve instead follows the same line only up to a point, and then leaves it at its own floor $b^2/N^2$, in agreement with \Cref{eq5:mse-pinv}. Increasing $N$ only delays the onset of the floor, and in the high-shot regime both methods follow the same $1/(N\ntr)$ dependence. The available data are therefore not the bottleneck: what limits standard training is how the measurement record is processed into the final readout. The pseudoinverse curves also show a peak near the interpolation threshold $\ntr\simeq\nout$, the double-descent behavior of least squares~\cite{mind-the-rank,2026lomonacoa}, which OT does not show since it never inverts $\PN$. We return to this point, and to the complementary sweep at fixed $\ntr$ and increasing $N$, in \Cref{sec5:prior-error}.

\subsection{Dependence on the Input Dimension}
\label{sec5:mse-dimension}

\begin{figure}[t]
    \centering
    \includegraphics[width=\textwidth]{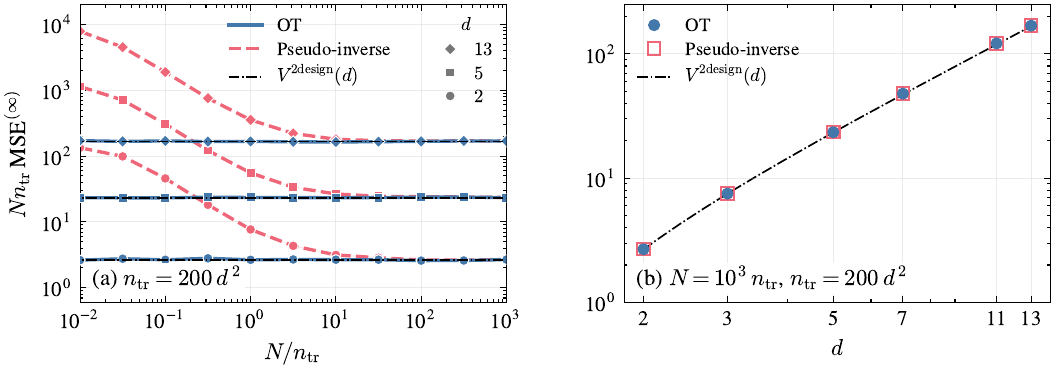}
    \caption[OT and pseudoinverse MSE versus the input dimension]{OT and pseudoinverse training reach the same error at high shots. Target $\proj$ and balanced 2-design POVM with $\nout=d(d+1)$ outcomes, built from a complete set of mutually unbiased bases for prime $d$, and $\ntr=\alpha_\rho d^2$ training states with $\alpha_\rho=200$. (a)~Rescaled error $N\ntr\MSE^{(\infty)}$ as a function of $N/\ntr$, for $d=2,5,13$ (markers). The dash-dotted lines show $V^{\mathrm{2design}}(d)$ of \Cref{eq5:beta1-2design}. (b)~The same quantity at $N=10^3\ntr$ as a function of $d$. Since the coefficients are expectation values, lines and markers show arithmetic means, over $1000$ independent repetitions for $d\leq7$ and $100$ for $d=11,13$.}
    \label{fig5:mse-dimension}
\end{figure}

In the high-shot regime, \Cref{fig5:example-panel} shows that OT and pseudoinverse training follow the same $1/(N\ntr)$ dependence. We now compare their two coefficients, $V_\OT$ of \Cref{eq5:mse-ot} and $V$ of \Cref{eq5:mse-pinv}, as the input dimension $d$ grows. We measure the overcompleteness of the two frames against the $d^2$-dimensional operator space,
\begin{equation}
    \alpha_\rho=\frac{\ntr}{d^2}, \qquad \alpha_\mu=\frac{\nout}{d^2},
    \label{eq5:frame-overcompleteness}
\end{equation}
and keep both fixed, so that $\ntr=\alpha_\rho d^2$ and $\nout=\alpha_\mu d^2$. Both frames then stay a fixed factor above the informationally complete scale.

\paragraph{Balanced POVMs}
For a \emph{balanced} POVM, whose effects all have the same trace $\Tr\mu_a=d/\nout$, the two coefficients coincide~\cite{online,mind-the-rank},
\begin{equation}
    V=V_\OT,
    \label{eq5:balanced-equivalence}
\end{equation}
and the floor $b^2/N^2$ is then the only difference between the two methods.

A useful analytical benchmark is the balanced rank-one POVM whose projectors form a complex projective $2$-design~\cite{2004renesa,2006scott,2007roy}:
\begin{equation}
    \mu_a=\frac{d}{\nout}\Pi_a, \qquad
    \Pi_a=\ket{\chi_a}\!\bra{\chi_a},
\end{equation}
so that all effects carry the same weight $\Tr\mu_a=d/\nout$. Such measurements are tight informationally complete POVMs, of which SIC-POVMs with $\nout=d^2$ are the minimal example and complete sets of mutually unbiased bases, with $\nout=d(d+1)$, are another, and their frame and its canonical dual take a particularly simple form~\cite{2006scott}. The canonical dual weights of \Cref{eq5:ideal-canonical-weights} are
\begin{equation}
    w_{\ex,a}=(d+1)\Tr(\Ob\Pi_a)-\Tr(\Ob).
\end{equation}
For Haar-random training and test states, the common shot-noise coefficient of the two methods is
\begin{equation}
    V^{\mathrm{2design}}=\frac{d(d+2)}{d+1}\left[d\Tr(\Ob^2)-(\Tr\Ob)^2\right].
\end{equation}
For the rank-one projector $\proj$, this becomes
\begin{equation}
    V^{\mathrm{2design}}(d)=\frac{d(d+2)(d-1)}{d+1},
    \label{eq5:beta1-2design}
\end{equation}
while the squared bias of pseudoinverse training is $b^2=(d-1)(d+2)^2/(d+1)$~\cite{online}. Using \Cref{eq5:mse-ot,eq5:mse-pinv} then gives
\begin{equation}
    \frac{\MSE_\pinv^{(\infty)}}{\MSE_\OT^{(\infty)}}\simeq1+\left(1+\frac{2}{d}\right)\frac{\ntr}{N},
    \label{eq5:mse-ratio}
\end{equation}
so that, at every dimension, the pseudoinverse reaches the OT error once the number of shots per state exceeds the number of training states.

\Cref{fig5:mse-dimension} tests this prediction. In panel (a), the OT error lies on $V^{\mathrm{2design}}(d)$ for every $N$, also when each training state is measured only a few times. The pseudoinverse error is much larger at $N\ll\ntr$ and decreases onto the OT line for $N\gtrsim10\,\ntr$, following \Cref{eq5:mse-ratio} once $N\gtrsim\ntr$. In panel (b), the two methods agree with each other and with $V^{\mathrm{2design}}(d)$ at all the simulated dimensions. Both coefficients grow as $d^2$, so that with $\ntr=\alpha_\rho d^2$ the error $V^{\mathrm{2design}}/(N\ntr)\sim1/(N\alpha_\rho)$ depends only weakly on $d$.

\paragraph{Random Haar POVM}
For POVMs whose effects have different traces, such as the Haar POVMs of \Cref{eq5:haar-povm}, we write $\mu_a=\omega_a\Pi_a$, where the Haar-random direction $\Pi_a$ is independent of the weight $\omega_a=\Tr\mu_a$. Unlike the balanced case, the weights fluctuate from outcome to outcome: for a single outcome, $\omega_a\sim\operatorname{Beta}(d,\nout-d)$~\cite{2001zyczkowski,2020heinosaari}.

We omit the calculations here, which are presented in Ref.~\cite{online}, but the weights enter the coefficient through the third moment, $\nout^3\,\E[\omega_a^3]\to d(d+1)(d+2)$, and together with the second Haar moment over $\Pi_a$ this gives the large-$\alpha_\mu$ coefficient
\begin{equation}
    V_\OT^{\mathrm{Haar}}=\frac{d(d^2+3d+1)}{d+1}\Tr(\Ob^2)-\frac{d(d+3)}{d+1}(\Tr\Ob)^2.
\end{equation}
For a rank-one projector,
\begin{equation}
    V_\OT^{\mathrm{Haar}}(d)=\frac{d(d^2+2d-2)}{d+1}.
    \label{eq5:beta1-haar-projector}
\end{equation}
Like the balanced coefficient, it scales as $O(d^2)$ for this observable. Combining \Cref{eq5:mse-ot,eq5:frame-overcompleteness,eq5:beta1-haar-projector}, the large-$\alpha_\mu$ prediction is
\begin{equation}
    \MSE_\OT^{(\infty)}\simeq\frac{d^2+2d-2}{N\alpha_\rho d(d+1)}\sim\frac{1}{N\alpha_\rho},
    \label{eq5:haar-dimension-mse}
\end{equation}
so that also for Haar POVMs the $O(d^2)$ growth of the single-shot coefficient is compensated by the $O(d^2)$ increase in the number of training states, and at fixed $\alpha_\rho$ the training MSE has only a weak dependence on $d$.

Unlike the balanced case, however, the two coefficients are no longer equal: $V\simeq V_\OT$ holds only in the limit $d\gg1$, where the effect traces concentrate around $d/\nout$. In our simulations the difference is about $20\%$ at $d=2$ and vanishes by $d=8$~\cite{online}. It comes from the second stage of OT, whose canonical-dual readout is not the minimum-variance one for an unbalanced POVM, and it does not affect the absence of the floor.

\section{Prior-Informed Online Training}
\label{sec5:ot-priors}

One of the main features of OT is that it allows the use of physics-informed priors that can reduce the computational cost of OT. These priors come from knowledge of either the state preparation ensemble, the family of effective measurements, or both. We can use the prior population frames to avoid constructing and inverting empirical ones. The resulting additional error is quantifiable as we will show here.

\subsection{State and POVM Priors}
\label{sec5:ot-prior-definitions}

The two empirical reconstruction steps operate on $d^2\times d^2$ frame operators. Constructing the state frame costs $O(\ntr d^4)$ operations, constructing the POVM frame costs $O(\nout d^4)$, and each dense pseudoinverse of a $d^2\times d^2$ operator costs $O(d^6)$. Whenever the population frame is known analytically, these construction and inversion costs can be removed.

\paragraph{State prior}
Let $\overline{\F}_\rho\equiv\E_\rho[\es\F_\rho]$ be the population frame of the training-state ensemble. For training states sampled independently from the same ensemble, it grows linearly with $\ntr$, like the empirical frame. State-prior OT replaces
\begin{equation}
    \es\F_\rho^+\longrightarrow\overline{\F}_\rho^{-1}.
    \label{eq5:state-prior-replacement}
\end{equation}
For Haar-random pure states, the population frame and its inverse follow from the second Haar moment on the symmetric subspace~\cite{2013harrow,2024mele}:
\begin{equation}
    \overline{\F}_\rho(A)=\ntr\,\frac{\Tr(A)I+A}{d(d+1)}, \qquad
    \overline{\F}_\rho^{-1}(A)=\frac{d(d+1)A-d\Tr(A)I}{\ntr}.
    \label{eq5:state-average-frame}
\end{equation}
Replacing the empirical inverse by this population inverse gives the state-prior measurement estimator, closely related to fast detector-tomography estimators based on known probe ensembles~\cite{2026zambrano}:
\begin{equation}
    \es\mu_a^{\stp}=\frac{1}{N}\sum_{i=1}^{\ntr}\es n_{ai}\,\overline{\F}_\rho^{-1}(\rho_i).
\end{equation}
The POVM frame is still built empirically from the reconstructed effects, so this variant remains adaptive to the realized measurement.

\paragraph{POVM prior}
A measurement prior is a stronger assumption because the effective POVM is normally treated as a black box, as discussed for fixed-reservoir QELM models in \Cref{sec4:qelm}. Here we consider the Haar POVMs of \Cref{eq5:haar-povm}, used in the simulations of \Cref{sec5:numerical-results}. Their ensemble-average POVM frame $\overline{\F}_\mu\equiv\E_\mu[\F_\mu]$, the average of the frame $\F_\mu(A)=\sum_a\avg{\mu_a,A}\mu_a$ of the true effective POVM, is
\begin{equation}
    \overline{\F}_\mu(A)=\frac{\Tr(A)I+A}{\nout+1}, \qquad
    \overline{\F}_\mu^{-1}(A)=(\nout+1)A-\frac{\nout+1}{d+1}\Tr(A)I.
\end{equation}
POVM-prior OT replaces $\es\F_\mu^+$ with this analytic inverse when the readout is constructed, so that the readout weights become $\es w_a=\avg{\es\mu_a,\overline{\F}_\mu^{-1}(\Ob)}$. When both \Cref{eq5:state-prior-replacement} and the POVM-prior replacement are used, we call the method \emph{double-prior OT}.

\paragraph{Computational savings from the priors}
The state prior removes the explicit construction and inversion of the empirical state frame. Its dense costs become
\begin{equation}
    T_{\stp}=O(\ntr \nout d^2+\nout d^4), \qquad S_{\stp}=O(\nout d^2).
\end{equation}
A POVM prior removes the final empirical dual-frame inversion but still requires the reconstructed measurement, so its leading dense scaling is the same as full OT. If both priors are available, instead, no $d^2\times d^2$ empirical frame needs to be inverted and
\begin{equation}
    T_\dbp=O(\ntr \nout d^2), \qquad S_\dbp=O(\nout d^2).
\end{equation}
These savings come at the statistical cost quantified next.

\subsection{Error Decomposition of the Prior Methods}
\label{sec5:prior-error}

\begin{figure}[t]
    \centering
    \includegraphics[width=0.6\textwidth]{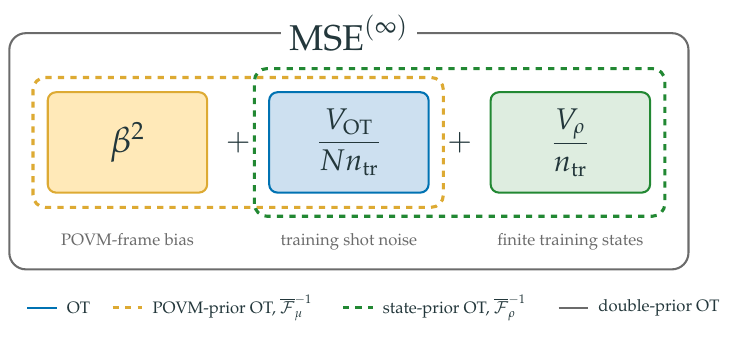}
    \caption[Error terms of Online Training and its prior variants]{Error terms of OT and its prior-informed variants, obtained by replacing the empirical state and POVM frame inverses with their ensemble priors, \Cref{eq5:mse-decomposition}. OT retains only the shot-noise term $V_\OT/(N\ntr)$; the POVM prior adds the bias $\beta^2$ (yellow), the state prior adds the finite-state term $V_\rho/\ntr$ (green), and double-prior OT retains all three (gray).}
    \label{fig5:ot-variants}
\end{figure}

The error for the four OT algorithms can be decomposed into three contributions~\cite{online}, summarized in \Cref{fig5:ot-variants}.

\paragraph{The three error terms}
The decomposition of the training-averaged MSE of \Cref{eq5:mse-avg} is
\begin{equation}
    \MSE^{(\infty)}(N,\ntr)
    =\beta^2+\frac{V_\OT}{N\ntr}+\frac{V_\rho}{\ntr},
    \label{eq5:mse-decomposition}
\end{equation}
which contains three physically different sources of error.
\begin{itemize}
    \item $V_\OT/(N\ntr)$ is the ordinary training shot noise. It is reduced both by taking more measurements of each training state and by collecting more independent states.
    \item $V_\rho/\ntr$ is produced by replacing the empirical state-frame inverse with the population inverse. It survives when $N\rightarrow\infty$ because it comes from the finite sampling of the state ensemble rather than from the measurement outcomes.
    \item $\beta^2$ is the systematic error of the POVM prior. If the realized frame $\F_\mu$ differs from the ensemble frame $\overline{\F}_\mu$, the prior weights $\overline{w}_a=\avg{\mu_a,\overline{\F}_\mu^{-1}(\Ob)}$ reconstruct the asymptotic observable $\Ob_{\overline{\bw}}=\F_\mu\overline{\F}_\mu^{-1}(\Ob)$ rather than $\Ob$ itself. Its contribution is
    \begin{equation}
        \beta^2=\E_\sigma\!\left[\avg{\Ob-\Ob_{\overline{\bw}},\sigma}^2\right],
    \end{equation}
    and is independent of both $N$ and $\ntr$.
\end{itemize}
OT avoids the last two contributions because both inverses are learned from the same finite realization that generated the data. The notation in \Cref{eq5:mse-decomposition,fig5:ot-variants} emphasizes the common resource scaling; the numerical values of the coefficients depend on the method chosen, the task, the reservoir and the ensemble of training states.

For Haar-random pure training and test states, the state-prior coefficient has the closed form
\begin{equation}
    V_\rho=\frac{d^2-1}{d(d+1)}\left[(\Tr\Ob)^2+\Tr(\Ob^2)\right].
\end{equation}
For the rank-one projector $\proj$ of \Cref{sec5:numerical-results}, this reduces to
\begin{equation}
    V_\rho=\frac{2(d-1)}{d}.
\end{equation}

\begin{figure}[t]
    \centering
    \includegraphics[width=\textwidth]{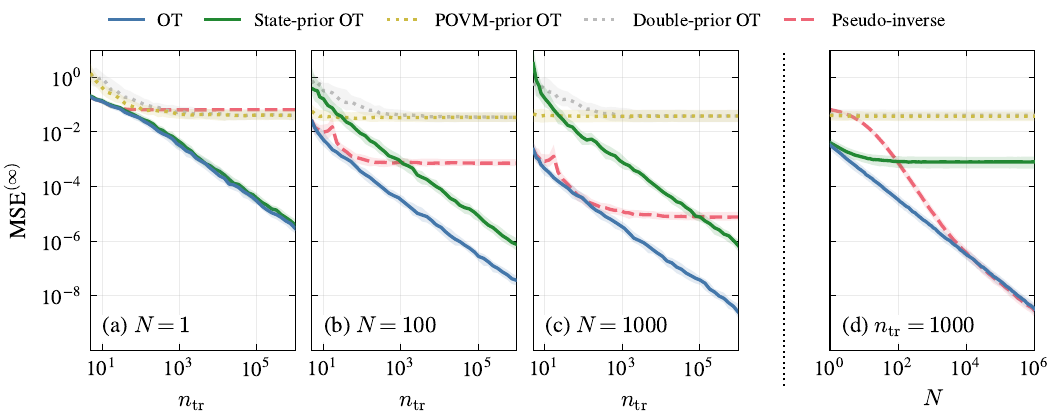}
    \caption[OT, its prior variants and pseudoinverse versus the training resources]{OT and its three prior-informed variants compared with pseudoinverse training, for a single-qubit input ($d=2$) with $\nout=16$ outcomes. (a)--(c)~Infinite-test-shot MSE as a function of the number of training states $\ntr>d^2$, for $N=1,100,1000$ shots per state. At large $N$, the pseudoinverse error shows a peak at $\ntr\simeq\nout$, one of the peaks of the triple-descent behavior of QLR~\cite{2026lomonacoa}, which is not present in OT. (d)~Infinite-test-shot MSE as a function of $N$ at fixed $\ntr=1000$. Ridge regression is not shown: it coincides with the pseudoinverse curves while removing the peak. Curves show the median over $100$ independent repetitions in (a)--(c) and $1000$ in (d), and shaded bands the $30$th to $70$th percentiles.}
    \label{fig5:mse-simulations}
\end{figure}

\paragraph{Numerical comparison}
\Cref{fig5:mse-simulations} compares OT and its prior-informed variants with pseudoinverse training, on the benchmark task of \Cref{sec5:numerical-results} with $d=2$ and $\nout=16$. As a function of the number of training states, panels (a)--(c), the pseudoinverse error saturates at its floor $b^2/N^2$ in every panel, while OT keeps improving as $1/\ntr$ for every $N$, also with a single shot per state. As a side benefit, OT also avoids the ill-conditioning that pseudoinverse training suffers near the interpolation threshold $\ntr\simeq\nout$, where its error shows a double-descent peak~\cite{mind-the-rank,2026lomonacoa}: the peak is visible at large $N$, and OT, which never inverts $\PN$, does not show it. State-prior OT also improves as $1/\ntr$, but its finite-state term $V_\rho/\ntr$ does not decrease with $N$: it coincides with OT at $N=1$, while at large $N$ it lies above OT and, over a wide range of $\ntr$, even above the pseudoinverse floor. The variants with a POVM prior saturate at the bias $\beta^2$, which reflects the prior mismatch rather than a lack of training data.

Panel (d) shows instead the best-case scenario for standard training: the number of training states is fixed at $\ntr=1000$, where every method except OT and state-prior OT has saturated, and the number of shots per state grows, so that the empirical probabilities approach the exact ones, $\PN\to\bP$. The OT error decreases as $1/N$, while the pseudoinverse error decreases faster, following $b^2/N^2$, until it reaches the OT error; from there both methods follow the same $1/(N\ntr)$ dependence. State-prior OT reaches a plateau at $V_\rho/\ntr$, where more accurate probabilities no longer help, and the POVM-prior variants remain at $\beta^2$ for every $N$.

\subsection{When Are the Priors Accurate?}
\label{sec5:prior-validity}

The accuracy of the priors is controlled by the overcompleteness parameters $\alpha_\rho$ and $\alpha_\mu$ of \Cref{eq5:frame-overcompleteness}. For the random ensembles considered here, the empirical frames concentrate around their population values, as expected from concentration results for sums of random matrices~\cite{2005ledoux,2011vershynin,2012tropp,2015tropp}
\begin{equation}
    \varepsilon_\rho\sim\alpha_\rho^{-1/2}, \qquad \varepsilon_\mu\sim\alpha_\mu^{-1/2}.
\end{equation}
Here $\varepsilon_\rho$ and $\varepsilon_\mu$ denote relative frame distances. In the perturbative full-rank regime, the pseudoinverse varies smoothly with the frame~\cite{1973wedin,2019xu}, so the reconstructed-observable error is linear in the leading frame fluctuation. The corresponding excess MSE is therefore quadratic and falls as the inverse overcompleteness.

We can also quantify the excess MSE that is introduced by the prior approximations.
\begin{itemize}
    \item For the state prior, the excess MSE does not depend on the effective measurement used. Given the rank-one projector $\proj$, we have~\cite{online}
    \begin{equation}
        \Delta_\stp \equiv \MSE_\stp^{(\infty)}-\MSE_\OT^{(\infty)}
        \simeq \frac{2(d-1)}{d^3}\frac{1}{\alpha_\rho}.
        \label{eq5:state-prior-excess}
    \end{equation}
    \item For the POVM prior instead, we can use the Haar POVM and evaluate the corresponding moments with Weingarten calculus~\cite{2006collins,2010collins}. We can calculate the POVM-prior excess as
    \begin{equation}
        \Delta_\mup \equiv \MSE_\mup^{(\infty)}-\MSE_\OT^{(\infty)}
        \simeq \frac{C_\phi(d)}{\alpha_\mu}, \qquad
        C_\phi(d)=\frac{d^3+3d^2+2d-2}{d^3(d+1)^2}.
        \label{eq5:povm-prior-excess}
    \end{equation}
\end{itemize}
These laws make the role of the priors particularly clear. A state prior becomes accurate when the training ensemble is highly overcomplete in operator space, while a POVM prior becomes accurate when the realized measurement contains many outcomes compared with the informationally complete scale $d^2$.

\begin{figure}[t]
    \centering
    \includegraphics[width=0.9\textwidth]{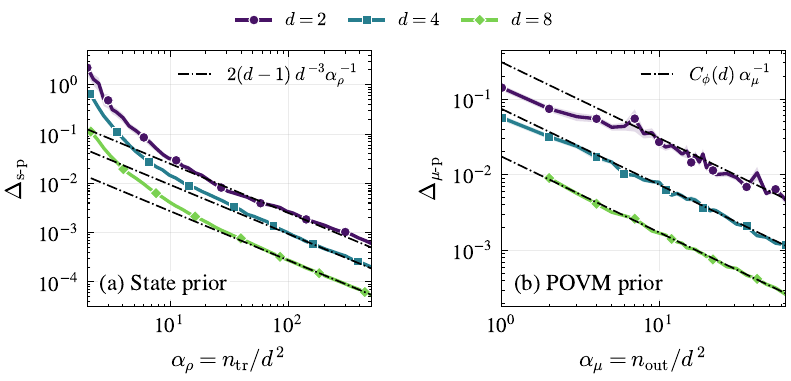}
    \caption[Excess MSE introduced by the prior approximations]{Prior-approximation excess MSE for the rank-one projector $\proj$, for $d=2,4,8$. (a)~State-prior excess $\Delta_\stp$ as a function of $\alpha_\rho=\ntr/d^2\geq2$, using $N=10^4$ shots per training state and $\nout=4d^2$. (b)~POVM-prior excess $\Delta_\mup$ as a function of $\alpha_\mu=\nout/d^2$, using $N=1000$ shots per training state and $\ntr=500d^2$. Dash-dotted lines show the analytical inverse-$\alpha_\rho$ and inverse-$\alpha_\mu$ predictions of \Cref{eq5:state-prior-excess,eq5:povm-prior-excess}. Curves show the mean over $100$ independent repetitions, and shaded bands indicate one standard error of the mean.}
    \label{fig5:prior-excess}
\end{figure}

We test these laws numerically in \Cref{fig5:prior-excess}, varying $\alpha_\rho$ for state-prior OT and $\alpha_\mu$ for POVM-prior OT. Both excess errors follow the predicted inverse-overcompleteness decay closely: as $\alpha_\rho$ or $\alpha_\mu$ grows, the corresponding population frame becomes a better replacement for the empirical one.

\section{Discussion and Perspectives}
\label{sec5:online-discussion}

\paragraph{Summary}
QLR models provide a simple and experimentally attractive platform for quantum machine learning. With a finite number of shots, however, standard training by pseudoinverse or ridge regression relies on noisy empirical probability vectors, and additional training states cannot remove the resulting finite-shot floor of \Cref{eq5:mse-pinv}. In this chapter we introduced Online Training to overcome this limitation. OT combines each measurement outcome with the known training state that produced it to estimate the effective POVM of the reservoir. This estimator can be accumulated online as new training states are processed, without keeping the full training history, and the readout is then constructed when needed from the dual representation of the target observable.

This change of viewpoint modifies the role of the available training resources. In the perturbative regime the leading OT error scales as $(N\ntr)^{-1}$, while at high shots OT and pseudoinverse training reach comparable errors. With prior knowledge, OT can also be simplified into computationally cheaper variants, at the cost of additional but identifiable error contributions, and we characterized the regimes in which these approximations are accurate. OT uses exactly the same measurement data as standard training and does not require any change to the experimental apparatus: what changes is only how the finite measurement record is used.

\paragraph{Connection with instrumental variables}
OT also has a close analogue in classical statistics. In \Cref{sec5:finite-shot-qlr} we compared the finite-shot bias of pseudoinverse training with errors-in-variables regression, where the regressors are observed with noise. A standard remedy in that setting is the method of instrumental variables~\cite{1954durbin,1987fuller}, usually implemented through two-stage least squares (2SLS)~\cite{1953theil,1957basmann,2010wooldridge}. An instrument is a variable that is correlated with the true regressors but not with their measurement noise. In the first stage, the noisy regressors are regressed on the instrument. In the second stage, the labels are regressed on the fitted values of the first stage, from which the noise has been projected out.

OT follows exactly this pattern, with the known training states as the instruments: we take $\bv_{\rho_i}$ as the instrument of the $i$th training record, so that the instruments are collected in $\Mrho$. By the Born rule they determine the exact probabilities through $\bp_i=\Mmu^{\mathsf T}\bv_{\rho_i}$, an exactly linear first-stage model with coefficients $\Mmu^{\mathsf T}$, while the shot noise of $\PN$ has zero mean for every prepared state and is independent of the states, which are chosen by the experimenter. The first stage is the measurement reconstruction $\hatMmu^{\mathsf T}=\PN\Mrho^+$ of \Cref{eq5:ot-measurement-matrix}, whose fitted values are $\hatMmu^{\mathsf T}\Mrho$. The second stage regresses the labels $\by=\Mrho^{\mathsf T}\bv_\Ob$ on these fitted values,
\begin{equation}
    \hw_{\mathrm{2SLS}}=\big(\Mrho^{\mathsf T}\hatMmu\big)^+\by=\big(\Mrho^{\mathsf T}\hatMmu\big)^+\Mrho^{\mathsf T}\bv_\Ob.
\end{equation}
If the training states span the operator space and the estimated effects are informationally complete, both $\Mrho$ and $\hatMmu$ have full row rank $d^2$. For such a full-rank factorization the reverse-order law $(\Mrho^{\mathsf T}\hatMmu)^+=\hatMmu^+(\Mrho^{\mathsf T})^+$ holds~\cite{2012barata}, and $(\Mrho^{\mathsf T})^+\Mrho^{\mathsf T}=I$, so that
\begin{equation}
    \hw_{\mathrm{2SLS}}=\hatMmu^+(\Mrho^{\mathsf T})^+\Mrho^{\mathsf T}\bv_\Ob=\hatMmu^+\bv_\Ob=\hw_\OT,
\end{equation}
and OT coincides with the 2SLS estimator.

Given this classical statistics analogue, it would be interesting to explore the vast literature on instrumental variable estimation, for example the diagnostics for weak instruments~\cite{1997staiger}, which here correspond to a poorly conditioned state frame.

\paragraph{A universal training limit?}
The analysis of the dimension dependence gives a further perspective on the leading coefficient $V_\OT$. Under the Haar-averaged assumptions considered, $V_\OT$ is proportional to the average single-shot variance of the ideal canonical readout, as shown in \Cref{eq5:beta1-variance}. Moreover, OT and pseudoinverse training share the same leading coefficient, exactly for balanced POVMs, \Cref{eq5:balanced-equivalence}, and for Haar POVMs as soon as $d\gg1$, despite being constructed from very different training procedures. This suggests that $V_\OT$ may capture a more general limit rather than a feature specific to OT.

\begin{conjecture}[Asymptotic training limit of QLR]
    For an informationally complete effective measurement, in the absence of additional task-specific prior information and for large input dimension $d\gg1$, $V_\OT/(N\ntr)$ is the minimal asymptotic MSE achievable by an unbiased quantum linear regression readout trained with $N\ntr$ measurements.
\end{conjecture}

\paragraph{Optimizing the dual readout}
One possible route to address this question is to optimize the choice of the dual readout. The canonical dual used throughout this chapter is natural, but it is not generally the minimum-variance choice, as we saw for unbalanced POVMs at small $d$: for an overcomplete measurement, alternative weighted dual frames can reduce the fluctuations of observable estimators~\cite{2024fischer,2025mangini}. Every dual reconstructs the target exactly inside the learned measurement model, so such a choice would lower $V_\OT$ without changing the $1/(N\ntr)$ resource law, even though this requires prior knowledge of the apparatus.

Prior knowledge plays a similar role beyond finite dimensions. In continuous-variable systems, a reference state can encode the available prior information. This state fixes the operator geometry used to decide whether a measurement frame allows a stable reconstruction with finite variance~\cite{2026innocenti}.

\paragraph{Adaptive online training}
Another interesting direction is to connect OT with Gaussian-process approaches to quantum learning~\cite{2025garcia-martin,2026jager}. Prior knowledge about the effective measurement could then be used not only to construct the readout, as in the prior variants of \Cref{sec5:ot-priors}, but also to quantify the uncertainty associated with its predictions. This uncertainty could help identify which additional training states would be most informative. The online update would then become an adaptive acquisition strategy rather than a passive stream of training states.

\paragraph{Towards temporal quantum reservoir computing}
A particularly natural extension of OT is towards the temporal QRC of \Cref{sec4:qrc}. In this setting, the reservoir processes a continuous sequence of inputs and exploits its internal memory to solve time-dependent tasks. The online structure of OT could then allow the readout to be updated continuously as new data are processed, without storing the full sequence of measured features. An important question is whether the same statistical advantages persist when consecutive reservoir states are correlated and depend on the previous input history. Extending OT to this regime could open the way to genuinely online quantum learning for temporal tasks, and provide a promising setting in which to search for experimentally accessible quantum advantages.

%% file: chapters/6-net-qml.tex
\chapter{Correlation Networks in Quantum Machine Learning}
\label{ch:correlation-qml}

Network theory has been used extensively to describe the physical connectivity of a quantum reservoir and to study how the structure of that connectivity affects the performance of a quantum machine learning model~\cite{2022sakurai,2023hayashi,2025hayashi,2025ivaki}. In this chapter, we take a different approach: instead of building a network from the Hamiltonian, we build it from the correlations generated by the reservoir dynamics and study how the structure of this network relates to the performance of a QELM, introduced in \Cref{sec4:qelm}.

We use the mutual information network introduced by Valdez \etal~\cite{2017valdez} to analyze multipartite correlations in many-body quantum states and apply it to a QELM on a standard image-classification task.

\paragraph{Chapter outline}
We first introduce the image-classification QELM setup used as a case study in \Cref{sec6:image-classification}. To benchmark the quantum reservoir, in \Cref{sec6:symmetries-performance} we construct random unitaries with artificial symmetries and use them to progressively restrict the dynamics. We then introduce mutual information networks in \Cref{sec6:mi-networks} and show that some network metrics are correlated with the performance of the QELM. Finally, in \Cref{sec6:discussion}, we discuss the limitations of this approach and motivate the study of non-stabilizerness as an additional resource for QML.

\section{Image Classification with Quantum Extreme Learning Machines}
\label{sec6:image-classification}

Image classification has become one of the standard benchmark problems for quantum extreme learning machines. Here we focus on the MNIST dataset~\cite{1998lecun,1998lecuna,2012deng}, which consists of $28\times 28$ grayscale images of handwritten digits from $0$ to $9$, divided into $60\,000$ training and $10\,000$ testing images.

\begin{figure}[t]
    \centering
    \includegraphics[width=0.9\textwidth]{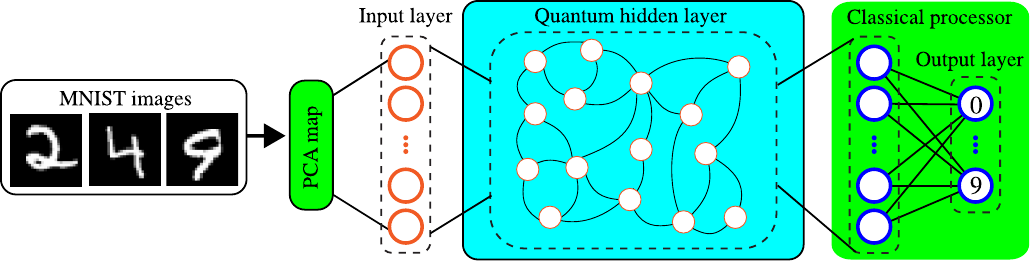}
    \caption[QELM setup for image classification]{QELM setup used for the image-classification task. The classical image is first compressed, encoded into a quantum state and evolved through a fixed reservoir. A computational-basis measurement produces the features used by the final classical classifier. Reproduced from Ref.~\cite{2022sakurai} with permission from APS.}
    \label{fig6:setup}
\end{figure}

In quantum machine learning, the MNIST task was first studied with a periodically driven reservoir by Sakurai \etal~\cite{2022sakurai}, then extended to reservoirs described by weighted interaction networks~\cite{2023hayashi} and to feature maps generated by the $XY$ model~\cite{2025hayashi}. More systematic studies of the encoding, Hamiltonian and dimensionality reduction choices were later performed in Refs.~\cite{2025delorenzis,2026delorenzis}. The complete pipeline used in this chapter is shown in \Cref{fig6:setup}.

\paragraph{Dimensionality reduction}
A $28\times28$ image corresponds to $784$ real numbers, far too many to be encoded in a reservoir of a few qubits. Moreover, most pixels are empty and the information is highly redundant. For this reason, we apply \emph{dimensionality reduction}, compressing each image into a short vector that retains most of its information.

A simple approach is principal component analysis (PCA). The training images are centered around their mean and decomposed via singular value decomposition. Each image is then projected onto the singular vectors associated with the largest singular values, which are called principal components. We keep the first $2N$ components $c_j(\bm{x})$, with $j=1,\ldots,2N$, which will be encoded in $N$ qubits, and normalize each of them using the range of the training set:
\begin{equation}
    \widetilde{c}_j(\bm{x}) =
    \frac{c_j(\bm{x})-\min\limits_{\bm{x}'\in\mathrm{train}}c_j(\bm{x}')}{\max\limits_{\bm{x}'\in\mathrm{train}}c_j(\bm{x}')-\min\limits_{\bm{x}'\in\mathrm{train}}c_j(\bm{x}')}, \qquad j=1,\ldots,2N.
\end{equation}
Test values that fall outside $[0,1]$ are clamped. PCA is a convenient dimensionality reduction technique because it is simple, reproducible, and linear. Nonlinear alternatives, such as autoencoders~\cite{2025delorenzis}, as well as mixed quantum--classical techniques~\cite{2025vetranoa}, can also be used.

\paragraph{Quantum dense angle encoding}
There are several ways of mapping a classical vector into a quantum state, including amplitude encoding and different angle encoding schemes~\cite{2025delorenzis}. Here we use \emph{dense angle encoding}, which stores two real numbers in each qubit. For the $l$-th qubit we define
\begin{equation}
    \theta_l = \pi\widetilde{c}_l, \qquad \varphi_l = 2\pi\widetilde{c}_{l+N},
\end{equation}
and prepare the state
\begin{equation}
    \ket{\psi_l(\bm{x})}
    = R_z(\varphi_l)R_y(\theta_l)\ket{0}
    = \cos\!\left(\frac{\theta_l}{2}\right)\ket{0}
    + e^{i\varphi_l}\sin\!\left(\frac{\theta_l}{2}\right)\ket{1},
\end{equation}
up to an irrelevant global phase. The complete encoded state is the product state $\ket{\Psi(\bm{x})}=\bigotimes_{l=1}^N\ket{\psi_l(\bm{x})}$. In this way, $2N$ PCA components are compressed into $N$ qubits without introducing entanglement at the encoding stage.

\paragraph{Reservoir evolution and measurement}
The encoded state is then transformed by a fixed reservoir unitary $U$, which may come from a physical Hamiltonian, $U=e^{-iHt}$, or may be chosen directly. For an input $\bm{x}$, the final state is
\begin{equation}
    \ket{\Phi(\bm{x})} = U\ket{\Psi(\bm{x})}.
\end{equation}
We measure this state in the computational basis and use the complete probability vector as the classical feature representation,
\begin{equation}
    p_m(\bm{x}) = \left|\braket{m}{\Phi(\bm{x})}\right|^2, \qquad m=0,\ldots,2^N-1.
\end{equation}
The simulations in this chapter use $N=8$ qubits and exact probabilities, so each image is mapped to $2^8=256$ measured features. These features are finally passed to a one-layer classifier with a softmax output, trained with cross-entropy and the Adam optimizer. The corresponding training and testing accuracies are the performance quantities that we will compare with the correlation structure generated by the reservoir.

\subsection{Symmetries and Performance}
\label{sec6:symmetries-performance}

\paragraph{Artificially symmetric reservoirs}
Instead of considering specific symmetric Hamiltonians, we construct \emph{artificial random unitaries} that satisfy prescribed symmetry constraints. Suppose we want a random unitary that commutes with a set of mutually commuting operators $S_1,\ldots,S_k$. Since these operators can be diagonalized simultaneously, the Hilbert space decomposes into their joint eigenspaces, and any unitary commuting with all of them is block diagonal with respect to this decomposition.

As summarized in \Cref{alg6:symmetric-unitary}, we draw an independent Haar-random unitary inside each joint eigenspace and remove transitions between different sectors. The implementation is also available in \texttt{QuantumReservoirComputing.jl}~\cite{2025romancino}.

\begin{algorithm}[t]
    \begin{ruledalgorithmic}
        \Require Commuting Hermitian operators $\{S_a\}_{a=1}^k$ on a Hilbert space $\mathcal{H}$
        \Ensure Random unitary $U$ satisfying $[U,S_a]=0$ for every $a$
        \State Find a common eigenbasis $V$ of the operators $\{S_a\}$
        \State Group the basis vectors into the joint eigenspaces $\mathcal{H}=\bigoplus_\alpha\mathcal{H}_\alpha$
        \For{each symmetry sector $\mathcal{H}_\alpha$}
            \State Draw an independent Haar-random unitary $U_\alpha$ on $\mathcal{H}_\alpha$
        \EndFor
        \State Form the block-diagonal matrix $\widetilde U=\bigoplus_\alpha U_\alpha$
        \State \Return $U=V\widetilde U V^\dagger$
    \end{ruledalgorithmic}
    \caption[Random unitary with imposed commuting symmetries]{Random unitary with imposed commuting symmetries. An independent Haar-random unitary is drawn inside each joint eigenspace of the operators $\{S_a\}$, so the resulting unitary is block diagonal in their common eigenbasis and commutes with every $S_a$.}
    \label{alg6:symmetric-unitary}
\end{algorithm}

\paragraph{Increasing the symmetry}
We use this construction to define a controlled family of increasingly symmetric reservoirs from the local Pauli operators $Z_1,\ldots,Z_N$. Starting from an unconstrained Haar-random unitary, the reservoir $Z^{(k)}$ is a random unitary $U_k$ constrained to commute with $k$ distinct local $Z$ operators, chosen at random among the $N$ qubits,
\begin{equation}
    [U_k,Z_{i_a}]=0, \qquad a=1,\ldots,k, \qquad \{i_1,\ldots,i_k\}\subseteq\{1,\ldots,N\},
\end{equation}
with $k=1,\ldots,N$. Since the $Z_i$ commute, imposing $k$ symmetries divides the Hilbert space into $2^k$ invariant sectors, each of dimension $2^{N-k}$. At $k=N$, the reservoir is symmetric with respect to every local $Z_i$; every block is one-dimensional, and the unitary is diagonal in the computational basis, with random phases on the diagonal. We chose this construction because each added conservation law removes part of the mixing available to the quantum feature map, so we expect QELM performance to worsen progressively with $k$.

\paragraph{Identity baseline}
Even without any reservoir, the encoded product state already gives a nontrivial feature map. For $U=I$ the measured probabilities are products of single-qubit populations, which depend only on the angles $\theta_l$, and a linear classifier trained on them reaches a high accuracy. Because of this baseline, we measure the performance of a reservoir by the fraction of the residual error of the identity reservoir that it is able to remove,
\begin{equation}
    \widetilde{A} = \frac{A-A_I}{1-A_I},
    \label{eq6:normalized-accuracy}
\end{equation}
where $A$ is the training or testing accuracy and $A_I$ is the corresponding median accuracy of the identity reservoir.

\paragraph{The effect of symmetries}
To see the effect of the symmetries, consider a single qubit, say qubit $1$. Since $U_1$ commutes with $Z_1$, it can never flip this qubit. It can only apply a Haar-random unitary $V_0$ to the other qubits when qubit $1$ is in $\ket{0}$ and an independent one $V_1$ when it is in $\ket{1}$:
\begin{equation}
    U_1 = \ket{0}\bra{0}\otimes V_0 + \ket{1}\bra{1}\otimes V_1.
\end{equation}
Writing the encoded state as $\ket{\psi_1}\otimes\ket{\Psi_{\mathrm{rest}}}$, the final state is
\begin{equation}
    U_1\ket{\Psi} = \cos\!\left(\frac{\theta_1}{2}\right)\ket{0}\otimes V_0\ket{\Psi_{\mathrm{rest}}} + e^{i\varphi_1}\sin\!\left(\frac{\theta_1}{2}\right)\ket{1}\otimes V_1\ket{\Psi_{\mathrm{rest}}}.
\end{equation}
The two branches are orthogonal and are never recombined before the measurement, so the features are
\begin{equation}
    p_{0,\bm{r}} = \cos^2\!\left(\frac{\theta_1}{2}\right)\left|\bra{\bm{r}}V_0\ket{\Psi_{\mathrm{rest}}}\right|^2, \qquad
    p_{1,\bm{r}} = \sin^2\!\left(\frac{\theta_1}{2}\right)\left|\bra{\bm{r}}V_1\ket{\Psi_{\mathrm{rest}}}\right|^2,
\end{equation}
where $\bm{r}$ labels the outcomes of the other qubits. The angle $\theta_1$ enters only through the populations of qubit $1$, exactly as for the identity, while the phase $\varphi_1$ has become the phase of a whole branch and drops out of every feature. The same argument applies to each symmetric qubit: every added symmetry removes one PCA component ($\varphi$) from the features and leaves another ($\theta$) unprocessed by the reservoir. For $k=N$ no qubit is processed and the features coincide with those of the identity, so the fully symmetric reservoir $Z^{(N)}$ reproduces the identity baseline exactly.

\begin{figure}[t]
    \centering
    \includegraphics[width=0.7\textwidth]{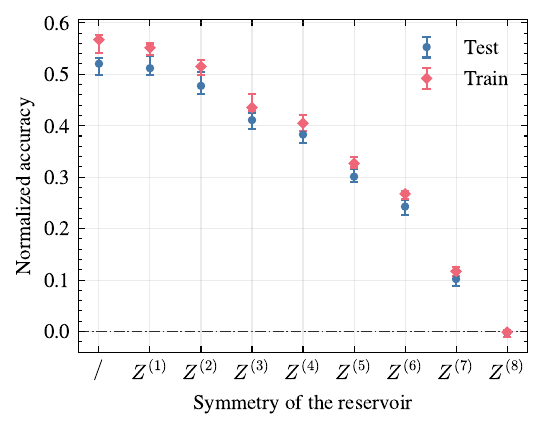}
    \caption[Accuracy for reservoirs with increasing local symmetry]{Normalized training and testing accuracies, defined in \Cref{eq6:normalized-accuracy}, for the sequence of random reservoirs with an increasing number of local Pauli-$Z$ symmetries. The label $/$ denotes a Haar-random unitary, while $Z^{(k)}$ denotes a random unitary commuting with $k$ randomly chosen local operators $Z_i$. Accuracies are normalized with respect to the median accuracy of the identity reservoir, $A_I^{\mathrm{test}}=0.8880$ and $A_I^{\mathrm{train}}=0.8869$, indicated by the dash-dotted line at zero. The Haar reservoirs reach $\widetilde{A}\approx0.52$ on the test set and $\widetilde{A}\approx0.57$ on the training set, corresponding to an absolute accuracy of approximately $95\%$, while the fully symmetric reservoir $Z^{(8)}$ reproduces the identity baseline. Markers show the median and error bars span the minimum and maximum values over $15$ independent reservoir realizations.}
    \label{fig6:symmetry-accuracy}
\end{figure}

As shown in \Cref{fig6:symmetry-accuracy}, the normalized accuracy decreases approximately linearly with the number of symmetries added to the reservoir, from the Haar reservoirs down to the identity baseline.

\section{Mutual Information Networks for QML}
\label{sec6:mi-networks}

In this section we describe the mutual information networks of Ref.~\cite{2017valdez}. These networks were originally used to relate the correlation structure of many-body quantum states to quantum phase transitions~\cite{2017valdez,2018sundar}. Here, instead, we apply them to the final reservoir state $\ket{\Phi(\bm{x})}$ to characterize the correlation structure.

\subsection{Mutual Information Networks}
\label{sec6:mi-construction}

Consider a quantum state $\rho$ of $N$ qubits. We associate one node with each qubit and connect every pair $(i,j)$ with a weighted edge. The weight is the quantum mutual information
\begin{equation}
    W_{ij} = I(i:j) = S(\rho_i)+S(\rho_j)-S(\rho_{ij}),
    \label{eq6:mutual-information-network}
\end{equation}
where $\rho_i$ and $\rho_{ij}$ are the corresponding reduced density matrices and $S(\rho)=-\Tr(\rho\log_2\rho)$ is the von Neumann entropy. The matrix $W$ is then the weighted adjacency matrix of a complete, undirected network.

We choose the mutual information as the edge weight because it measures total correlations, including both quantum and classical contributions~\cite{2005groisman}. This is crucial for many-body states in which the entanglement is spread across many qubits, as in our case. Tracing out all but two qubits typically leaves a mixed state with little or no entanglement between them, due to monogamy~\cite{2000coffman}. A pairwise entanglement measure such as the concurrence would then be zero for most pairs, while the mutual information can still see the correlations between them.

\subsection{Network Homogeneity Metrics}
\label{sec6:net-homogeneity}

A property that will be useful to relate the correlation network to the QELM performance is its \emph{homogeneity}. A good reservoir should spread the encoded input over the whole quantum system. When the correlations are instead concentrated on a few pairs or groups of qubits, part of the input is only processed locally and we expect the QELM to perform worse. A similar picture emerges across the dynamical phases of quantum reservoirs, where localized dynamics perform considerably worse than ergodic ones~\cite{2021martinez-pena}. In the extreme case of fully scrambling dynamics, the information is spread into multipartite correlations and the pairwise ones become small and uniform~\cite{2016hosur}.

To make this quantitative, we need network metrics that measure homogeneity. Among those introduced in \Cref{sec2:network-observables}, we report here the three that turned out to be most informative. For the weighted complete network, the strength of qubit $i$ is
\begin{equation}
    s_i = \sum_{j\neq i}W_{ij},
\end{equation}
namely the total amount of pairwise correlation that qubit $i$ shares with the rest of the reservoir.

\paragraph{Fiedler value}
The algebraic connectivity, or Fiedler value, is the second-smallest eigenvalue $\lambda_2$ of the weighted Laplacian $L_W=D_W-W$, with $D_W=\diag(s_1,\ldots,s_N)$. Following \Cref{sec2:network-observables}, it is small when the correlation network can be split into two weakly correlated groups of qubits, and large when the correlations are spread across every possible bipartition. Since $\lambda_2$ scales linearly with the edge weights, it is also sensitive to the overall amount of correlation.

\paragraph{Weighted clustering coefficient}
As a weighted version of the clustering coefficient introduced in \Cref{sec2:network-observables}, we use
\begin{equation}
    C_W = \frac{\Tr(W^3)}{\sum_i\sum_{j\neq i}(W^2)_{ij}},
\end{equation}
which measures how strongly the pairwise correlations close into weighted triangles. It is therefore sensitive both to the organization and to the absolute scale of the correlations.

\paragraph{Quantum Gini coefficient}
The observable that addresses homogeneity most directly is the Gini coefficient~\cite{1912gini} applied to the vector of node strengths. If $s_{(1)}\leq s_{(2)}\leq\cdots\leq s_{(N)}$ are the sorted strengths, we define
\begin{equation}
    G_Q = \frac{2\sum_{i=1}^N i\,s_{(i)}}{N\sum_{i=1}^N s_{(i)}}-\frac{N+1}{N}.
    \label{eq6:quantum-gini}
\end{equation}
We will call $G_Q$ the \emph{quantum Gini coefficient}. If all qubits carry the same total correlation, then $G_Q=0$, while larger values indicate that the correlations are concentrated more strongly on a subset of qubits. Note that $G_Q$ measures homogeneity at the level of nodes: equal strengths do not imply that the pairwise correlations themselves are uniform. Moreover, $G_Q$ is invariant under a global rescaling $W\mapsto cW$, so it isolates heterogeneity from the overall amount of pairwise correlation.

\subsection{Reservoir Performance}
\label{sec6:reservoir-performance}

\begin{figure}[t]
    \centering
    \includegraphics[width=\textwidth]{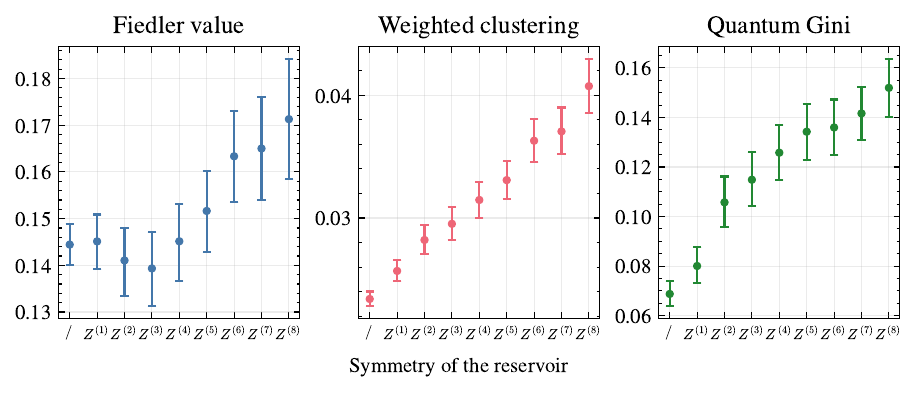}
    \caption[Correlation network metrics for increasingly symmetric reservoirs]{Mutual information network metrics for the sequence of increasingly symmetric reservoirs of \Cref{fig6:symmetry-accuracy}, with the same labels: Fiedler value $\lambda_2$ (left), weighted clustering coefficient $C_W$ (center), and quantum Gini coefficient $G_Q$ (right). For each reservoir class, markers show the median over all $70\,000$ input images and 15 reservoir realizations, and error bars span the $40$th to $60$th percentiles. The clustering and quantum Gini coefficients increase with the number of symmetries, so the more symmetric the reservoir, the more heterogeneous its correlations. The Fiedler value does not follow this trend over the first few symmetries.}
    \label{fig6:mi-symmetry}
\end{figure}

\paragraph{Performance evaluation}
For every image, we build the encoded state, evolve it through one of the symmetric reservoirs of \Cref{sec6:symmetries-performance}, and compute the mutual information network of the final state $\ket{\Phi(\bm{x})}$. We then compute the three metrics described in \Cref{sec6:net-homogeneity}, and repeat this for every image of the training and testing sets and for multiple realizations of each reservoir. The results are shown in \Cref{fig6:mi-symmetry}.

\paragraph{Correlations along the symmetry sequence}
The quantum Gini coefficient and the weighted clustering coefficient both grow monotonically as local symmetries are added, mirroring the decrease of the accuracy in \Cref{fig6:symmetry-accuracy}: the better a reservoir classifies, the more homogeneous and the less clustered its correlation network. Since $C_W$ also depends on the overall scale of the correlations, $G_Q$ is the metric that better isolates the homogeneity of the node strengths. The Fiedler value, instead, stays approximately constant for the first few symmetries and grows only from $Z^{(5)}$ onwards, with a larger spread, so it does not track the accuracy loss.

\paragraph{Fluctuations}
Even though the error bars only span the central part of each distribution over images and reservoir realizations, those of neighbouring reservoirs often overlap. The network observables therefore cannot predict the response of a reservoir to a single image. The relation with the accuracy is an ensemble-level trend over the whole dataset: restricting the reservoir dynamics degrades the classification and, at the same time, makes the final-state correlations less homogeneous.

\section{Discussion}
\label{sec6:discussion}

The results above suggest that the homogeneity of the mutual information network of a reservoir's final state can be used, at the ensemble level, as a diagnostic of how the reservoir propagates the encoded information, similarly to the relation between scrambling and QML performance~\cite{2021martinez-pena,2025vetrano}. Although these results are promising, in the following we discuss their range of validity and how the approach could be extended.

\paragraph{Range of validity}
The relation between correlation homogeneity and accuracy is an interesting result, but it should be read with some care. The mutual information network describes only the final state of the reservoir, whereas the performance of a QELM depends on the whole pipeline, from the encoding of the data to the final measurement, and neither of these two ends is fully captured by the network.

A first caveat is that the symmetry sequence changes two things at once. As shown in \Cref{sec6:symmetries-performance}, every added symmetry also removes one PCA component from the features and leaves another unprocessed by the reservoir, which can by itself reduce the accuracy. Our results therefore establish an association between correlation homogeneity and accuracy across the studied family of reservoirs, not that homogeneity independently predicts the performance or explains its decline.

The measurement does not enter the construction of the network at all: one may measure each qubit in a different basis, which amounts to applying single-qubit rotations before the computational-basis measurement. This would leave the mutual information between any two qubits unchanged but modify the features and, in theory, change the performance.

Furthermore, the encoding enters the network only indirectly. The network is computed separately for each final state and then averaged over the dataset, so it describes how correlated a typical final state is, but not how the final states change with the input, which is what the classification relies on. In the extreme case of an encoding that ignores the data, every image would be mapped to the same state, and after a Haar-random reservoir this state would typically have a homogeneous network, while the classifier could not do better than chance.

Moreover, the dense angle encoding used here creates product states, so all the correlations in the network are generated by the reservoir. With an entangling encoding, the input states would already carry correlations that depend on the data, and the network could no longer distinguish those introduced by the encoding from those generated by the dynamics. For these reasons, the relation found here, although clear for the encoding and the reservoirs studied in this chapter, cannot be expected to be universal.

\paragraph{The role of magic}
A second point concerns the computational resources of the reservoir. Clifford circuits can generate a wide range of correlation structures and stabilizer states can have homogeneous as well as very heterogeneous mutual information networks. Yet, Clifford circuits acting on stabilizer states are efficiently simulable through the stabilizer formalism~\cite{1998gottesman,2004aaronson}, and the resource needed to go beyond this regime is \emph{quantum magic}, or non-stabilizerness~\cite{2005bravyi,2014veitch,2022leone}. In a QELM, magic can enter from two places. The dense angle encoding already produces product states that are generally not stabilizer states, so the reservoir is not the only source of magic. What a Clifford reservoir restricts is the measurement: followed by a computational-basis measurement, it amounts to measuring the encoded state in a stabilizer basis. Lo Monaco \etal~\cite{2025lomonaco} proved that a Clifford circuit followed by a fixed-basis projective measurement is always informationally equivalent to a projective measurement in a stabilizer basis, and therefore never informationally complete. Informational completeness requires non-Clifford gates, and the same authors also relate the informational power of Clifford circuits doped with such gates to their entanglement structure. In quantum reservoir computing for temporal tasks, Xia \etal~\cite{2026xia} similarly showed that the magic generated by the reservoir dynamics is a necessary condition for effective computation.

These results motivate studying the magic of the reservoir, but they do not show that it is necessary for our task. In our setup, the whole register is measured in a fixed basis. This gives only $2^N$ outcomes, while informational completeness on an $N$-qubit input requires at least $4^N$, so neither a Clifford nor a Haar-random reservoir is informationally complete here. The two differ instead in the basis in which they effectively measure the encoded state: a stabilizer basis for a Clifford reservoir, a generic one for a Haar-random reservoir. Classification does not require informational completeness, and whether the restriction to a stabilizer basis lowers the accuracy is still an open question. The correlation network cannot answer it, because it does not see in which basis the encoded state is measured. For this reason, it should be complemented by a measure of the magic of the reservoir.

\paragraph{Moving forward}
A natural next step is to treat correlation spreading and magic as two independent resources. For example, the Haar-random blocks of the symmetric reservoirs could be replaced by random Clifford unitaries commuting with the same $Z_i$, and then progressively doped with non-Clifford gates, so that reservoirs with similar values of $G_Q$ but different amounts of magic can be compared.

The measurement could instead be taken into account by building the network directly from the measured distribution, for instance by weighting each edge with the classical mutual information between the computational basis outcomes of the two qubits. Such a network is computed from the same probabilities $p_m(\bm{x})$ used as features, so it only contains the correlations that are visible to the classifier.

It would also be interesting to study these networks for reservoirs generated by a Hamiltonian evolution. In this case, the correlations build up in time and are shaped by the structure of the interactions, and one could ask whether this structure is reflected in the correlation network and whether it helps the classification.

Finally, we have restricted ourselves to pairwise correlations, discarding the higher-order structures that are associated with quantum scrambling~\cite{2016hosur}. A possible extension is to construct networks, for example hypergraphs, that capture multipartite correlations, and to study how they scale with the size of the reservoir.

\paragraph{Final remarks}
The results of this chapter show that the correlations generated by a quantum reservoir are closely associated with its performance. Within the family of reservoirs studied here, the homogeneity of the mutual information network tracks the QELM accuracy and provides a simple and interpretable picture of how the reservoir spreads the encoded information, obtained from the final state alone and without training any classifier. The network is not the whole story, since the performance also depends on the measurement and on the non-stabilizer resources of the dynamics, but it offers a complementary view of the reservoir. Combining correlation networks with measurement-aware quantities and measures of magic is therefore a promising route towards understanding what makes a quantum reservoir perform well.

%% file: chapters/7-conclusions.tex
\chapter{Conclusions and Perspectives}
\label{ch:conclusions}

\paragraph{Entanglement percolation with heterogeneous resources}
In \Cref{ch:ent-perc} we studied networks where the links are now assumed to be heterogeneous, with singlet-conversion probabilities (SCPs) sampled independently from a distribution~\cite{2026romancino,2026romancinoa}. We proved that Random Classical Entanglement Percolation (RCEP) behaves the same as the homogeneous case where the links have the average SCP.

The quantum preprocessing, instead, behaves differently. Operations like entanglement swapping now lower the SCP. On average, we found that the amount of entanglement lost per swap is $\Delta/2$, where $\Delta$ is the mean absolute difference between two independently sampled SCPs. The loss can then outweigh the percolation gain from the change of topology. In the case of a double-bond honeycomb quantum network we found that the RCEP protocol outperforms Random Quantum Entanglement Percolation (RQEP) when the links are just slightly heterogeneous.

This heterogeneity can arise from physical imperfections. In the photonic model we studied, polarization-dependent loss generates a distribution of link SCPs. It gives a concrete example of why relaxing the assumption of identical links can change which protocol is the best to use.

\paragraph{Perspectives on entanglement distribution}
The main question left open by \Cref{ch:ent-perc} is whether RCEP is the optimal strategy for long-range entanglement distribution in sufficiently heterogeneous networks. So far we have compared it with one family of preprocessing protocols, assuming pure links and ideal local operations. We need to test a wider class of protocols, and then ask what changes when the links and operations are noisy. One possibility is adaptive swapping, where the operations depend on the link qualities available in each realization. Reinforcement learning could help decide where and when to swap, balancing the entanglement lost against the connectivity gained for routing~\cite{2017pant}.

\paragraph{Learning from a finite measurement record}
In \Cref{ch:online-qml} we studied the training of quantum linear regression when the number of shots $N$ is finite. With few shots per state, standard pseudoinverse training works with noisy probability matrices, leading to a systematic bias that cannot be lowered even when more training states $\ntr$ are added. We introduced Online Training (OT) to fix this. We use the measurement outcomes and the known input states to reconstruct the effective measurement, and then build the readout from the dual frame~\cite{online}. It uses the same experimental data as the standard training.

For a spanning training ensemble, an informationally complete effective measurement and sufficiently small reconstruction errors, the leading training-error laws are
\begin{equation}
    \MSE_\pinv^{(\infty)} \simeq \frac{b^2}{N^2} + \frac{V}{N\ntr}, \qquad \MSE_\OT^{(\infty)} \simeq \frac{V_\OT}{N\ntr}.
\end{equation}
The $b^2/N^2$ term remains when more training states are added at fixed $N$; it is the origin of the finite-shot plateau. OT removes this leading plateau, so additional states can still improve the readout even in the low-shot regime. Moreover, even in the high-shot regime, where the pseudoinverse works best, OT still achieves the same level of performance. Furthermore, OT is designed to be online, and the reconstruction doesn't need to store the training history. This can also reduce the computational cost in some scenarios. We also showed that one can use prior information to simplify the OT calculations and introduced three training variants, while quantifying the extra error they introduce.

\paragraph{Perspectives on online quantum learning}
A natural next step would be to combine OT with quantum memory in temporal QRC, where the reservoir carries information from one input to the next~\cite{2021trana}. We could then update the readout as new data arrive and learn continuously from quantum sequences. The open question is whether the statistical benefit of OT survives correlated reservoir states, measurement back-action and decoherence. If it does, we can also ask if quantum memory gives an experimentally accessible advantage~\cite{2023mujal}.

Another direction can come from instrumental variable estimation. Under the rank conditions discussed in \Cref{ch:online-qml}, OT coincides with two-stage least squares, with the known training states acting as instruments. Results from this literature could help us improve QELM training by making better use of a limited measurement budget~\cite{2010wooldridge,1997staiger}.

\paragraph{Correlation networks as a diagnostic of learning}
In \Cref{ch:correlation-qml} we studied quantum extreme learning machines from the point of view of network theory. We studied the final reservoir state correlations using a mutual information weighted network. As we change the symmetries in the reservoir, we see that the network correlations slowly become more heterogeneous and, on an image classification benchmark, the performance decreases. In order to quantify homogeneity we introduced the quantum Gini coefficient and also used other network metrics, showing that better-performing reservoirs have more homogeneous and less clustered correlation networks.

The relation, though, is an ensemble-level trend for the reservoirs we studied, evaluated with exact probabilities. The network metrics describe typical final state correlations, but they do not show how final states change across different inputs or which features the measurement can access. Still, they give a useful picture of how correlations spread through the system, in the same spirit as scrambling.

\paragraph{Perspectives on quantum reservoirs}
Recent work on quantum magic in learning and reservoir computing~\cite{2025lomonaco,2026xia} suggests studying it alongside correlation networks. The networks describe how correlations are distributed across the system, while magic measures non-stabilizerness. Studying both could help us identify which correlation patterns are useful for learning and which resources are needed to produce them. We can then ask whether there is a general rule for a good QRC reservoir that combines correlation homogeneity and non-stabilizerness.

\paragraph{Final remarks}
Throughout this thesis we have shown that network theory is a useful tool to describe quantum systems without having to simulate exponentially large Hilbert spaces. With a clever mapping, we show that a quantum problem, be it quantum learning or entanglement distribution, can be easily solved by simple classical network analysis.

In entanglement distribution, we used percolation theory to make this precise and show that the topology of the network is crucial to achieve efficient quantum communication. In quantum learning, we introduce homogeneity metrics in quantum states and show that they are related to the reservoir performance.

In both cases, the network picture helps us see which features of a quantum system actually matter for the task we are working on. This matters because any real quantum device works with finite resources: a limited number of qubits, noisy links, and a finite number of measurements. Knowing which features to look for gives us a way to understand where a quantum advantage can come from under these constraints, and which parts of the system are worth improving to get there.